\documentclass[aps,prd,twocolumn,superscriptaddress,nofootinbib,floatfix,longbibliography]{revtex4-2}

\usepackage{amsmath,amssymb,amsfonts,bm}
\usepackage{graphicx}
\usepackage{xcolor}
\usepackage[colorlinks=true,linkcolor=blue!60!black,citecolor=blue!60!black,urlcolor=blue!60!black]{hyperref}
\usepackage{mathrsfs}

\newcommand{\res}{\mathrm{res}}

\begin{document}

\title{Long-Term Self-Consistent Self-Force Evolution of Scalar-Charge Inspirals in Schwarzschild Spacetime: A \texorpdfstring{$(1+1)$}{(1+1)}-Dimensional Time-Domain Effective-Source Framework}

\author{Cheng-hao Yan}
\thanks{These authors contributed equally to this work.}
\author{Han Wu}
\thanks{These authors contributed equally to this work.}
\author{Jian-hua He}
\thanks{Corresponding author: \href{mailto:hejianhua@nju.edu.cn}{hejianhua@nju.edu.cn}}
\affiliation{School of Astronomy and Space Science, Nanjing University, Nanjing 210023, Jiangsu, P.~R.~China}
\affiliation{Key Laboratory of Modern Astronomy and Astrophysics (Nanjing University), Ministry of Education, Nanjing 210023, Jiangsu, P.~R.~China}

\date{\today}

\begin{abstract}
We present the numerical methodology and validation of a $(1+1)$-dimensional time-domain effective-source framework for self-consistent scalar-charge inspirals in Schwarzschild spacetime, serving as the technical companion to our Letter on first post-adiabatic (1PA) dephasing. To integrate the coupled system explicitly, we retain the effective-source acceleration response through first order in the effective mass ratio $\eta$. Along slowly evolving quasicircular inspirals, this linearized system preserves the complete 1PA orbital phase, with both the omitted source terms and the choice of window function entering only at 2PA order. Within this 1PA theoretical framework, we evolve decoupled spherical-harmonic modes on a hyperboloidal compactified grid reaching future null infinity without outer boundary reflections. We construct a fifth-order accelerated puncture and its $C^{1}$ effective source via a truncated quotient-ring method, avoiding symbolic expression swell. To keep long-term evolutions efficient, we precompute the angular projections into two-tier Chebyshev source tables without runtime angular projections. We further initialize every mode from a co-discretized frequency-domain stationary solution to eliminate startup transients. We validate each ingredient of the scheme through fixed-orbit benchmarks, source-scaling tests, force-table error analysis, and multi-resolution convergence scans. Across $98.55$ strong-field orbits at $\eta = 0.01$ ($T=15000M$), we estimate a multipole-truncation error of $3.23 \times 10^{-6}\ \mathrm{rad}$ in the self-consistent orbital phase. Along the same inspiral, the omitted acceleration terms produce a phase error of $-1.78\times10^{-6}\ \mathrm{rad}$. 
\end{abstract}

\maketitle

\section{Introduction}
\label{sec:intro}

Extreme-mass-ratio inspirals (EMRIs), consisting of a stellar-mass compact object of mass $\mu$ inspiraling into a massive black hole of mass $M$ at mass ratio $\mu/M \sim 10^{-7}$--$10^{-5}$, are prime targets for space-based gravitational-wave detectors~\cite{babak2017,amaro2023}. 
Because radiation reaction is weak, the secondary executes $10^{4}$--$10^{5}$ cycles in the detector's sensitive frequency band before plunge~\cite{babak2017}, encoding a precision map of the strong-field spacetime geometry for measuring black hole mass and spin and testing general relativity~\cite{barackpound2019}.
Recovering these signals via matched filtering~\cite{jaranowski2012} typically requires keeping the accumulated phase error below one radian across the observation. More precisely, the required waveform accuracy depends on detector noise, signal-to-noise ratio, and whether the goal is detection or parameter estimation~\cite{lindblom2008,lisa2025}. Meeting such phase-accuracy demands over such large length- and timescale separations is prohibitive for direct numerical relativity~\cite{diener2012} and the strong gravity regime lies beyond the reach of post-Newtonian expansions~\cite{blanchet2024}. 
EMRI modeling therefore relies on black hole perturbation theory in the small mass ratio: at zeroth order the compact object is modeled as a point particle on a background geodesic, while at higher orders interaction with its own perturbation field exerts a self-force combining secular dissipative inspiral with conservative frequency shifts~\cite{mino1997,quinn1997}. Because curvature backscattering carries perturbations inside the null cone (the ``tail'' effect)~\cite{ppv2011}, this self-force depends on the particle's entire causal past history, while the bare point-particle field itself diverges on the worldline. Producing phase-accurate waveforms thus requires both regularizing the divergent field and coupling the resulting history-dependent self-force back into long-term orbital evolution.

To regularize the divergent retarded field and isolate the finite gradient that drives the self-force, three main strategies have been developed. Mode-sum regularization decomposes the bare retarded field gradient into spherical-harmonic modes, evaluates their finite one-sided limits at the particle, and subtracts analytical regularization parameters mode by mode~\cite{barackori2000,barack2002,dmw2003}. The effective-source approach uses a local analytic approximation to the Detweiler--Whiting singular field~\cite{dw2003} as a puncture. Subtracting the wave operator acting on this puncture from the point-particle source yields an equation for the residual field~\cite{bg2007,vega2008,vega2011}. The truncation order sets the differentiability of this residual field at the particle and, at sufficiently high order, ensures that its gradient matches that of the regular field. Worldtube excision instead excludes a narrow tube around the worldline from the numerical grid, evolving the full field outside and matching it across the tube wall to an interior analytical model (a local puncture plus a smooth Taylor expansion) whose dynamically determined regular coefficients supply the self-force~\cite{dhesi2021,wittek2023}.

These regularization techniques have matured across both scalar-charge models (which retain the point singularity and tail effect without metric gauge subtleties) and gravitational perturbations. In the scalar sector, frequency-domain solvers established high-precision circular-orbit self-forces~\cite{warburtonbarack2010} and effective-source formulations~\cite{warburton2014}, later extended to eccentric orbits~\cite{leather2023}. More recent frequency-domain scalar studies have introduced hyperboloidal multidomain spectral solvers for circular Schwarzschild orbits~\cite{pm2024} and adaptive discontinuous-Galerkin elliptic $m$-mode solvers for circular equatorial Kerr orbits~\cite{vu2026}. In the time domain, $(1+1)$-dimensional codes evolve spherical-harmonic $(\ell,m)$ modes~\cite{vega2008,heffernan2018}, alongside multidomain pseudospectral schemes for circular~\cite{canizares2009} and eccentric~\cite{canizares2010} Schwarzschild orbits. In $(2+1)$ dimensions, $m$-mode solvers treat circular Schwarzschild orbits~\cite{dolanbarack2011} as well as circular or highly eccentric equatorial Kerr orbits~\cite{dolan2011,thornburg2017}, whereas $(3+1)$-dimensional codes evolve the scalar field directly~\cite{diener2012,wittek2023}.

In the gravitational sector, Schwarzschild self-force calculations span eccentric-orbit time-domain~\cite{baracksago2010} and frequency-domain~\cite{akcay2013} solvers as well as circular-orbit frequency-domain effective sources~\cite{wardellwarburton2015}. Extending to eccentric equatorial Kerr orbits, van de Meent and Shah~\cite{vandemeent2015} determined the metric perturbation and redshift invariant, after which van de Meent~\cite{vandemeent2016} obtained the full gravitational self-force. On circular equatorial Kerr orbits, recent frequency-domain studies have computed energy fluxes from hyperboloidal Teukolsky solutions~\cite{cownden2026} and the first-order self-force from adaptive discontinuous-Galerkin Lorenz-gauge solvers~\cite{nishimura2026}. At second order, gravitational self-force theory and puncture formulations~\cite{pound2012,poundmiller2014,pound2017} have enabled complete quasicircular Schwarzschild effective sources~\cite{upton2026} and Teukolsky frameworks~\cite{leather2026}. Yet because all fixed-orbit calculations prescribe the worldline as a fixed input, they cannot by themselves test the orbital-evolution approximations invoked once self-force backreaction drives an actual inspiral.

To evolve the orbit under self-force backreaction, four main approaches have been developed. First, the adiabatic (0PA) approximation evolves the orbital constants of a nonresonant inspiral using orbit-averaged rates of change from the first-order dissipative self-force~\cite{mino2003,hughes2005,hinderer2008,isoyama2022}, neglecting conservative effects and orbital-timescale oscillations~\cite{ppn2005}. Second, the osculating-geodesic method represents a forced trajectory by its instantaneous tangent geodesic~\cite{poundpoisson2008}, accommodating effects such as spin-curvature coupling alongside orbit-averaged radiation reaction~\cite{drummond2024}. Interpolating the first-order self-force from tables of bound geodesics further retains conservative and oscillatory dissipative contributions~\cite{warburton2012,osburn2016,lynch2022}. However, evaluating the force from static-geodesic tables replaces the particle's true inspiral past with that of its current tangent geodesic~\cite{osburn2016}.

Third, the two-timescale (2TS) expansion separates fast orbital phases from slow radiation-reaction drift. The expansion incorporates the effects of the past inspiral order by order in the mass ratio~\cite{mino2008,hinderer2008,miller2021}. Away from resonances, first post-adiabatic (1PA) accuracy requires the oscillatory part of the first-order dissipative self-force~\cite{hinderer2008,osburn2014}, the first-order conservative self-force~\cite{poundpoisson2008,huerta2009,lackeos2012}, and orbit-averaged second-order dissipation~\cite{isoyama2013,burko2013,warburton2021}, with first-order worldline deviations entering the second-order source~\cite{barackpound2019,upton2026}. For quasicircular nonspinning binaries, Wardell \emph{et al.}~\cite{wardell2023} constructed 1PA waveforms using second-order fluxes at future null infinity~\cite{warburton2021}. However, their 1PAT1 model omits subleading horizon fluxes, gravitational-memory distortion of radiative modes, and energy-balance corrections~\cite{cunningham2025,upton2026}. Moreover, direct comparisons against numerical relativity have so far reached mass ratios of only $10{:}1$~\cite{wardell2023} and $20{:}1$~\cite{iglesias2026}. Verifying approximate waveforms deep in the extreme-mass-ratio regime therefore calls for an independent dynamical benchmark free of timescale separation and reference-geodesic expansions.

The fourth approach, self-consistent evolution, supplies this benchmark by integrating the field and particle equations simultaneously in the time domain, continuously updating the puncture and field along the true accelerated worldline~\cite{pound2010,diener2012,wittek2024}. It thereby avoids orbital averaging, timescale separation, and geodesic replacement of the past worldline. In the gravitational case, time-domain evolution of the coupled Lorenz-gauge equations on Schwarzschild spacetime~\cite{baracklousto2005,baracksago2007} can excite linearly growing pure-gauge modes in the monopole and even-parity dipole sectors~\cite{dolanbarack2013}. Consequently, self-consistent implementations have so far focused on $(3+1)$-dimensional scalar-charge models. Diener \emph{et al.}~\cite{diener2012} evolved eccentric Schwarzschild inspirals from vanishing initial residual-field data using a geodesic puncture~\cite{wardell2012}, resolving eccentricity oscillations and secular drift in the positional orbital elements. In a companion prescribed-geodesic test, however, high-frequency numerical noise in the self-force peaked near periastron at roughly $2\%$.

More recently, Wittek \emph{et al.}~\cite{wittek2024} combined worldtube excision with an accelerated puncture in \textsc{SpECTRE}, holding the particle on a circular geodesic for $1500M$ of field relaxation before gradually turning on the self-force. At effective mass ratio $\epsilon=0.005$ (in their notation), the particle completed $69$ orbits from $7.8M$ down to $6M$. In a separate convergence test at $\epsilon=0.01$ aligned at orbital frequency $\omega_0=0.2/M$, varying the initial worldtube radius produced phase differences of $0.2$--$1\,\mathrm{rad}$ over roughly $41$ orbits relative to the smallest ($0.2M$) tube. While these simulations confirmed the adiabatic limit and resolved post-adiabatic effects, sensitivity to the fitting-polynomial degree limited the extraction of individual post-adiabatic terms. Pushing direct $(3+1)$-dimensional evolutions well below the radian level poses steep computational challenges, since shrinking the worldtube or refining the three-dimensional grid rapidly inflates spatial-resolution and time-stepping costs.

To address these challenges, in this work, we employ the time-domain effective-source method~\cite{vega2008,vega2011,wardell2012,diener2012}. For self-consistent evolution, however, the effective-source method faces two further difficulties. First, the full effective source depends nonlinearly on the four-acceleration and its covariant derivatives. Through the self-force, these terms feed higher time derivatives of the field back into the wave equation. Second, the physical retarded field must be independent of the window function used to localize the puncture. While the residual field compensates exactly for any admissible window change when the full source is retained, truncating the source (e.g. geodesic source) along an accelerated worldline can break this cancellation and introduce a spurious window dependence into the self-force.
 
We resolve both difficulties by retaining the acceleration dependence of the source through first order in the effective mass ratio $\eta$, which closes the coupled system explicitly without introducing higher time derivatives. For slowly evolving quasicircular inspirals, as shown analytically in Appendix~\ref{app:pa-accuracy} and verified numerically in Sec.~\ref{sec:src-axis}, the source truncation error and the window dependence of the compensated source both enter at $O(\eta^2)$. This framework therefore preserves the complete 1PA orbital phase.

Within this framework, we decompose the field equation into a $(1+1)$-dimensional radial wave equation for each spherical-harmonic mode $(\ell,m)$. This modal decomposition separates radial and angular convergence and concentrates spatial resolution along one dimension. To maintain computational efficiency during long-term evolutions, we precompute compact source tables across the orbital parameter space, replacing on-the-fly angular projections with rapid local polynomial evaluations. Furthermore, to suppress startup transients, we initialize every mode from a stationary frequency-domain solution on the same spatial grid. Serving as the technical companion to our companion Letter~\cite{companionPRL}, this paper provides a comprehensive description and validation of this self-consistent self-force evolution framework.

This paper is organized as follows. Section~\ref{sec:effective-source-ch} formulates the accelerated effective source and truncated quotient-ring method. Section~\ref{sec:acc} develops our $(1+1)$-dimensional hyperboloidal time-domain and co-discretized frequency-domain solvers and benchmarks them on circular geodesics. Section~\ref{sec:selfconsistent} constructs the coupled self-consistent evolution system, linearized-acceleration source, two-tier Chebyshev source tables, and linear initial-data closure. Section~\ref{sec:results} complements Ref.~\cite{companionPRL} with strong-field orbital phase comparisons, linearized-source truncation tests, force-table phase-uncertainty propagation, discretization convergence checks, and dynamical rest-mass evolution, while Sec.~\ref{sec:discussion} summarizes our results and outlines extensions to gravitational self-force. Throughout, we use geometrized units ($G=c=1$), metric signature $(-,+,+,+)$.

\section{Effective Source}
\label{sec:effective-source-ch}

\subsection{Effective-source formulation}
\label{sec:effsource}
The scalar self-force is determined by the gradient of a suitably regularized scalar field evaluated at the particle's location. Consider a point particle carrying scalar charge $q$ moving along a timelike worldline $\gamma$ in a Schwarzschild background spacetime $(\mathcal{M}, g_{\alpha\beta})$ of mass $M$, parameterized by proper time $\tau$ as $z(\tau)$. The retarded scalar field $\Phi^{\mathrm{ret}}$ excited by the particle satisfies the inhomogeneous wave equation
\begin{equation}
\Box\Phi^{\mathrm{ret}}(x) = -4\pi q \int_{\gamma} \delta\bigl(x, z(\tau)\bigr)\,\mathrm{d}\tau,
\label{eq:kg}
\end{equation}
where $\Box \equiv g^{\alpha\beta}\nabla_{\alpha}\nabla_{\beta}$ is the covariant wave operator associated with the Levi-Civita connection $\nabla_{\alpha}$, and $\delta(x,z)$ denotes the invariant four-dimensional Dirac distribution with respect to $g_{\alpha\beta}$. Owing to backscattering off the background curvature, the particle's motion is influenced by the retarded field $\Phi^{\mathrm{ret}}$ generated along its causal past. Formally, this self-force takes the projection of the field gradient orthogonal to the particle's four-velocity~\cite{detweiler2001},
\begin{equation}
F^{\alpha} = q\,\mathsf{P}^{\alpha\beta}\nabla_{\beta}\Phi^{\mathrm{ret}}\big|_{x_{p}},
\qquad x_{p} \equiv z(\tau),
\label{eq:f-formal}
\end{equation}
where $u^{\alpha} = \mathrm{d}z^{\alpha}/\mathrm{d}\tau$ is the four-velocity and $\mathsf{P}^{\alpha\beta} \equiv g^{\alpha\beta} + u^{\alpha}u^{\beta}$ is the orthogonal projection operator satisfying $\mathsf{P}^{\alpha\beta}u_{\beta} = 0$. Because $\Phi^{\mathrm{ret}}$ diverges at $x_{p}$ as $1/\varepsilon$, where $\varepsilon$ measures the geodesic distance from the worldline, $\nabla_{\beta}\Phi^{\mathrm{ret}}|_{x_{p}}$ is ill-defined, and regularization is required to isolate and remove the singular behavior from $\Phi^{\mathrm{ret}}$.

To perform this regularization, we adopt the effective-source approach~\cite{vega2011}, founded on the Detweiler--Whiting (DW) decomposition~\cite{dw2003}. Within a tubular neighborhood $\mathcal{N}_{p}$ of the worldline, the retarded field is split as
\begin{equation}
\Phi^{\mathrm{ret}} = \Phi^{R} + \Phi^{S},
\label{eq:dw}
\end{equation}
where the singular field $\Phi^{S}$ and the regular field $\Phi^{R}$ respectively satisfy inhomogeneous and homogeneous wave equations inside $\mathcal{N}_{p}$:
\begin{align}
\Box\Phi^{S} &= -4\pi q \int_{\gamma} \delta\bigl(x, z(\tau)\bigr)\,\mathrm{d}\tau,
\qquad x \in \mathcal{N}_{p},
\label{eq:sing-inhom} \\
\Box\Phi^{R} &= 0,
\qquad x \in \mathcal{N}_{p}.
\label{eq:reg-hom}
\end{align}
Here $\Phi^{S}$ captures the entire $1/\varepsilon$ singularity of the retarded field at $x_{p}$, whereas $\Phi^{R}$ remains smooth across the worldline. The crucial property of the DW split is that $\Phi^{S}$ exerts no self-force on the particle; the physical self-force arises entirely from $\Phi^{R}$~\cite{dw2003}. Replacing $\Phi^{\mathrm{ret}}$ by $\Phi^{R}$ in Eq.~\eqref{eq:f-formal} yields the regularized self-force
\begin{equation}
F^{\alpha} = q\,\mathsf{P}^{\alpha\beta}\nabla_{\beta}\Phi^{R}\big|_{x_{p}}.
\label{eq:f-regular}
\end{equation}

In principle, Eq.~\eqref{eq:kg} can be recast as a two-domain boundary-value problem coupled across the inner and outer faces $\partial\mathcal{N}_{p}^{\pm}$ of the worldtube boundary, with purely outgoing radiation at future null infinity $\mathcal{I}^{+}$:
\begin{equation}
\begin{aligned}
&\begin{cases}
\Box\Phi^{R} = 0, & x \in \mathcal{N}_{p}, \\
\Box\Phi^{\mathrm{ret}} = 0, & x \notin \mathcal{N}_{p},
\end{cases} \\[4pt]
&\bigl(\Phi^{R} + \Phi^{S}\bigr)\big|_{\partial\mathcal{N}_{p}^{-}}
= \Phi^{\mathrm{ret}}\big|_{\partial\mathcal{N}_{p}^{+}},
\quad \Phi^{\mathrm{ret}}\ \text{outgoing at}\ \mathcal{I}^{+}.
\end{aligned}
\label{eq:two-region}
\end{equation}
In practice, however, solving Eq.~\eqref{eq:two-region} directly encounters two obstacles. First, $\Phi^{S}$ generally lacks an exact closed-form expression; one must instead construct a local analytical expansion $\tilde\Phi^{S}$ around the worldline truncated at finite order,
\begin{equation}
\Phi^{S} = \tilde\Phi^{S} + O(\varepsilon^{n}) \qquad (n \ge 2).
\label{eq:trunc-relation}
\end{equation}
Second, because $\tilde\Phi^{S}$ is defined only in a neighborhood of the particle, evolving separate interior and exterior fields across a shared moving interface is numerically cumbersome for two reasons: the moving tubular surface $\partial\mathcal{N}_{p}$ does not align with fixed grid nodes, necessitating off-grid interpolation across the interface, and the truncation error of $\tilde\Phi^{S}$ grows with $\varepsilon$ to reach its maximum precisely on $\partial\mathcal{N}_{p}$, from which it propagates inward to contaminate the field at the particle~\cite{wittek2023}.

Both difficulties are avoided by introducing a smooth window function $W$ to extend $\tilde\Phi^{S}$ globally, defining the puncture field $\Phi^{P}$ and the residual field $\Phi^{\res}$ as
\begin{equation}
\Phi^{P} := W\tilde\Phi^{S}, \qquad
\Phi^{\res} := \Phi^{\mathrm{ret}} - \Phi^{P} = \Phi^{\mathrm{ret}} - W\tilde\Phi^{S},
\label{eq:modulated}
\end{equation}
with the support of $W$ compactly contained inside $\mathcal{N}_{p}$. Because both $\Phi^{P}$ and its gradient vanish identically on $\partial\mathcal{N}_{p}$, the interface matching condition in Eq.~\eqref{eq:two-region} is satisfied automatically without explicitly tracking boundary values on a worldtube. $\Phi^{\res}$ reduces to $\Phi^{\mathrm{ret}}$ outside the window and coincides with $\Phi^{R}$ at the particle, allowing a single field variable $\Phi^{\res}$ to cover the entire computational domain. To ensure that windowing leaves the self-force unchanged, $W$ is required to satisfy three conditions~\cite{poisson2011,vega2008}:
\begin{enumerate}
\item Flatness near the particle: $W = 1 + \delta W$ with $\delta W = O(\varepsilon^{n_{W}})$ and $\nabla_{\alpha}\delta W = O(\varepsilon^{n_{W}-1})$ for $n_{W} \ge 3$;
\item Smoothness: $W \in C^{\infty}(\mathcal{M})$;
\item Compact support: $\operatorname{supp} W \Subset \mathcal{N}_{p}$.
\end{enumerate}
Under these conditions, the gradient of $\Phi^{\res}$ near the worldline expands as
\begin{equation}
\begin{aligned}
\nabla_{\alpha}\Phi^{\res}
&= \nabla_{\alpha}\bigl(\Phi^{\mathrm{ret}} - \tilde\Phi^{S}\bigr)
- (\nabla_{\alpha}\delta W)\,\tilde\Phi^{S} - \delta W\,\nabla_{\alpha}\tilde\Phi^{S} \\[2pt]
&= \nabla_{\alpha}\bigl(\Phi^{\mathrm{ret}} - \Phi^{S}\bigr)
- (\nabla_{\alpha}\delta W)\,\tilde\Phi^{S} - \delta W\,\nabla_{\alpha}\tilde\Phi^{S} \\
&\quad + \nabla_{\alpha}\bigl(\Phi^{S} - \tilde\Phi^{S}\bigr) \\[2pt]
&= \nabla_{\alpha}\Phi^{R} + O(\varepsilon^{n_{W}-2}) + O(\varepsilon^{n-1}).
\end{aligned}
\label{eq:grad-split}
\end{equation}
For $n \ge 2$ and $n_{W} \ge 3$, the remainder vanishes as $\varepsilon \to 0$, giving
\begin{equation}
\nabla_{\alpha}\Phi^{\res}\big|_{x_{p}} = \nabla_{\alpha}\Phi^{R}\big|_{x_{p}}
\quad\Longrightarrow\quad
F^{\alpha} = q\,\mathsf{P}^{\alpha\beta}\nabla_{\beta}\Phi^{\res}\big|_{x_{p}}.
\label{eq:force-invariance}
\end{equation}
Dividing $F^{\alpha}$ by the particle's dynamical mass $\mu$ then yields its four-acceleration,
\begin{equation}
a^{\alpha} \equiv D_{\tau}u^{\alpha} = \frac{F^{\alpha}}{\mu}
= \frac{q}{\mu}\,\mathsf{P}^{\alpha\beta}\nabla_{\beta}\Phi^{\res}\Big|_{x_{p}},
\label{eq:acc-def}
\end{equation}
where $D_{\tau} \equiv u^{\alpha}\nabla_{\alpha}$ denotes the covariant derivative along the worldline. The first equality is the kinematic definition of $a^{\alpha}$, and the last expresses it directly in terms of the projected gradient of $\Phi^{\res}$.

Obtaining the regularized self-force thus reduces to solving a global wave equation for $\Phi^{\res}$,
\begin{equation}
\Box\Phi^{\res} = \mathcal{S}, \qquad x \in \mathcal{M},
\label{eq:res-eq}
\end{equation}
driven by the effective source
\begin{equation}
\mathcal{S} \equiv -4\pi q \int_{\gamma} \delta\bigl(x, z(\tau)\bigr)\,\mathrm{d}\tau
- \Box\bigl(W\tilde\Phi^{S}\bigr).
\label{eq:seff-def}
\end{equation}
Once the singular part of $\Box\tilde\Phi^{S}$ cancels the point-particle delta distribution, the remaining puncture-truncation and window-derivative terms in Eq.~\eqref{eq:seff-def} scale near the worldline as $O(\varepsilon^{n-2})$ and $O(\varepsilon^{n_{W}-3})$, respectively. For the fifth-order puncture ($n=4$) and window ($n_{W}=8$) constructed in Sec.~\ref{sec:singfield}, both remainders vanish at $x = x_{p}$, giving
\begin{equation}
\mathcal{S}(x) =
\begin{cases}
0, & x = x_{p}, \\[2pt]
-\Box\bigl(W\tilde\Phi^{S}\bigr), & x \ne x_{p}.
\end{cases}
\label{eq:seff-piecewise}
\end{equation}

\subsection{Effective source with acceleration}
\label{sec:singfield}

We construct the truncated singular field $\tilde\Phi^{S}$ via the Haas-Poisson method~\cite{haas2006}, retaining terms through $O(\varepsilon^{3})$ (corresponding to a fifth-order singular field starting from $\varepsilon^{-1}$) and incorporating nongeodesic acceleration. To separate geodesic and acceleration effects, we write the singular field as the sum of two retained pieces and a truncation remainder,
\begin{equation}
\begin{aligned}
&\Phi^{S}\bigl[x; z(\tau), u, a, j, s, c\bigr] \\
&\quad = \tilde\Phi^{S}_{\mathrm{geo}}\bigl[x; z(\tau), u\bigr] \\
&\qquad + \tilde\Phi^{S}_{\mathrm{acc}}\bigl[x; z(\tau), u, a, j, s, c\bigr]
+ O(\varepsilon^{4})\,,
\end{aligned}
\label{eq:phiS-split}
\end{equation}
where $\tilde\Phi^{S}_{\mathrm{geo}}$ contains purely geodesic contributions, while $\tilde\Phi^{S}_{\mathrm{acc}}$ accounts for all acceleration-dependent terms. Here, the jerk $j^{\alpha}$, snap $s^{\alpha}$, and crackle $c^{\alpha}$ are defined recursively from the four-acceleration in Eq.~\eqref{eq:acc-def} by
\begin{equation}
j^{\alpha} \equiv D_{\tau}a^{\alpha}\,, \quad
s^{\alpha} \equiv D_{\tau}j^{\alpha}\,, \quad
c^{\alpha} \equiv D_{\tau}s^{\alpha}\,.
\label{eq:jet-def}
\end{equation}
In our fixed-Schwarzschild-time expansion, the crackle $c^{\alpha} = D_{\tau}^{3}a^{\alpha}$ first contributes at $O(\varepsilon^{3})$.
The covariant expansion of $\tilde\Phi^{S}_{\mathrm{geo}}$ is given in Eq.~(4.1) of Ref.~\cite{how2012}, while the covariant expression for $\tilde\Phi^{S}_{\mathrm{acc}}$ is generated by our symbolic-algebraic implementation.

Throughout the remainder of this paper, we denote this fifth-order accelerated puncture by \textbf{P5A} (where ``P'' stands for puncture, ``5'' indicates the fifth-order truncation through $\varepsilon^{3}$, and ``A'' denotes acceleration) and the resulting effective source by \textbf{S5A}. Retaining only the geodesic part $\tilde\Phi^{S}_{\mathrm{geo}}$ defines the geodesic puncture \textbf{P5} and its effective source $\mathcal S_{\rm geo}$ (\textbf{S5}). Unless explicitly labeled, $\tilde\Phi^{S}$ and $\mathcal{S}$ refer to the accelerated P5A puncture and S5A source.

Expanding the wave operator in Eq.~\eqref{eq:seff-def} gives
\begin{equation}
\begin{aligned}
\mathcal{S}
&= \Bigl(-W\,\Box\tilde\Phi^{S} - 4\pi q \int_{\gamma} \delta\,\mathrm{d}\tau\Bigr) \\
&\quad - \Bigl(2\,\nabla_{\alpha}W\,\nabla^{\alpha}\tilde\Phi^{S} + \tilde\Phi^{S}\,\Box W\Bigr) \\
&= O(\varepsilon^{2}) + O(\varepsilon^{n_{W}-3}), \qquad \varepsilon \to 0,
\end{aligned}
\label{eq:seff-trunc}
\end{equation}
where $n_{W}$ is the flatness order of the window function near the particle. Preventing the window function from introducing artificial singular structure requires the window-induced terms to be subleading relative to the puncture truncation residual, i.e., $n_{W} - 3 > 2$, or $n_{W} > 5$. Under this condition, $\mathcal{S}$ scales at leading order as $O(\varepsilon^{2})$ near $x_{p}$ and is smooth everywhere else. Consequently, $\mathcal{S}$ possesses $C^{1}$ regularity (both $\mathcal{S}$ and its first derivatives are continuous, whereas second derivatives are discontinuous). The residual field satisfies $\Phi^{\res} \in C^{3}$, ensuring that its gradient $\nabla_{\alpha}\Phi^{\res}$ is $C^{2}$. Consequently, $\nabla_{\alpha}\Phi^{\res}|_{x_{p}}$ is well-defined and yields the exact regularized self-force upon direct differentiation.

In this paper, we choose a super-Gaussian radial profile for the window function in Schwarzschild coordinates $(t, r, \theta, \phi)$
\begin{equation}
W(\Delta r) = \exp\!\Bigl[-\Bigl(\frac{\Delta r}{\sigma_W}\Bigr)^{n_{W}}\Bigr]\,,
\qquad \Delta r = r - r_{p}\,,
\label{eq:window}
\end{equation}
where $r_{p}$ is the particle's radial coordinate, $\sigma_W$ sets the window width, and $n_{W}$ controls how rapidly $W$ and $\partial_{r}W$ approach $1$ and $0$ as $\Delta r \to 0$. Throughout this work, we fix $n_W=8$ and set $\sigma_W=2M$, except in the window-width tests of Sec.~\ref{sec:src-axis}. Outside a finite radial support around $r_{p}$ (well inside the interior domain $\rho \le \rho_{L}$ of Sec.~\ref{sec:td}), this super-Gaussian profile decays below double-precision roundoff and is truncated identically to zero, satisfying the compact-support condition numerically. 


\begin{figure}[tbp]
\centering
\includegraphics[width=\columnwidth]{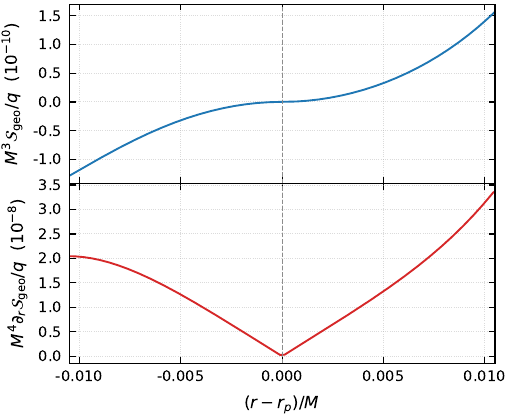}
\caption{Effective source and its first radial derivative in the immediate vicinity of the particle ($r_{p} = 10M$, S5 source), plotted against $\Delta r/M=(r-r_p)/M$ for $|\Delta r|\lesssim 0.01M$: (a) $M^{3}\mathcal{S}_{\rm geo}/q$ and (b) $M^{4}\partial_{r}\mathcal{S}_{\rm geo}/q$. Both curves are continuous across $\Delta r = 0$, confirming $\mathcal{S}_{\rm geo} \in C^{1}$ at the worldline.}
\label{fig:source-reg}
\end{figure}

\subsection{Quotient-ring method for effective source}
\label{sec:quotient-ring}
Evaluating the S5A effective source through Eq.~\eqref{eq:seff-def} requires applying the wave operator to a fifth-order singular field. In a conventional symbolic pipeline, this inevitably involves manipulating massive analytic expressions. When expanded in coordinates, the intermediate expressions for the singular field already span roughly $6\times10^{7}$ expression-tree nodes at order $\varepsilon^{2}$ and escalate to the $10^{9}$ regime at $\varepsilon^{3}$. Consequently, evaluating a single precomputed source table consisting of $25\times15\times193$ projection records on a $768\times2048$ angular grid (roughly $10^{11}$ quadrature points; see Sec.~\ref{sec:sourcetable}) would require $\sim10^{9}$ operations per point. This leads to a prohibitive total computational cost of $\sim10^{20}$ operations. 


Although several approaches  have been proposed to circumvent this intractable coordinate-based polynomial expansion, each of these methods relies on assumptions that conflict with generic time-domain self-consistent evolution. Specifically, comoving frame techniques and order-by-order punctures have pushed the singular field to $\mathcal{O}(\varepsilon^{14})$ \cite{bourg2024}, yet these remain restricted to circular scalar geodesics. Similarly, methods involving the decomposition of tensorial singular fields into scalar modes \cite{zhang2025} or the analytical shrinking of worldtubes via jump conditions \cite{zhang2026} avoid the proliferation of coordinate formulas, but are currently limited to geodesic worldlines or necessitate specialized spatial discretizations to track moving discontinuities. Finally, frequency-domain effective-source techniques \cite{warburton2014} provide an alternative, yet they fundamentally rely on orbital periodicity, a property that breaks down during the aperiodic inspirals characteristic of generic binary systems.


In this paper, to avoid directly computing the massive expressions, we adopt a \emph{quotient-ring} method. Because both the puncture $\tilde\Phi^{S}$ and the effective source $\mathcal{S}$ are constructed from Synge's world function $\sigma(x, x')$ and its derivatives, expanding $\sigma(x, x')$ symbolically in coordinate differences and differentiating the resulting rational and radical formulas is the direct cause of combinatorial expression swell. Instead of expanding expressions symbolically and truncating only at the end, we perform all algebra inside truncated quotient rings where high-order powers vanish identically. At each evaluation point, $\sigma(x, x')$, its coordinate derivatives, and every derived quantity are represented not as explicit coordinate formulas, but simply as fixed-length numerical tuples of series coefficients, namely, ring elements.

For two ring elements as truncated series $a = \sum_{i} a_{i}\varepsilon^{i}$ and $b = \sum_{j} b_{j}\varepsilon^{j}$ (with scalar coefficients $a_{i}, b_{j}$, distinct from the four-acceleration $a^{\alpha}$ of Sec.~\ref{sec:singfield}), the coefficients $c_{k}$ of their product $ab$, reciprocal $a^{-1}$ ($a_{0} \ne 0$), and square root $\sqrt{a}$ ($a_{0} > 0$, after factoring out any even leading power of $\varepsilon$) can be computed order by order through closed recurrences (see Appendix~\ref{app:recurrences} for details)
\begin{equation}
\begin{aligned}
c=a\cdot b : \qquad c_{k} &= \sum_{i+j=k} a_{i}b_{j}\,, \\
c=a^{-1} : \qquad c_{k} &= -\frac{1}{a_{0}} \sum_{1 \le j \le k} a_{j}c_{k-j}\,, \\
c=\sqrt{a} : \qquad c_{k} &= \frac{1}{2c_{0}}\Bigl(a_{k} - \sum_{1 \le j \le k-1} c_{j}c_{k-j}\Bigr)\,.
\end{aligned}
\label{eq:ring-recurrences}
\end{equation}
Here the reciprocal and square-root recurrences apply for $k\ge1$, initialized by $c_0=1/a_0$ and $c_0=\sqrt{a_0}$, respectively. To evaluate trigonometric functions such as $\sin a$ and $\cos a$ in the same manner, we match coefficients in $(\sin a)' = (\cos a)a'$ and $(\cos a)' = -(\sin a)a'$, where primes denote $\mathrm{d}/\mathrm{d}\varepsilon$. Since every operation acts directly on these short coefficient tuples and discards high-order terms on the fly, the quotient-ring arithmetic avoids forming huge intermediate expressions.  

To compute the expansion coefficients of $\tilde\Phi^{S}$ and $\mathcal{S}$ through $\varepsilon^3$ and $\varepsilon^2$, respectively, we recursively propagate the numerical series coefficients from $\sigma(x, x')$ via the quotient-ring arithmetic introduced above. Consequently, the prohibitive symbolic coordinate expansions are never constructed explicitly. Both the memory footprint and operation count per point remain bounded by the truncation order, as in standard formal power-series arithmetic~\cite{knuth1997}, Taylor-coefficient propagation~\cite{neidinger2013}, and forward-mode automatic differentiation~\cite{griewank2008}.

Crucially, this truncated arithmetic introduces no algebraic approximation beyond the chosen truncation order. For regular series, the canonical projection from the formal power-series ring $\mathbb{R}[[\varepsilon]]$ onto the quotient ring $\mathbb{R}[[\varepsilon]]/(\varepsilon^{N+1})$ is a ring homomorphism, while singular Laurent quantities carrying negative powers of $\varepsilon$ are factored as $a(\varepsilon) = \varepsilon^{v}u(\varepsilon)$ ($v \in \mathbb{Z}$, $u(0) \neq 0$) before applying truncated arithmetic to the normalized unit series $u(\varepsilon)$ with sufficient relative degree $N$ to absorb valuation shifts (Appendix~\ref{app:recurrences}). Operating directly on these truncated series therefore yields the exact same coefficients through $\varepsilon^{3}$ as expanding to infinite order and truncating afterward; any approximation enters solely through selecting the physical puncture truncation order $\varepsilon^{3}$.

Based on this quotient-ring method, we generate the effective-source up to $\varepsilon^{2}$. Figure~\ref{fig:source-reg} illustrates the geodesic effective-source and the $C^{1}$ regularity across the particle's radial location. Along a radial line passing through the particle, both $\mathcal{S}_{\rm geo}$ and $\partial_{r}\mathcal{S}_{\rm geo}$ are continuous at $\Delta r = 0$, while $\partial_{r}\mathcal{S}_{\rm geo}$ exhibits a corner corresponding to a discontinuous second derivative.

\section{\texorpdfstring{$(1+1)$-dimensional time-domain formalism and the accuracy of self-force on circular orbits}{(1+1)-dimensional time-domain formalism and the accuracy of self-force on circular orbits}}
\label{sec:acc}


Unlike previous studies of self-consistent scalar charge self-force evolution based on $(3+1)$-dimensional time-domain (TD) frameworks~\cite{diener2012,wittek2024}, we adopt a $(1+1)$-dimensional TD formalism. By decomposing the field into spherical harmonics, we treat the angular dependence analytically, thereby reducing the system to $(1+1)$-dimensional partial differential equations (PDEs) in $(t, r)$. The total self-force is then reconstructed by summing the individual $(\ell, m)$ modes.

This $(1+1)$-dimensional scheme offers several numerical advantages over $(3+1)$-dimensional approaches. First, for a fixed computational budget of $N$ spatial degrees of freedom, the scheme concentrates all grid points on radial resolution rather than distributing them across angular coordinates. Second, it facilitates the use of hyperboloidal compactification, which eliminates outer-boundary reflections. Finally, while $(3+1)$-dimensional schemes typically start from zero-data initial conditions, necessitating a lengthy relaxation stage before the self-force is fully established, our $(1+1)$-dimensional approach allows us to initialize the system with a frequency-domain solution. This initialization effectively mitigates contamination from prompt junk radiation and the slowly decaying power-law tail (see Sec.~\ref{sec:precision}).



\subsection{\texorpdfstring{$(1+1)$-dimensional time-domain hyperboloidal compactification formalism}{(1+1)-dimensional time-domain hyperboloidal compactification formalism}}
\label{sec:td}
We expand the residual field in scalar spherical harmonics as
\begin{equation}
\Phi^{\res}(t, r, \theta, \phi) = \frac{1}{r}\sum_{\ell m} \Psi_{\ell m}(t, r)\,Y_{\ell m}(\theta, \phi)\,.
\label{eq:sh-decomp}
\end{equation}
We further transform the radius $r$ to the tortoise coordinate with $\mathrm{d}r/\mathrm{d}r_{*} = f \equiv 1 - 2M/r$
\begin{equation}
r_{*} = r + 2M\ln\!\Bigl(\frac{r}{2M} - 1\Bigr)\,.
\label{eq:tortoise}
\end{equation}
The $(1+1)$-dimensional time-domain equation for $\Psi_{\ell m}(t, r)$ is given by
\begin{equation}
\partial_{t}^{2}\Psi_{\ell m} - \partial_{r_{*}}^{2}\Psi_{\ell m} + V_{\ell}(r)\,\Psi_{\ell m} =- q_{\ell m}(t, r)\,,
\label{eq:mode-td}
\end{equation}
where 
\begin{equation}
q_{\ell m}(t, r) = (r - 2M)\int \mathcal{S}\,Y^{*}_{\ell m}\,\mathrm{d}\Omega\,,
\label{eq:modal-proj}
\end{equation}
and the potential $V_{\ell}(r)$ is given by
\[
V_{\ell}(r) = f\Bigl[\frac{\ell(\ell+1)}{r^{2}} + \frac{2M}{r^{3}}\Bigr]\,.
\]

To eliminate spurious reflections from the outer boundary we employ a hyperboloidal compactification~\cite{zenginoglu2008}, while retaining a uniform tortoise grid in the region where the particle moves and the self-force is computed. These two requirements are reconciled by a two-domain scheme: \begin{enumerate} \item \textbf{Interior domain} ($\rho \le \rho_{L}$): it contains the particle trajectory, and there the radial coordinate coincides identically with the tortoise coordinate, $\rho \equiv r_{*}$, so that $\mathrm{d}\rho=\mathrm{d}r_{*}=\mathrm{d}r/f(r)$ and $r=r_{0}(\rho)$. \item \textbf{Outer layer} ($\rho_{L}<\rho<\rho_{\mathcal{I}}$): the exterior region $r\in[r_{L},\infty)$ is mapped onto the finite interval $\rho\in[\rho_{L},\rho_{\mathcal{I}})$, so that future null infinity $\mathcal{I}^{+}$ is brought to the finite coordinate location $\rho_{\mathcal{I}}$, where $r(\rho)\to\infty$. \end{enumerate} 
The map $r(\rho)$ is prescribed as 
\begin{equation} 
\begin{aligned} r(\rho) &= \begin{cases} r_{0}(\rho), & \!\!\delta\rho \le 0, \\[2pt]
r_{0}(\rho) + b(\rho)[r_{a}(\rho)-r_{0}(\rho)], & \!\!0 < \delta\rho < \tfrac{1}{2}W_{\rho}, \\[2pt]
r_{a}(\rho), & \!\!\tfrac{1}{2}W_{\rho} \le \delta\rho < W_{\rho}, \end{cases} \\[4pt] 
r_{a}(\rho) &= r_{L} + \frac{a_{s} f_{L}\,\delta\rho}{1-(\delta\rho/W_{\rho})^{4}} + \frac{M f_{L}}{r_{L}^{2}}\,(\delta\rho)^{2}\,, \\[2pt]
b(\rho) &= \Bigl[1+\exp\Bigl(\frac{1-2\varsigma}{\varsigma(1-\varsigma)}\Bigr)\Bigr]^{-1}\,,
\end{aligned} \label{eq:areal}
\end{equation}
where $\delta\rho \equiv \rho - \rho_{L}$, $\varsigma \equiv 2\delta\rho/W_{\rho}$, $W_{\rho} = \rho_{\mathcal{I}} - \rho_{L}$ is the width of the compactified layer, $r_{L} = r_{0}(\rho_{L})$, $f_{L} = f(r_{L})$, and $r_{0} \equiv r_{*}^{-1}$ denotes the inverse function of the tortoise coordinate. The parameter $a_{s}$ is a dimensionless constant, for which we take $a_{s} = 16$.

We next introduce a time coordinate $T$ in the region ($r > 2M$) via a height function $\tilde{h}(\rho)$,
\begin{equation}
T = t - \tilde{h}(\rho)\,.
\label{eq:hyp-time}
\end{equation}
To keep outgoing radial null rays propagating at unit coordinate speed in $(T, \rho)$ while matching $T = t$ in the interior domain, we impose the characteristic-preserving condition
\begin{equation}
t - r_{*}(\rho) = T - \rho\,,
\label{eq:char-preserving}
\end{equation}
which determines the height function as
\begin{equation}
\tilde{h}(\rho) = r_{*}(\rho) - \rho\,.
\label{eq:height}
\end{equation}
Transforming radial derivatives from $(t, r_{*})$ to $(T, \rho)$ then introduces two first-order geometric coefficients: the spatial compression factor (Jacobian) $K(\rho)$ fixed by the radial map~\eqref{eq:areal}, and the slice boost $H(\rho)$ fixed by $\tilde{h}(\rho)$,
\begin{equation}
\begin{aligned}
K(\rho) &\equiv \frac{\mathrm{d}\rho}{\mathrm{d}r_{*}} = \frac{f\bigl(r(\rho)\bigr)}{r'(\rho)}\,,\\ 
H(\rho) &\equiv \frac{\mathrm{d}\tilde{h}}{\mathrm{d}r_{*}} = K(\rho)\,\tilde{h}'(\rho) = 1 - K(\rho)\,,
\end{aligned}
\label{eq:jacobians}
\end{equation}
where a prime denotes $\mathrm{d}/\mathrm{d}\rho$. In the interior domain ($\rho \le \rho_{L}$), $\rho = r_{*}$, so $\tilde{h} = 0$, $K = 1$, and $H = 0$, and the $T = \mathrm{const}$ slices coincide identically with constant-$t$ Schwarzschild hypersurfaces. Across $\rho = \rho_{L}$, $\tilde{h}$, $K$, and $H$ transition $C^{\infty}$-smoothly into a hyperboloidal layer ($\rho_{L} < \rho < \rho_{\mathcal{I}}$) throughout which $0 < K(\rho) < 1$ and $0 < H(\rho) < 1$, keeping the $T = \mathrm{const}$ foliation strictly spacelike,
\[
g^{\alpha\beta}\nabla_{\alpha}T\,\nabla_{\beta}T = -(1-H^{2})/f < 0\,.
\]
As $\rho \to \rho_{\mathcal{I}}^{-}$, $K(\rho) = 1 - H(\rho) = O\bigl((\rho_{\mathcal{I}} - \rho)^{2}\bigr) \to 0$, so the slices smoothly intersect future null infinity $\mathcal{I}^{+}$ at finite retarded time $t - r_{*} = T - \rho_{\mathcal{I}}$.

Introducing the auxiliary time-derivative variable $\Pi_{\ell m}(T, \rho) \equiv \partial_{T}\Psi_{\ell m}(T, \rho)$ and transforming derivatives from $(t, r_{*})$ to $(T, \rho)$ via $\partial_{t} = \partial_{T}$ and $\partial_{r_{*}} = -H\,\partial_{T} + K\,\partial_{\rho}$ casts Eq.~\eqref{eq:mode-td} into the first-order-in-time, second-order-in-space hyperbolic system
\begin{equation}
\begin{aligned}
\partial_{T}\Psi_{\ell m} &= \Pi_{\ell m}\,, \\[2pt]
\partial_{T}\Pi_{\ell m} &= \frac{1}{1+H}\Bigl[-2H\,\partial_{\rho}\Pi_{\ell m}
+ (1-H)\,\partial_{\rho}^{2}\Psi_{\ell m} \\
&\quad - H'(\Pi_{\ell m} + \partial_{\rho}\Psi_{\ell m})
- \frac{V_{\ell}}{K}\Psi_{\ell m} - \frac{q_{\ell m}}{K}\Bigr]\,.
\end{aligned}
\label{eq:td-system}
\end{equation}

Factoring the principal part of Eq.~\eqref{eq:td-system} shows that the outgoing characteristic variable $w_{+} \equiv (1+H)\Pi_{\ell m} - K\,\partial_{\rho}\Psi_{\ell m}$ and the ingoing characteristic variable $w_{-} \equiv \Pi_{\ell m} + \partial_{\rho}\Psi_{\ell m}$ propagate with coordinate speeds
\begin{equation}
c_{+} = \frac{K}{1-H} = 1\,, \qquad
c_{-} = -\frac{K}{1+H} = -\frac{K}{2-K}\,.
\label{eq:char-speeds}
\end{equation}
In the interior domain ($K = 1, H = 0$), $(c_{+}, c_{-}) = (1, -1)$ and $w_{\pm} = \Pi_{\ell m} \mp \partial_{\rho}\Psi_{\ell m}$. Across the entire domain, unit outgoing speed ($c_{+} = 1$) maps monochromatic outgoing waves of frequency $\omega$ according to Eq.~\eqref{eq:char-preserving} as
\begin{equation}
e^{-\mathrm{i}\omega(t - r_{*})} = e^{-\mathrm{i}\omega(T - \rho)}\,,
\label{eq:phase-noblue}
\end{equation}
preserving a constant coordinate wavenumber $k_{\rho} = \omega$ all the way to $\rho = \rho_{\mathcal{I}}$ without asymptotic coordinate blueshift. Meanwhile, as $\rho \to \rho_{\mathcal{I}}^{-}$ ($K \to 0, H \to 1$), the ingoing speed $c_{-}$ vanishes, rendering $\mathcal{I}^{+}$ a pure outflow boundary that requires no external boundary condition. Because the window $W$ of the effective source has compact support inside the interior domain, $q_{\ell m}$ vanishes identically throughout the outer layer ($\rho > \rho_{L}$), while the $O\bigl((\rho_{\mathcal{I}} - \rho)^{2}\bigr)$ falloffs of $V_{\ell}$ and $K$ yield finite limits at $\mathcal{I}^{+}$,
\begin{equation}
\lim_{\rho \to \rho_{\mathcal{I}}^{-}} \frac{V_{\ell}}{K} = \frac{4\ell(\ell+1)}{a_{s} f_{L} W_{\rho}^{2}}\,,
\qquad
\lim_{\rho \to \rho_{\mathcal{I}}^{-}} \frac{q_{\ell m}}{K} = 0\,.
\label{eq:endpoint-limits}
\end{equation}
Together with $H(\rho_{\mathcal{I}}) = 1$ and $H'(\rho_{\mathcal{I}}) = 0$, Eq.~\eqref{eq:td-system} remains regular at $\rho = \rho_{\mathcal{I}}$, where the momentum evolution simplifies to the purely advective outflow form
\begin{equation}
\partial_{T}\Pi_{\ell m} = -\partial_{\rho}\Pi_{\ell m}
- \frac{2\ell(\ell+1)}{a_{s} f_{L} W_{\rho}^{2}}\,\Psi_{\ell m}\,.
\label{eq:endpoint-eq}
\end{equation}
Moreover, since outgoing waves suffer no coordinate blueshift in $\rho$, the above formalism achieves a uniform grid with a constant number of points per wavelength across the entire domain. 

In this paper, we truncate the inner domain at $\rho_{\min} = -60M$ (with $\rho_{L} = 280M$ and $\rho_{\mathcal{I}} = 310M$) and discretize $[\rho_{\min}, \rho_{\mathcal{I}}]$ on uniform nodes $\rho_{i} = \rho_{\min} + i h$ ($i = 0, \dots, N_{\rho}$) of spacing $h$. Using $K' = -H'$, we rewrite the spatial derivatives in Eq.~\eqref{eq:td-system} in energy-conserving split form,
\begin{align}
-2H\partial_{\rho}\Pi_{\ell m} - H'\Pi_{\ell m} &= -H\partial_{\rho}\Pi_{\ell m} - \partial_{\rho}(H\Pi_{\ell m})\,, \nonumber\\
(1 - H)\partial_{\rho}^{2}\Psi_{\ell m} - H'\partial_{\rho}\Psi_{\ell m} &= \partial_{\rho}(K\partial_{\rho}\Psi_{\ell m})\,, \nonumber
\end{align}
and approximate $\partial_{\rho}$ by a summation-by-parts (SBP)~\cite{mattsson2004,diener2007} finite-difference operator $D$ (eighth-order in the interior, fourth-order one-sided near boundaries) with dimensionless diagonal quadrature-weight matrix $\mathsf{W} = \operatorname{diag}(\mathsf{W}_{00}, \dots, \mathsf{W}_{N_{\rho}N_{\rho}})$. For each $(\ell, m)$ mode (suppressing mode indices), let $\boldsymbol\Psi$ and $\boldsymbol\Pi$ denote the nodal state vectors, an overdot denote $\partial_{T}$, $\mathsf{A} \equiv \operatorname{diag}(1+H) = \operatorname{diag}(2-K)$, $\mathcal{U}_{\ell} \equiv \operatorname{diag}(V_{\ell}/K)$ (using Eq.~\eqref{eq:endpoint-limits} at $\rho_{N_{\rho}}$), and $\boldsymbol{S}$ collect the nodal values of $q_{\ell m}/K$, with $H$ and $K$ acting diagonally. To damp the alternating grid mode annihilated by the centered interior stencil of $D$, both the TD evolution and the FD initial-data solve include the SBP stiffness operator $\mathcal{K}_{5}$~\cite{mattsson2004,diener2007}. For any nodal vector $\boldsymbol v$, we define the six-node undivided fifth difference and local average of $K_i=K(\rho_i)$ by
\[
 (\Delta_5\boldsymbol v)_b = \sum_{j=0}^{5} d_j v_{b+j}\,,\qquad
 \bar K_b = \frac{1}{6}\sum_{j=0}^{5} K_{b+j}\,,
\]
with $(d_0,\ldots,d_5)=(-1,5,-10,10,-5,1)$ and $b=0,\ldots,N_\rho-5$, and construct
\[
 \mathcal K_5 = \frac{1}{256h^2}\,\mathsf W^{-1}
 \Delta_5^{\mathsf T}\operatorname{diag}(\bar K_b)\Delta_5\,.
\]
This composite stencil spans eleven interior nodes; at node $i$, only rows $\max(0,i-5)\le b\le\min(i,N_\rho-5)$ contribute, requiring no ghost points at either boundary. Because $\bar K_b\ge 0$, $\mathcal{K}_{5}$ is positive semidefinite in the SBP inner product,
\[
 h\,\boldsymbol v^\dagger\mathsf W\mathcal K_5\boldsymbol v
 = \frac{1}{256h}\sum_{b=0}^{N_\rho-5}\bar K_b
 \left|(\Delta_5\boldsymbol v)_b\right|^2 \ge 0\,,
\]
and enters the momentum equation as a restoring term $-\mathcal K_5\boldsymbol\Psi$.

At the outflow boundary $\rho_{N_{\rho}} = \rho_{\mathcal{I}}$, where $K_{N_{\rho}} = 0$ and $H_{N_{\rho}} = 1$, we retain the full split-form SBP operator (including $\mathcal{K}_{5}$), whose one-sided stencil requires no additional boundary data. At $\rho_{0} = \rho_{\min}$ ($c_{\pm} = \pm 1$), the ingoing horizon condition $w_{+} = \Pi_{\ell m} - \partial_{\rho}\Psi_{\ell m} = 0$ is enforced weakly via a simultaneous approximation term (SAT)~\cite{diener2007} along $\boldsymbol{e}_{0} = (1, 0, \dots, 0)^{T}$, giving the semi-discrete system
\begin{equation}
\begin{aligned}
\dot{\boldsymbol\Psi} &= \boldsymbol\Pi\,, \\[2pt]
\mathsf{A}\dot{\boldsymbol\Pi}
&= -H D\boldsymbol\Pi - D(H\boldsymbol\Pi) + D(K D\boldsymbol\Psi) \\
&\quad - \mathcal{U}_{\ell}\boldsymbol\Psi - \mathcal{K}_{5}\boldsymbol\Psi - \boldsymbol{S}
- \boldsymbol{e}_{0}\frac{\Pi_{0} - (D\boldsymbol\Psi)_{0}}{h\,\mathsf{W}_{00}}\,,
\end{aligned}
\label{eq:sbp}
\end{equation}
which is integrated in time via classical fourth-order Runge--Kutta (RK4)~\cite{hairer1993}.

To determine the quantities for an off-grid particle on the equatorial plane,  we reconstruct $\Psi_{\ell m}$, $\Pi_{\ell m}$, and $\partial_{\rho}\Psi_{\ell m}$ at $(T, \rho_{p})$ using a ninth-degree ($C^{4}$) Hermite interpolation. This ten-condition scheme utilizes the function values and their first four $\rho$-derivatives from the two bounding nodes of the enclosing cell.

By exploiting the reality of $\Phi^{\mathrm{res}}$ (which implies $\Psi_{\ell,-m} = (-1)^{m}\overline{\Psi}_{\ell m}$) along with equatorial symmetry, we only need to evolve modes with even $\ell + m$ in the domain $0 \le m \le \ell \le L$, where $L$ denotes the multipole cutoff. Equatorial symmetry also guarantees that $\Psi_{\ell m}$ vanishes for odd $\ell + m$ and imposes the condition $\partial_{\theta}\Phi^{\mathrm{res}}|_{x_{p}} = 0$. To write the mode-summed worldline quantities compactly, we denote angular directions by $\boldsymbol{\Omega}=(\theta,\phi)$ and set $\boldsymbol{\Omega}_p=(\pi/2,\phi_p)$, $\rho_p=r_*(r_p)$, and $f_p=f(r_p)$. Introducing the multiplicity factor $c_m$ (with $c_0 = 1$ and $c_m = 2$ for $m > 0$), we compute $\Phi^{\mathrm{res}}|_{x_{p}}$ and its remaining nonvanishing gradients $\Phi_{\alpha} \equiv \partial_{\alpha}\Phi^{\mathrm{res}}|_{x_{p}}$ ($\alpha \in \{t, r, \phi\}$) via Eq.~\eqref{eq:sh-decomp} as
\begin{equation}
\begin{aligned}
\Phi^{\mathrm{res}}\big|_{x_{p}} &= \sum_{\ell=0}^{L}\sum_{m=0}^{\ell} c_{m}\,\mathrm{Re}\Bigl[Y_{\ell m}(\boldsymbol{\Omega}_p)\,\frac{\Psi_{\ell m}(T, \rho_{p})}{r_{p}}\Bigr], \\[2pt]
\Phi_{t} &= \sum_{\ell=0}^{L}\sum_{m=0}^{\ell} c_{m}\,\mathrm{Re}\Bigl[Y_{\ell m}(\boldsymbol{\Omega}_p)\,\frac{\Pi_{\ell m}(T, \rho_{p})}{r_{p}}\Bigr], \\[2pt]
\Phi_{r} &= \sum_{\ell=0}^{L}\sum_{m=0}^{\ell} c_{m}\,\mathrm{Re}\Bigl[Y_{\ell m}(\boldsymbol{\Omega}_p) \\
&\quad \times \Bigl(\frac{\partial_{\rho}\Psi_{\ell m}(T, \rho_{p})}{f_{p}r_{p}}
- \frac{\Psi_{\ell m}(T, \rho_{p})}{r_{p}^{2}}\Bigr)\Bigr], \\[2pt]
\Phi_{\phi} &= \sum_{\ell=0}^{L}\sum_{m=0}^{\ell} c_{m}\,\mathrm{Re}\Bigl[\mathrm{i} m\,Y_{\ell m}(\boldsymbol{\Omega}_p)\,\frac{\Psi_{\ell m}(T, \rho_{p})}{r_{p}}\Bigr].
\end{aligned}
\label{eq:td-gradient}
\end{equation}

Throughout this paper, we refer to the direct sum through $\ell=L$ in Eq.~\eqref{eq:td-gradient} as \emph{unweighted}, whereas a \emph{weighted} sum augments it with an estimate of the high-$\ell$ tail beyond $L$; both sums include the multiplicity factor $c_m$.

\subsection{Frequency-domain solver and circular-orbit benchmarks}
\label{sec:fd}

To initialize the TD system~\eqref{eq:sbp} without exciting prompt junk radiation or slowly decaying power-law tails, we construct stationary initial data via a frequency-domain (FD) solver that shares the exact same compactified $\rho$ grid and spatial operators ($D$, $\mathcal{K}_{5}$) as Sec.~\ref{sec:td}. Throughout this section, we restrict the particle to a fixed circular geodesic of radius $r_{p}$ and orbital frequency $\Omega_c = M^{1/2}r_{p}^{-3/2}$
(taking $\phi_{p}(t) = \Omega_ct$) with the geodesic S5 source and no orbital backreaction, allowing direct validation against published benchmarks.

Along a circular geodesic, each azimuthal $m$-mode oscillates monochromatically at $\omega_{m} \equiv m\Omega_c$
\begin{equation}
\Psi_{\ell m}(t, r) = \widehat\Psi_{\ell m}(r)\,\mathrm{e}^{-\mathrm{i}\omega_{m} t}\,,
\quad
q_{\ell m}(t, r) = \widehat q_{\ell m}(r)\,\mathrm{e}^{-\mathrm{i}\omega_{m} t}\,.
\label{eq:fourier}
\end{equation}
Substituting Eq.~\eqref{eq:fourier} into Eq.~\eqref{eq:mode-td} reduces the interior wave equation ($\rho = r_{*}$) to the radial ordinary differential equation
\begin{equation}
\partial_{r_{*}}^{2}\widehat\Psi_{\ell m}
+ \bigl[\omega_{m}^{2} - V_{\ell}(r)\bigr]\widehat\Psi_{\ell m} = \widehat q_{\ell m}\,.
\label{eq:fd-ode}
\end{equation}
On the hyperboloidal foliation~\eqref{eq:hyp-time}, the same stationary mode reads $\Psi_{\ell m}(T, \rho) = \widetilde\Psi_{\ell m}(\rho)\,\mathrm{e}^{-\mathrm{i}\omega_{m} T}$ with $\widetilde\Psi_{\ell m}(\rho) \equiv \widehat\Psi_{\ell m}\bigl(r(\rho)\bigr)\,\mathrm{e}^{-\mathrm{i}\omega_{m}\tilde{h}(\rho)}$, which coincides with $\widehat\Psi_{\ell m}(r)$ throughout the interior domain ($\tilde{h} = 0$). 
Substituting $\widetilde{\boldsymbol\Pi} = -\mathrm{i}\omega_{m}\widetilde{\boldsymbol\Psi}$ into Eq.~\eqref{eq:sbp} yields the banded linear system on the same $\rho$ grid,
\begin{equation}
\begin{aligned}
&\bigl[D(KD) - \mathcal{K}_{5} + \omega_{m}^{2}\mathsf{A} - \mathcal{U}_{\ell}\bigr]\widetilde{\boldsymbol\Psi} \\
&\quad + \mathrm{i}\omega_{m}\bigl[H D\widetilde{\boldsymbol\Psi} + D(H\widetilde{\boldsymbol\Psi})\bigr] \\
&\quad + \boldsymbol{e}_{0}
\frac{(D\widetilde{\boldsymbol\Psi})_{0} + \mathrm{i}\omega_{m}\widetilde\Psi_{0}}
{h\,\mathsf{W}_{00}} = \widehat{\boldsymbol{S}}\,,
\end{aligned}
\label{eq:fd-matrix}
\end{equation}
where $\widehat{\boldsymbol{S}}$ collects the nodal values of $\widehat q_{\ell m}/K$. For every mode, we retain both endpoint rows of the TD operator; the final term on the left-hand side of Eq.~\eqref{eq:fd-matrix} is the SAT penalty that weakly enforces the ingoing boundary condition at $\rho_{0}$.

For static ($m = 0$) modes, the continuum outflow equation~\eqref{eq:endpoint-eq} gives $\widetilde\Psi_{\ell 0}(\rho_{\mathcal{I}}) = 0$ for $\ell > 0$ and reduces identically to $0 = 0$ for $\ell = 0$. In the discrete monopole system, however, the endpoint row at $\mathcal{I}^{+}$ still couples $\widetilde\Psi_{00}(\rho_{\mathcal{I}})$ to its interior neighbors via
\[
\bigl[D(KD\widetilde{\boldsymbol\Psi})
- \mathcal{K}_{5}\widetilde{\boldsymbol\Psi}\bigr]_{N_{\rho}} = 0\,.
\]
To check the asymptotic behavior of this discrete monopole row, we write $\Phi_{00}=\widetilde\Psi_{00}/r$ for the static radial coefficient. Because the exterior static monopole solution vanishing as $r \to \infty$ satisfies $\partial_{r}(r^{2} f\,\partial_{r}\Phi_{00}) = 0$, we have
\[
\widetilde\Psi_{00} = C r\ln f
= \widetilde\Psi_{\infty}\bigl[1 + M/r + O(M^{2}/r^{2})\bigr]\,,
\]
where $\widetilde\Psi_{\infty} = -2MC$. Using the asymptotic scaling $r \sim a_{s} f_{L} W_{\rho}^{2}/[4(\rho_{\mathcal{I}} - \rho)]$ from Eq.~\eqref{eq:areal}, the first subleading $M/r$ term yields the continuum Robin boundary relation
\[
\left.\partial_{\rho}\widetilde\Psi_{00}\right|_{\mathcal{I}^{+}}
+ \frac{4M}{a_{s} f_{L} W_{\rho}^{2}}\,\widetilde\Psi_{\infty} = 0\,,
\]
which provides an independent consistency check on the discrete monopole solution as $h \to 0$.

Solving this banded system gives the $T = 0$ TD initial data $\Psi_{\ell m}(0, \rho) = \widetilde\Psi_{\ell m}(\rho)$ and $\Pi_{\ell m}(0, \rho) = -\mathrm{i}\omega_{m}\widetilde\Psi_{\ell m}(\rho)$. In the interior ($\widetilde\Psi_{\ell m} = \widehat\Psi_{\ell m}$), we extract $\Phi^{\mathrm{res}}|_{x_{p}}$ and $\Phi_{\alpha}$ from Eq.~\eqref{eq:td-gradient} via the same $C^{4}$ Hermite interpolation and $\partial_{t} \to -\mathrm{i}\omega_{m}$. Since $Y_{\ell m}(\boldsymbol{\Omega}_p)\,\mathrm{e}^{-\mathrm{i}\omega_{m}t} = Y_{\ell m}(\pi/2, 0)$ is static along $\phi_{p}(t) = \Omega_ct$, these circular-orbit quantities are time-independent, and $u^{\alpha}\Phi_{\alpha} = 0$ gives $F_{\alpha} = q\Phi_{\alpha}$.

\begin{figure}[tbp]
\centering
\includegraphics[width=0.85\columnwidth]{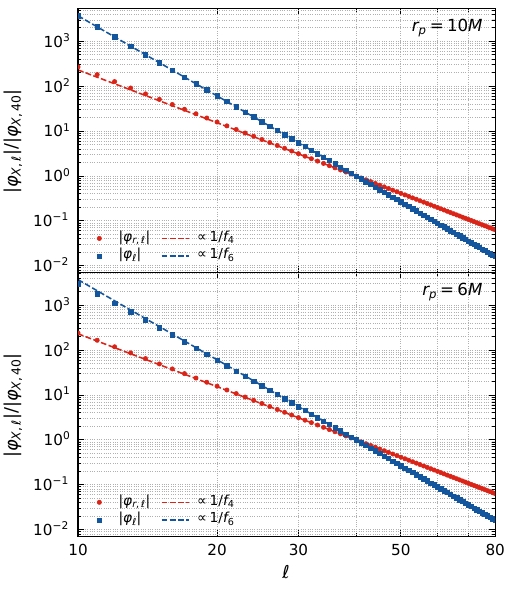}
\caption{Normalized multipole amplitudes of the radial gradient (red circles) and residual field (blue squares) from the circular FD solutions at $r_p=10M$ (top) and $6M$ (bottom). We plot $|\varphi_{r,\ell}/\varphi_{r,40}|$ and $|\varphi_\ell/\varphi_{40}|$ for $10\le\ell\le80$ alongside the analytical $1/f_4$ and $1/f_6$ falloff laws normalized at $\ell=40$ (dashed lines).}
\label{fig:mode-decay}
\end{figure}

We evaluate the circular geodesic source from the tabulated modal geodesic profiles $G_{\ell m}$ (defined in Sec.~\ref{sec:A0} and tabulated in Sec.~\ref{sec:sourcetable}). Both the FD and TD solvers employ the same SBP operator with eighth-order interior and fourth-order boundary stencils (SBP84), the same horizon penalty, and the same $C^4$ interpolation at the particle. We define the charge-normalized field and gradients as
\begin{equation}
\varphi \equiv \frac{\Phi^{\mathrm{res}}\big|_{x_{p}}}{q}\,, \qquad
\varphi_{\alpha} \equiv \frac{\Phi_{\alpha}}{q} = \left.\partial_\alpha(\Phi^{\res}/q)\right|_{x_p}\,,
\label{eq:norm}
\end{equation}
which are independent of $q$. Along an evolving worldline, we denote this normalized field trace by $\varphi_p(T) \equiv \varphi(z(T))$. We quantify errors relative to published benchmarks $X^{\mathrm{ref}}$ via
\begin{equation}
\epsilon_{X} \equiv \frac{\lvert X^{\mathrm{FD}} - X^{\mathrm{ref}}\rvert}{\lvert X^{\mathrm{ref}}\rvert}\,,
\qquad X \in \{\varphi,\, \varphi_{t},\, \varphi_{r}\}\,.
\label{eq:rel-diff}
\end{equation}

\begin{table*}[tbp]
\caption{Charge-normalized residual field and gradients on circular geodesics computed with the SBP84 FD solver using the tabulated geodesic S5 source [built on an angular grid of $(N_\theta,N_\phi)=(768,2048)$], radial spacing $h=0.025M$, and unweighted mode sums through $L=80$; relative errors are evaluated from unrounded FD values. Reference values are taken from Ref.~\cite{warburton2014} ($\varphi, \varphi_{r}$ at $10M$; $\varphi_{r}$ at $6M$), Ref.~\cite{vega2008} ($\varphi_{t}$ at $10M$), Table~I of Ref.~\cite{diaz2004} ($\varphi$ at $6M$), and Ref.~\cite{canizares2009} ($\varphi_{t}$ at $6M$), retaining the significant digits of the cited publications (7 digits for $\varphi_{t}$ and for $\varphi$ at $6M$; 10--12 digits otherwise).}
\label{tab:fdvalues}
\begin{ruledtabular}
\begin{tabular}{lcrrr}
Quantity & $r_{p}/M$ & FD result & Reference value & Relative error $\epsilon_{X}$ \\
\hline
$\varphi$     & 10 & $-1.04979316237\times10^{-3}$ & $-1.049793165983 \times 10^{-3}$ & $3.45\times10^{-9}$ \\
$\varphi_{t}$ & 10 & $3.75022727442\times10^{-5}$ & $ 3.750227 \times 10^{-5}$       & $7.32\times10^{-8}$ \\
$\varphi_{r}$ & 10 & $1.37851180776\times10^{-5}$ & $ 1.3784482234 \times 10^{-5}$   & $4.61\times10^{-5}$ \\[4pt]
$\varphi$     &  6 & $-5.45482803124\times10^{-3}$ & $ -5.454828 \times 10^{-3}$       & $5.73\times10^{-9}$ \\
$\varphi_{t}$ &  6 & $3.60907254642\times10^{-4}$ & $ 3.609072 \times 10^{-4}$       & $1.51\times10^{-7}$ \\
$\varphi_{r}$ &  6 & $1.67735080720\times10^{-4}$ & $ 1.6772830804 \times 10^{-4}$   & $4.04\times10^{-5}$ \\
\end{tabular}
\end{ruledtabular}
\end{table*}

To examine the $\ell$-mode contributions, we summed over $m$ for each $\ell$
\begin{equation}
\begin{aligned}
\varphi_{\ell} &\equiv \frac{1}{q}\sum_{m=0}^{\ell} c_{m}\,Y_{\ell m}\bigl(\tfrac{\pi}{2}, 0\bigr)\,\frac{\mathrm{Re}\,\widehat\Psi_{\ell m}(r_{p})}{r_{p}}\,, \\[2pt]
\varphi_{r,\ell} &\equiv \frac{1}{q}\sum_{m=0}^{\ell} c_{m}\,Y_{\ell m}\bigl(\tfrac{\pi}{2}, 0\bigr) \\
&\quad \times \mathrm{Re}\Bigl[\frac{\partial_{r_{*}}\widehat\Psi_{\ell m}(r_{p})}{f_{p}r_{p}} - \frac{\widehat\Psi_{\ell m}(r_{p})}{r_{p}^{2}}\Bigr]\,.
\end{aligned}
\label{eq:modedef}
\end{equation}

Figure~\ref{fig:mode-decay} shows the normalized multipole amplitudes $|\varphi_{r,\ell}/\varphi_{r,40}|$ (red circles) and $|\varphi_\ell/\varphi_{40}|$ (blue squares) at both $r_p=10M$ and $6M$. Because our fifth-order puncture retains terms up to order $\varepsilon^{3}$, the analytical mode-sum asymptotics~\cite{dmw2003}, derived in
Appendix~\ref{app:l-tail}, predict that at large $\ell$, \begin{equation} \varphi_{r,\ell} \propto \frac{1}{f_{4}} \sim \ell^{-4} \quad \text{and} \quad \varphi_{\ell} \propto \frac{1}{f_{6}} \sim \ell^{-6}, \end{equation} where the polynomial factors are defined as 
\begin{align} 
f_{4} &\equiv (2\ell-3)(2\ell-1)(2\ell+3)(2\ell+5)\,, \nonumber\\ 
f_{6} &\equiv (2\ell-5)(2\ell-3)(2\ell-1)(2\ell+3)(2\ell+5)(2\ell+7)\,. \nonumber
\end{align} 
As shown by the dashed lines, our numerical results exhibit excellent agreement with these parameter-free analytical predictions.

Because the leading radial tail takes the form $\varphi_{r,\ell}\simeq b_r/f_4(\ell)$ [matching $\mathcal{C}_r/f_4(\ell)$ in Eq.~\eqref{eq:residual} of Appendix~\ref{app:l-tail}], we estimate $b_r$ by averaging $f_4(\ell)\varphi_{r,\ell}$ over $60\le\ell\le80$. Since $f_4(\ell)\sim16\ell^4$, the omitted fractional tail of the radial gradient satisfies
\begin{equation}
\begin{aligned}
 \epsilon^{\rm tail}_{\varphi_r}(L)
 &\simeq \frac{|b_r|}{|\varphi_r|}
      \sum_{\ell=L+1}^\infty\frac{1}{f_4(\ell)}
 \sim \frac{|b_r|}{48|\varphi_r|}L^{-3}.
\end{aligned}
\label{eq:tail-L}
\end{equation}
We evaluate the denominator using the reference value of $\varphi_r$. At $L=80$, evaluating the discrete tail sum in Eq.~\eqref{eq:tail-L} yields a predicted relative truncation error $\epsilon^{\rm tail}_{\varphi_r}(80)$ of $4.62\times10^{-5}$ at $10M$ and $4.02\times10^{-5}$ at $6M$. The numerical results in Table~\ref{tab:fdvalues} are computed using the unweighted modal sum through $L=80$.

\begin{figure}[tbp]
\centering
\includegraphics[width=\columnwidth]{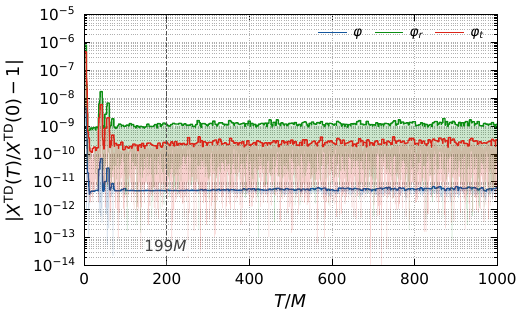}
\caption{Relative drift [Eq.~\eqref{eq:td-drift}] of $\varphi$ (blue), $\varphi_r$ (green), and $\varphi_t$ (red) during the FD-initialized circular SBP84 evolution at $r_p=10M$ with an unweighted mode sum through $L=80$. Faint curves show raw samples every $0.1M$, solid curves trace the upper envelope (local maximum over the centered $5M$ window $[T-2.5M, T+2.5M]$), and the vertical dashed line marks one orbital period, $P_{\rm orb}\simeq199M$.}
\label{fig:tddrift}
\end{figure}

Table~\ref{tab:fdvalues} benchmarks these circular FD solutions against published results~\cite{warburton2014,vega2008,diaz2004,canizares2009}. The relative differences remain below $6\times10^{-9}$ for $\varphi$ and $1.6\times10^{-7}$ for $\varphi_t$, while the radial discrepancies of $4.61\times10^{-5}$ at $10M$ and $4.04\times10^{-5}$ at $6M$ agree closely with the multipole-tail estimates of Eq.~\eqref{eq:tail-L}.

\subsection{Circular-orbit time-domain validation}
\label{sec:precision}

We next test how accurately the time-domain evolution preserves the stationary FD solution of Table~\ref{tab:fdvalues} along a prescribed circular geodesic (the complementary case with vanishing initial field and momentum is examined in Appendix~\ref{app:startup}).

At $r_p=10M$, we initialize the field and its physical momentum from the SBP84 FD solution, $\widetilde{\boldsymbol\Pi}=-\mathrm{i}m\Omega_c\widetilde{\boldsymbol\Psi}$, and evolve Eq.~\eqref{eq:sbp} for $1000M$ using classical RK4 with $h=0.025M$ and $\Delta T=0.0125M$. Holding the orbit fixed and multiplying the source at each stage by $\exp(-\mathrm{i}m\Omega_c T)$, we evaluate the field and gradients via an unweighted mode sum through $L=80$ and track their drift relative to the initial sample,
\begin{equation}
\delta_{X}(T) \equiv \left\lvert\frac{X^{\mathrm{TD}}(T)}{X^{\mathrm{TD}}(0)} - 1\right\rvert\,,
\qquad X \in \{\varphi,\, \varphi_{t},\, \varphi_{r}\}\,.
\label{eq:td-drift}
\end{equation}
Figure~\ref{fig:tddrift} displays the resulting relative drift in the field and its two independent gradients: across the full run, the peak drifts for $\varphi$, $\varphi_t$, and $\varphi_r$ are $4.4\times10^{-9}$, $4.6\times10^{-7}$, and $8.1\times10^{-7}$, respectively, dropping after one orbital period to maxima of $6.9\times10^{-12}$, $4.1\times10^{-10}$, and $1.9\times10^{-9}$.

By $T=1000M$, the three relative drifts settle to $5.2\times10^{-12}$, $1.5\times10^{-10}$, and $5.4\times10^{-11}$. Because the FD and TD operators share both endpoint rows identically, this residual drift directly measures how faithfully the fully discrete time evolution preserves the stationary circular solution of the spatially discretized equations. By contrast, launching the same evolution from vanishing initial field and momentum excites prompt junk radiation followed by a slowly decaying $\ell=0$ monopole $T^{-2}$ tail, requiring $T\simeq 5.6\times10^{4}M$ for the relative field error to fall below $10^{-6}$ and $T\simeq 9.6\times10^{5}M$ to reach the $3.45\times10^{-9}$ FD benchmark floor (Appendix~\ref{app:startup}). Initializing directly with co-discretized stationary FD data avoids this long relaxation interval altogether, enabling high-precision evolution immediately from $T=0$.

\section{Self-Consistent Evolution Framework}
\label{sec:selfconsistent}
We now couple the TD field solver of Sec.~\ref{sec:td} to the particle equations of motion. Given the instantaneous field and particle state, $a^\alpha$ and its nonlinear products follow directly from Eq.~\eqref{eq:acc-def}. The main coupling difficulty arises instead from the derivatives of the acceleration. Even a term linear in $D_\tau a^\alpha$ requires differentiating the field gradient along the worldline. Because $\Phi_t$ depends on the mode momenta [Eq.~\eqref{eq:td-gradient}], this differentiation introduces $\partial_T\Pi_{\ell m}$ on the right-hand side of Eq.~\eqref{eq:sbp}, implicitly coupling all $1681$ independent modes at $L=80$ through the mode sum.

To avoid this implicit mode coupling, we construct an explicit closure for slowly evolving quasicircular orbits outside the innermost stable circular orbit (ISCO). We linearize the effective source in $a^\alpha$ and its first five covariant derivatives. In these derivatives, we retain only the connection terms evaluated on the circular geodesic at the instantaneous radius. Dropping ordinary derivatives of the acceleration components removes $\partial_T\Pi_{\ell m}$ from the right-hand side of Eq.~\eqref{eq:sbp}. The resulting source depends explicitly on the current orbital state and field gradient (Sec.~\ref{sec:A0}). In Sec.~\ref{sec:src-axis}, we quantify the omitted nonlinear, ordinary-derivative, and noncircular-connection terms on prescribed orbits and along the self-consistent inspiral.

Even with an explicit closure, computational cost remains steep: at $L=80$, evolving to $T=15000M$ takes $2.4\times10^6$ time steps, and direct evaluation at every RK4 stage would require about $10^{10}$ spherical-harmonic projections. To avoid these repeated projections, our closure reduces each mode to three radial profiles that are independent of $\eta$ at fixed orbital state after charge normalization. We precompute these profiles globally in a \emph{mother table} and evaluate them during evolution using compact \emph{child tables}.

\subsection{Particle equations of motion}
\label{sec:pstate}

We first formulate the equatorial worldline equations ($\theta_{p} = \pi/2$, $u^{\theta} = 0$) in an unconstrained form designed to prevent normalization drift over long inspirals. Specifically, we represent the particle by six state variables
\begin{equation}
\mathbf{x} = \bigl(r_{p},\, \phi_{p},\, u^{r},\, u^{\phi},\, m_{p},\, \tau\bigr)\,,
\label{eq:xstate}
\end{equation}
denoting its instantaneous Schwarzschild radius, azimuthal angle, radial and azimuthal four-velocity components, normalized dynamical rest mass $m_{p} \equiv \mu/\mu_{0}$ (initialized to $m_{p}(0) = 1$), and proper time $\tau$. Rather than evolving $u^{t}$ differentially, we reconstruct it algebraically at every stage from four-velocity normalization $u_{\alpha}u^{\alpha} = -1$
\begin{equation}
u^{t} = \left[\frac{1 + (u^{r})^{2}/f_{p} + r_{p}^{2}(u^{\phi})^{2}}{f_{p}}\right]^{1/2}\,,
\qquad f_{p} = 1 - \frac{2M}{r_{p}}\,.
\label{eq:ut}
\end{equation}

To drive this orbital state with the local scalar self-force while accounting for rest-mass exchange, we express both the four-acceleration and $\mathrm{d}\mu/\mathrm{d}\tau$ in terms of the normalized gradients of the residual field $\varphi_{\alpha}$ of Eq.~\eqref{eq:norm}. Unlike a point mass in pure gravity, a scalar charge exchanges rest mass with the field along its worldline via $\mathrm{d}\mu/\mathrm{d}\tau = -q\,u^{\alpha}\nabla_{\alpha}\Phi^{\mathrm{res}}|_{x_{p}}$~\cite{ppv2011}, while orthogonal projection Eq.~\eqref{eq:acc-def} determines $a^{\alpha}$ as
\begin{equation}
\begin{aligned}
a^{\alpha} &= \frac{q^{2}}{\mu_{0}m_{p}}\bigl(g^{\alpha\beta} + u^{\alpha}u^{\beta}\bigr)\varphi_{\beta}
= \kappa M\bigl(g^{\alpha\beta} + u^{\alpha}u^{\beta}\bigr)\varphi_{\beta}\,, \\
\kappa &\equiv \frac{\eta}{m_{p}}\,, \qquad
\eta \equiv \frac{q^{2}}{\mu_{0}M}\,.
\end{aligned}
\label{eq:acc-normalized}
\end{equation}
Here we define the constant effective mass ratio $\eta$ (which plays the role of the small mass ratio in gravitational EMRIs and is denoted $\epsilon$ in Ref.~\cite{wittek2024}) using the initial mass $\mu_{0}$ and absorb all subsequent mass variation into $\kappa$. Introducing the tangential gradient projection $U_{g} \equiv u^{\alpha}\varphi_{\alpha} = u^{t}\varphi_{t} + u^{r}\varphi_{r} + u^{\phi}\varphi_{\phi}$, we write the nonvanishing components of $a^{\alpha}$ explicitly as
\begin{equation}
\begin{pmatrix} a^{t} \\ a^{r} \\ a^{\phi} \end{pmatrix}
= \kappa M \left[
\begin{pmatrix} -\varphi_{t}/f_{p} \\ f_{p}\,\varphi_{r} \\ \varphi_{\phi}/r_{p}^{2} \end{pmatrix}
+ \begin{pmatrix} u^{t} \\ u^{r} \\ u^{\phi} \end{pmatrix} U_{g}
\right]\,.
\label{eq:acccomp}
\end{equation}

We next reparameterize the worldline by coordinate time $T = t$ ($\mathrm{d}T = u^{t}\,\mathrm{d}\tau$) so that we can integrate the particle synchronously with the hyperboloidal field grid in the interior domain. Combining $u^{\alpha} = \mathrm{d}z^{\alpha}/\mathrm{d}\tau$ with $a^{\alpha} = D_{\tau}u^{\alpha}$, we obtain the first-order ODE system for $\mathbf{x}$:
\begin{equation}
\begin{aligned}
\frac{\mathrm{d}r_{p}}{\mathrm{d}T} &= \frac{u^{r}}{u^{t}}\,, \qquad
\frac{\mathrm{d}\phi_{p}}{\mathrm{d}T} \equiv\Omega = \frac{u^{\phi}}{u^{t}}\,, \qquad
\frac{\mathrm{d}\tau}{\mathrm{d}T} = \frac{1}{u^{t}}\,, \\[4pt]
\frac{\mathrm{d}u^{r}}{\mathrm{d}T} &= \frac{1}{u^{t}}\Bigl[a^{r} - \frac{M f_{p}}{r_{p}^{2}}(u^{t})^{2}
+ \frac{M}{r_{p}^{2}f_{p}}(u^{r})^{2} + r_{p}f_{p}(u^{\phi})^{2}\Bigr]\,, \\[4pt]
\frac{\mathrm{d}u^{\phi}}{\mathrm{d}T} &= \frac{1}{u^{t}}\Bigl(a^{\phi} - \frac{2u^{r}u^{\phi}}{r_{p}}\Bigr)\,, \qquad
\frac{\mathrm{d}m_{p}}{\mathrm{d}T} = -\frac{\eta M}{u^{t}}U_{g}\,.
\end{aligned}
\label{eq:particle}
\end{equation}
Because we determine $u^{t}$ algebraically via Eq.~\eqref{eq:ut} and form $a^{\alpha}$ by orthogonal projection at every stage, we preserve $u_{\alpha}u^{\alpha} = -1$ and $u_{\alpha}a^{\alpha} = 0$ identically without ad hoc constraint projection, and we monitor $u_{\alpha}a^{\alpha}$ as an internal diagnostic of operator assembly.

\subsection{Linear response with the circular connection}
\label{sec:A0}

To construct the linear acceleration response, we first differentiate the complete moving, windowed S5A effective source at fixed particle position and four-velocity. Defining the acceleration-derivative four-vectors $A_j^\alpha=D_\tau^j a^\alpha$ ($j=0,\ldots,5$, where $A_0^\alpha=a^\alpha$ is the four-acceleration and $A_1^\alpha=j^\alpha$, $A_2^\alpha=s^\alpha$, $A_3^\alpha=c^\alpha$ are the jerk, snap, and crackle of Eq.~\eqref{eq:jet-def}) and collecting them as $\mathbf A=(A_0,\ldots,A_5)$, the puncture itself depends on $A_0$ through $A_3$, while the two time derivatives in the wave operator introduce $A_4$ and $A_5$. Treating these six four-vectors as independent during differentiation yields
\begin{equation}
\begin{aligned}
 \mathcal S &= G+\sum_{j=0}^5 C_{j\alpha} A_j^\alpha
                 +O(\mathbf A^2), \\
 G &=\mathcal S|_{\mathbf A=0},\quad
 C_{j\alpha}=\left.\frac{\partial\mathcal S}{\partial A_j^\alpha}
                     \right|_{\mathbf A=0}.
\end{aligned}
\label{eq:A0}
\end{equation}
Here the remainder collects all products of two or more acceleration variables, while the geodesic source $G=\mathcal S_{\rm geo}$ retains the time derivatives of the puncture evaluated along a geodesic.

For the remainder of this subsection, we work in units $M=1$ (writing $R=r_p$ in Eqs.~\eqref{eq:aPw}--\eqref{eq:Btransform}), and denote by $P^\alpha{}_i$ ($i\in\{r,\phi\}$) the two columns $\mathsf P^{\alpha i}=g^{\alpha i}+u^\alpha u^i$ evaluated at the actual orbital state. Because orthogonality $(g^{\alpha\beta}+u^{\alpha}u^{\beta})u_{\beta}=0$ allows us to eliminate the time column, Eq.~\eqref{eq:acccomp} for the nonvanishing equatorial components $a=(a^t,a^r,a^\phi)^T$ takes the compact form $a=P\mathbf w$, where
\begin{equation}
P = \begin{pmatrix}
u^{t}u^{r} & u^{t}u^{\phi} \\
f_{p} + (u^{r})^{2} & u^{r}u^{\phi} \\
u^{r}u^{\phi} & R^{-2} + (u^{\phi})^{2}
\end{pmatrix}\,, \qquad
\mathbf{w} = \begin{pmatrix} w_{r} \\ w_{\phi} \end{pmatrix}\,,
\label{eq:aPw}
\end{equation}
with the two coefficients $w_r$ and $w_\phi$ given in Eq.~\eqref{eq:two-source}. To approximate the higher covariant derivatives $A_j = D_\tau^j a$ without introducing higher-order time derivatives, we model the connection action using a circular geodesic at the instantaneous radius $R$. For stationary acceleration components on that circular orbit, $D_\tau$ acts solely through $\mathsf{K}^\alpha{}_\beta=\Gamma^\alpha_{\mu\beta}u_c^\mu$. Denoting $P_c \equiv P|_{u=u_c}$, this operator maps the two basis columns into themselves via $\mathsf{K} P_c = P_c\mathsf{H}$, yielding
\begin{equation}
 \mathsf H=\begin{pmatrix}0&-u_c^\phi/R\\(R-3)u_c^\phi&0\end{pmatrix},
 \quad u_c^\phi=\frac{1}{R\sqrt{R-3}} .
 \label{eq:Btransform}
\end{equation}
This matrix satisfies $\mathsf H^2=-R^{-3}\mathsf I_2$, where $\mathsf I_2$ denotes the $2\times 2$ identity matrix. Along a general moving orbit, we evaluate $\mathsf H$ at the instantaneous radius and approximate $A_j\simeq P \mathsf H^j\mathbf w$. This prescription retains the circular-connection contributions across all six derivative orders while omitting ordinary proper-time derivatives of the acceleration components and departures of the connection action from its circular value, without restricting either $P$ or the coefficients $\mathbf w$ to circular motion. Introducing the row vectors $C_j=(C_{j\alpha})$, we obtain
\begin{equation}
 \begin{aligned}
 C_{\rm eff}&=\sum_{j=0}^5 C_j P \mathsf{H}^j \equiv (B^r,B^\phi),\\
 \mathcal S_{\rm lin}&=G+C_{\rm eff}\mathbf w .
 \end{aligned}
 \label{eq:Bt}
\end{equation}
We denote this linear-response model by S5A-lin. Along the quasicircular branch with $e=O(\eta)$, the covariant acceleration derivatives satisfy $A_j=P\mathsf H^j\mathbf w+O(\eta^2)$ for $1\le j\le5$ [Appendix~\ref{app:pa-local}, Eq.~\eqref{eq:pa-jets}], leaving an $O(\eta^2)$ residual in the charge-normalized source. Projecting each profile $X \in \{G, B^{r}, B^{\phi}\}$ onto spherical harmonics via Eq.~\eqref{eq:modal-proj} (Sec.~\ref{sec:td}) defines the modal profiles $X_{\ell m}(r; \mathbf{x})$ and yields the linearized modal source and coefficients
\begin{equation}
\begin{aligned}
q^{\rm lin}_{\ell m} &= G_{\ell m} + w_{r} B^{r}_{\ell m} + w_{\phi} B^{\phi}_{\ell m}\,, \\[2pt]
w_{r} &= \kappa\Bigl(\varphi_{r} + \frac{u^{r}\varphi_{t}}{f_{p}^{2}u^{t}}\Bigr)\,, \quad
w_{\phi} = \kappa\Bigl(\varphi_{\phi} + \frac{r_{p}^{2}u^{\phi}\varphi_{t}}{f_{p}u^{t}}\Bigr)\,.
\end{aligned}
\label{eq:two-source}
\end{equation}
Thus each $(\ell, m)$ mode requires only three tabulated radial profiles ($G_{\ell m}$, $B^r_{\ell m}$, and $B^\phi_{\ell m}$), with each response profile already combining all six terms in Eq.~\eqref{eq:Bt} and the coupling $\kappa$ entering solely through the coefficients. At every Runge--Kutta stage, we evaluate the profiles at the instantaneous orbital state and update the coefficients from the particle gradient and dynamical mass, closing the system without separate evolution equations for $A_1,\ldots,A_5$.

\subsection{Two-tier Chebyshev source tables}
\label{sec:sourcetable}

To tabulate $G_{\ell m}$, $B^{r}_{\ell m}$, and $B^{\phi}_{\ell m}$ compactly before evolution begins, we first compress their dependence from the six-component state $\mathbf{x}$ to three intrinsic orbital parameters. By background axisymmetry, we factor out the azimuthal phase $\mathrm{e}^{-\mathrm{i}m\phi_{p}}$ analytically, writing $X_{\ell m}(r; \mathbf{x}) = \mathrm{e}^{-\mathrm{i}m\phi_{p}}\,X_{\ell m}\big|_{\phi_{p}=0}(r; \mathbf{q})$ for $X \in \{G, B^{r}, B^{\phi}\}$. With $u^{t}$ fixed by Eq.~\eqref{eq:ut} and $m_{p}$ entering only through $\kappa$, the corotating ($\phi_{p} = 0$) profiles depend solely on $\mathbf{q} = (r_{p}, u^{r}, v)$, where we measure the azimuthal velocity offset $v$ relative to the circular-geodesic value $u^{\phi}_{c}(r_{p})$ of Eq.~\eqref{eq:Btransform},
\begin{equation}
v = u^{\phi} - u^{\phi}_{c}(r_{p})\,.
\label{eq:velocitycoordinate}
\end{equation}
We parameterize the table in $v$ rather than $u^{\phi}$ to remove the secular radial trend of $u^{\phi}_{c}(r_{p})$. While $u^{\phi}_{c}$ varies by $\mathcal{O}(10^{-2})$ across the inspiral, quasicircular trajectories only explore a narrow corridor of width $\mathcal{O}(10^{-4})$ in $v$ at fixed $r_{p}$. This reduction in dynamic range simplifies the interpolation, avoiding the hundreds of Chebyshev modes that direct $u^{\phi}$ tabulation would otherwise require.

We first construct a global \emph{mother table} to represent the corotating source profiles accurately across the entire inspiral domain. With the azimuthal phase removed and the radial argument kept implicit throughout this subsection, we expand each $\phi_{p} = 0$ profile $X_{\ell m}(\mathbf{q})$ in tensor-product Chebyshev polynomials,
\begin{equation}
\begin{aligned}
X_{\ell m}(\mathbf{q}) &= \sum_{n=0}^{24} \sum_{a+b \le 4} \sum_{j} C^{\pm}_{\ell m, nabj} \\
&\quad \times T_{n}(\xi_{r_{p}})\,T_{a}(\xi_{u})\,T_{b}(\xi_{v})\,T_{j}(x_{\pm})\,,
\end{aligned}
\label{eq:mother}
\end{equation}
where $\xi_{\alpha} \in [-1, 1]$ ($\alpha \in \{r_{p}, u, v\}$, with $u$ labeling $u^r$) denote affinely rescaled parameter coordinates, and $x_{\pm}\in[-1,1]$ parameterize the two halves of the radial window. Splitting the window at the $C^1$ corner $r=r_p$ preserves spectral accuracy on each side. We retain degrees $0 \le n \le 24$ radially and total degree $a + b \le 4$ in $(u^{r}, v)$, yielding $25 \times 15 = 375$ parameter basis functions. Table~\ref{tab:mothererrors} compares these fitted profiles against direct reference projections on the same $768\times2048$ angular grid across two independent sets of 684 validation points (one for $G$ and one for the two S5A-lin response components $B^r$ and $B^\phi$), checking all 2601 even-$(\ell+m)$ modes with $m\geq0$ through $L=100$ at each point.

\begin{table}[tbp]
\caption{Maximum scaled discrepancies of the mother table [Eq.~\eqref{eq:mother}] relative to fixed-grid reference projections, with $\delta X_{\rm fit}=X^{\rm mother}-X^{\rm ref}$ for each mode. We report $|\delta X_{\rm fit}|/\max(1,|X^{\rm ref}|)$ and $|m\delta X_{\rm fit}|/\max(1,|mX^{\rm ref}|)$ for each component against tolerances of $10^{-10}$ and $10^{-9}$, respectively.}
\label{tab:mothererrors}
\begin{ruledtabular}
\begin{tabular}{lrr}
Component & Source error & Azimuthal-deriv.\ error \\
\hline
$G$ & $2.8654\times 10^{-11}$ & $1.2615\times 10^{-11}$ \\
$B^{r}$ & $3.4032\times 10^{-11}$ & $3.0182\times 10^{-10}$ \\
$B^{\phi}$ & $2.6613\times 10^{-11}$ & $6.6266\times 10^{-11}$ \\
\end{tabular}
\end{ruledtabular}
\end{table}

To cut the per-stage arithmetic cost during RK4 time integration, we next compress the mother table locally into a low-order \emph{child table} centered near the particle's current state. Because summing all $375$ mother basis functions across $1681$ modes at every RK4 stage would still incur substantial overhead, we re-expand $X_{\ell m}(\mathbf{q})$ on a narrow local box of full widths $(H_{r_{p}}, H_{u}, H_{v}) = (4.8828125 \times 10^{-4}M,\, 5 \times 10^{-7},\, 10^{-6}M^{-1})$, more than three orders of magnitude smaller than the mother domain, centered at reference state $\mathbf{c}$
\begin{equation}
\begin{aligned}
\widetilde X_{\ell m}(\mathbf{q}) &= \sum_{k=0}^{2} \sum_{a'+b' \le 2} \sum_{j} \widetilde C^{\pm}_{\ell m, k a'b'j} \\
&\quad \times T_{k}(y_{r_{p}})\,T_{a'}(y_{u})\,T_{b'}(y_{v})\,T_{j}(x_{\pm})\,, \\
y_{\alpha} &= \frac{q_{\alpha} - c_{\alpha}}{H_{\alpha}/2} \in [-1, 1]\,.
\end{aligned}
\label{eq:local-expansion}
\end{equation}
By truncating at $k \le 2$ and $a'+b' \le 2$, we compress the $375$ parameter basis functions to $3 \times 6 = 18$ (a $20$-fold reduction). We obtain the child coefficients (suppressing $\ell m$ and $\pm$ indices) by contracting the mother coefficients with one-dimensional Chebyshev restriction matrices $\mathsf{M}^{\alpha}_{kn}$:
\begin{align}
\mathsf{M}^{\alpha}_{kn} &= \frac{2 - \delta_{k0}}{N_{\alpha}}
\sum_{d=0}^{N_{\alpha}-1} T_{n}\bigl(a_{\alpha} + b_{\alpha}\cos\theta_{d}\bigr)\cos(k\theta_{d})\,,
\label{eq:transfer} \\
\widetilde C_{k a'b'j} &= \sum_{n=0}^{24} \sum_{a+b \le 4}
\mathsf{M}^{r_{p}}_{kn}\,\mathsf{M}^{u}_{a'a}\,\mathsf{M}^{v}_{b'b}\,C_{nabj}\,,
\label{eq:local-contraction}
\end{align}
where $\theta_{d} = (2d + 1)\pi / (2N_{\alpha})$ are the angles of the $N_\alpha$ Gauss--Chebyshev nodes $\cos\theta_d$ and $\xi_{\alpha} = a_{\alpha} + b_{\alpha}y_{\alpha}$ maps the child box into the mother domain with $a_{\alpha}$ giving the mother-domain coordinate of $c_{\alpha}$ and $b_{\alpha}$ the fixed child-to-mother half-width ratio. 

We keep only a single \emph{active child box} in memory at any instant and activate successive boxes on demand along the particle's actual trajectory $\mathbf{q}(T)$. At $T = 0$, we place $\mathbf{c}$ at the initial orbital state $\mathbf{q}(0)$ and contract Eqs.~\eqref{eq:transfer}--\eqref{eq:local-contraction} once to initialize the first active box. At each subsequent RK4 stage, we convert the instantaneous orbital state $\mathbf{q}(T)$ into the normalized local coordinates $y_{\alpha}$ of Eq.~\eqref{eq:local-expansion}. Because $\mathbf{q}(T)$ changes slowly over a single step $\Delta T$, the particle remains inside the active box ($\lvert y_{\alpha}\rvert \le 1$ for all $\alpha \in \{r_{p}, u, v\}$) across many consecutive time steps, during which source evaluation simply sums the $18$-term polynomial~\eqref{eq:local-expansion} without consulting the mother table. As the particle inspirals inward in $r_{p}$ and oscillates in $(u^{r}, v)$, its trajectory eventually crosses a boundary of the active box ($\lvert y_{\alpha}\rvert > 1$ in at least one coordinate), triggering an on-the-fly \emph{rebuild}. Here, rebuilding does not involve any new quotient-ring expansions or spherical-harmonic quadratures; rather, we shift the box center $\mathbf{c}$ onto the particle's current trajectory state, update the center offsets $a_{\alpha}$ to recompute the three small matrices $\mathsf{M}^{r_{p}}$, $\mathsf{M}^{u}$, and $\mathsf{M}^{v}$ in Eq.~\eqref{eq:transfer}, and contract them against the in-memory mother coefficients via Eq.~\eqref{eq:local-contraction} to overwrite $\widetilde C^{\pm}_{\ell m, k a'b'j}$ in place. This newly centered patch immediately becomes the active child box until the trajectory exits its domain in turn, so that over the full inspiral the sequence of active boxes traces a chain of local patches following the one-dimensional worldline curve $\mathbf{q}(T)$ through $(r_{p}, u^{r}, v)$ space.

\begin{figure*}[tbp]
\centering
\includegraphics[scale=0.8]{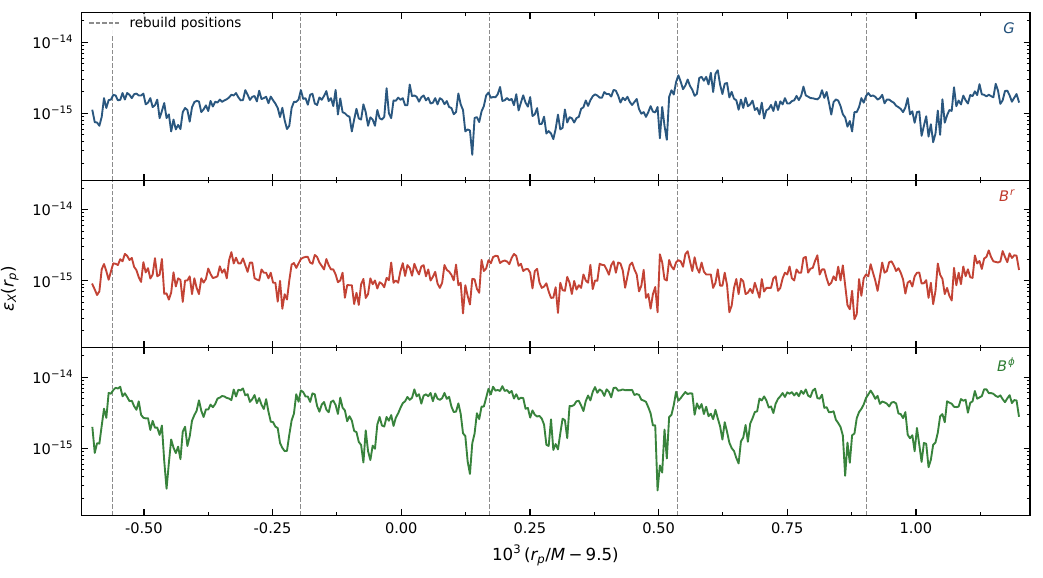}
\caption{Child-to-mother discrepancy $\varepsilon_X$ [Eq.~\eqref{eq:localerror}] for the geodesic source $G$ (blue) and the S5A-lin response components $B^r$ (red) and $B^\phi$ (green). Each point gives the maximum over ten representative $(\ell, m)$ modes and eleven radial offsets at one orbital state, normalized by that component's peak absolute mother value over the entire path; vertical dashed lines mark local child-table rebuilds.}
\label{fig:local-table}
\end{figure*}

To verify that this trajectory-following rebuild scheme preserves the accuracy of the mother table, we evaluate the discrepancy $\Delta X_{\ell m} \equiv \widetilde X_{\ell m} - X_{\ell m}$ across a test set $\mathcal{Q}$ of $44\,110$ samples ($401$ sequential orbital states near $r_{p} = 9.5M$, $10$ representative $(\ell, m)$ modes, and $11$ radial offsets), defining the radial discrepancy profile and global error norms
\begin{equation}
\begin{aligned}
\varepsilon_{X}(r_{p}) &= \frac{\max_{\ell m,\, x_{\pm}} \bigl|\Delta X_{\ell m}(r_{p})\bigr|}
{\max_{\mathcal{Q}} \bigl|X_{\ell m}\bigr|}\,, \\
E^{X}_{\mathrm{abs}} &= \max_{\mathcal{Q}} \bigl|\Delta X_{\ell m}\bigr|\,, \qquad
E^{X}_{\infty} = {\max_{r_{p}} \varepsilon_{X}(r_{p})}\,.
\end{aligned}
\label{eq:localerror}
\end{equation}
Figure~\ref{fig:local-table} traces this discrepancy along the 401-state test path: the global maxima $E_\infty^X$ for $G$, $B^r$, and $B^\phi$ are $4.04\times10^{-15}$, $2.68\times10^{-15}$, and $7.48\times10^{-15}$, respectively, with a largest absolute discrepancy of $2.42\times10^{-14}$. Comparing consecutive child tables at the exact same orbital state immediately before and after a rebuild yields a maximum absolute difference of $8.10\times10^{-16}$.

\subsection{Coupled explicit evolution scheme}
\label{sec:coupled}

To evolve the scalar modes and particle worldline together as a single explicit system, we now assemble the components of Secs.~\ref{sec:pstate}--\ref{sec:sourcetable} into closed state-space form. Working in units $M=1$ throughout the state-space and FD closure equations below, we collect the nodal values of $(\Psi_{\ell m}, \Pi_{\ell m})$ across all evolved modes into the global field vector
\begin{equation}
\mathbf{y} = \bigl(\{\Psi_{\ell m}(\rho_{i})\},\, \{\Pi_{\ell m}(\rho_{i})\}\bigr)\,,
\label{eq:ystate}
\end{equation}
and cast the coupled equations~\eqref{eq:sbp} and~\eqref{eq:particle} into the autonomous system
\begin{equation}
\begin{aligned}
\dot{\mathbf{y}} &= \mathsf{L}\,\mathbf{y} + \mathbf{b}_{G}(\mathbf{x})
+ \mathsf{B}(\mathbf{x})\,\kappa\,\mathsf{Q}(\mathbf{x})\mathsf{O}(\mathbf{x})\,\mathbf{y}\,, \\
\dot{\mathbf{x}} &= \mathbf{f}\bigl(\mathbf{x}, \mathsf{O}(\mathbf{x})\mathbf{y}\bigr)\,.
\end{aligned}
\label{eq:closedtd}
\end{equation}
Here $\mathsf{L}$ is the block-diagonal SBP spatial wave operator of Eq.~\eqref{eq:sbp}, $\mathsf{O}(\mathbf{x})$ is the algebraic observation operator through which we extract the normalized particle gradient $\mathbf{g} = (\varphi_{t}, \varphi_{r}, \varphi_{\phi})^{T}$ via $C^{4}$ Hermite interpolation and mode summation. $\mathsf{Q}(\mathbf{x})$ is the $2 \times 3$ matrix mapping $\mathbf{g}$ to $(w_{r}/\kappa, w_{\phi}/\kappa)^{T}$ via Eq.~\eqref{eq:two-source}. To define the source vectors $\mathbf{b}_G(\mathbf{x})$ and $\mathsf{B}(\mathbf{x})=(\mathbf{b}_{B^r},\mathbf{b}_{B^\phi})$, we restore the azimuthal phase factor $\mathrm{e}^{-\mathrm{i}m\phi_p}$ in each modal profile $X_{\ell m}(r_i;\mathbf{x})$ ($X\in\{G,B^r,B^\phi\}$). By Eq.~\eqref{eq:sbp}, the field and momentum entries of $\mathbf{b}_X$ at radial node $i$ are
\[
 (\mathbf b_X)_{\Psi,\ell mi}=0,\qquad
 (\mathbf b_X)_{\Pi,\ell mi}=
 -\frac{X_{\ell m}(r_i;\mathbf x)}{(1+H_i)K_i}
\]
inside the source support, and vanish elsewhere. Both the field state $\mathbf y$ and the source vectors $\mathbf b_X$ scale linearly with $q$, while the observation operator $\mathsf O$ absorbs the factor $1/q$ from Eq.~\eqref{eq:norm}. Consequently, $\mathbf g=\mathsf O(\mathbf x)\mathbf y$ directly yields the charge-normalized worldline gradient.

Because of the geodesic source $\mathbf b_G(\mathbf x)$, the right-hand side of Eq.~\eqref{eq:closedtd} is affine in $\mathbf y$ at fixed $\mathbf x$, while the coupled system $\dot Y=F(Y)$ is nonlinear in the joint state $Y=(\mathbf x,\mathbf y)$. We advance $Y$ using the classical four-stage RK4 integrator with step size $\Delta T$. At each stage, we extract $\mathbf g$, refresh the child table whenever $\mathbf q$ leaves the active box, assemble Eq.~\eqref{eq:two-source}, and evaluate $\dot{\mathbf x}$ and $\dot{\mathbf y}$ explicitly without iteration.

\subsection{Self-consistent initial data via linear closure}
\label{sec:seedclosure}

To suppress the initial transient in Eq.~\eqref{eq:closedtd} (Appendix~\ref{app:startup}), we initialize the $T = 0$ field in stationary equilibrium with the active source model. Whereas the circular-geodesic FD solution of Sec.~\ref{sec:fd} uses the geodesic S5 source alone, feeding it directly into an S5A-lin run would leave an $O(\eta)$ initial source mismatch and re-excite junk radiation. For S5A-lin evolutions, we therefore solve the stationary FD problem~\eqref{eq:fd-matrix} simultaneously with the induced acceleration coefficients $\mathbf{w} = (w_{r}, w_{\phi})^{T}$ at the initial quasicircular state.

We determine these self-consistent coefficients $\mathbf{w}$ in a single pass without multi-mode iteration by exploiting the linearity of Eqs.~\eqref{eq:fd-ode} and~\eqref{eq:fd-matrix} to decompose each stationary mode amplitude into three basis solutions,
\begin{equation}
\begin{aligned}
\widehat\Psi_{\ell m} &= \widehat\psi^{\,G}_{\ell m} + \sum_{b=r,\phi} w_{b}\,\widehat\psi^{\,b}_{\ell m}\,, \\
\mathbf{g} &= \mathbf{g}^{G} + \mathsf{U}\,\mathbf{w}\,, \qquad
\mathbf{w} = \kappa\,\mathsf{Q}\,\mathbf{g}\,.
\end{aligned}
\label{eq:seedbasis}
\end{equation}
Here we compute $\widehat\psi^{\,G}_{\ell m}$, $\widehat\psi^{\,r}_{\ell m}$, and $\widehat\psi^{\,\phi}_{\ell m}$ by solving the FD equation sourced respectively by $G_{\ell m}$, $B^{r}_{\ell m}$, and $B^{\phi}_{\ell m}$ (with each basis solution driven solely by its corresponding source column); we extract $\mathbf{g}^{G}$ from $\widehat\psi^{\,G}_{\ell m}$, and we form the columns of the $3 \times 2$ response matrix $\mathsf{U}$ from the normalized particle gradients of $\widehat\psi^{\,r}_{\ell m}$ and $\widehat\psi^{\,\phi}_{\ell m}$. Eliminating $\mathbf{g}$, we collapse self-consistency across all evolved modes into a single $2 \times 2$ linear algebraic system for $\mathbf{w}$,
\begin{equation}
\bigl[\mathsf{I}_{2} - \kappa\,\mathsf{Q}\mathsf{U}\bigr]\mathbf{w} = \kappa\,\mathsf{Q}\,\mathbf{g}^{G}\,.
\label{eq:closure}
\end{equation}
For our initial circular orbit at $r_p=9.5M$ with $\eta=0.01$, $h=0.025M$, and unweighted $L=80$, the $2\times 2$ matrix $\mathsf{I}_2-\kappa\,\mathsf{Q}\mathsf{U}$ in Eq.~\eqref{eq:closure} (expressed in the $\mathbf{w}$ basis) has a two-norm condition number of $1.001455$, confirming that the closure system is well conditioned. We accordingly solve Eq.~\eqref{eq:closure} directly for the accelerated initial data.

Finally, to map this closed stationary solution onto the $T = 0$ hyperboloidal slice while preserving discrete compatibility in the compactified wave zone, we apply the coordinate relation $t = T + \tilde{h}(\rho)$ [Eq.~\eqref{eq:height}]:
\begin{equation}
\begin{aligned}
\Psi_{\ell m}(T, \rho) &= \widehat\Psi_{\ell m}\bigl(r(\rho)\bigr)\,
\mathrm{e}^{-\mathrm{i}\omega_{m}[T + \tilde{h}(\rho)]}\,, \\
\Pi_{\ell m}(T, \rho) &= -\mathrm{i}\omega_{m}\Psi_{\ell m}(T, \rho)
\end{aligned}
\label{eq:seedphase}
\end{equation}
evaluated at $T=0$. In practice, solving the hyperboloidal FD system~\eqref{eq:fd-matrix} for each source column $b\in\{G,r,\phi\}$ directly returns $\widetilde\psi_{\ell m}^{\,b}=\mathrm{e}^{-\mathrm{i}\omega_m\tilde{h}}\widehat\psi_{\ell m}^{\,b}$, which already carries the spatial height phase. Forming the linear combination~\eqref{eq:seedbasis} from $\widetilde\psi_{\ell m}^{\,b}$ therefore yields $\Psi_{\ell m}(0,\rho)=\widetilde\Psi_{\ell m}(\rho)$ directly without applying $\mathrm{e}^{-\mathrm{i}\omega_m\tilde{h}}$ a second time.

\section{Inspiral Results}
\label{sec:results}
Using the self-consistent framework of Sec.~\ref{sec:selfconsistent}, we now benchmark the phase accuracy of the osculating-geodesic and adiabatic approximations in the strong-field regime.
\subsection{Inspiral configurations and overview}
\label{sec:design}

We compare three orbital-evolution schemes launched from the same circular geodesic with identical initial radius, azimuth, and orbital frequency:
\begin{enumerate}
\item \emph{Self-consistent evolution} ($\mathrm{SC}_{\mathrm{lin}}$) integrates the coupled system~\eqref{eq:closedtd} with the S5A-lin source~\eqref{eq:two-source}, initialized with the stationary FD field and momentum from Eq.~\eqref{eq:closure}.
\item \emph{Osculating-geodesic evolution} (OSC) drives the orbit with the self-force of the instantaneous tangent geodesic. Both its conservative and dissipative components are interpolated from a mildly eccentric geodesic table built with the geodesic P5 puncture and weighted FD mode sums (Appendix~\ref{app:ecc-fd}).
\item \emph{Adiabatic evolution} (AD) evolves the particle along a sequence of circular geodesics driven solely by the orbit-averaged dissipative self-force, computed independently with a circular FD Green-function solver using the geodesic S5 source and weighted mode sums (Appendix~\ref{app:error-budget}).

\end{enumerate}

We evolve $\mathrm{SC}_{\mathrm{lin}}$ using unweighted mode sums through $L=80$ with spatial spacing $h=0.025M$ and time step $\Delta T=0.00625M$. We adopt direct unweighted mode sums in the production self-consistent runs to avoid potential high-$\ell$ tail-fitting systematics along a dynamical inspiral and to keep an exact discrete correspondence with the linearized omitted-source evolution of Sec.~\ref{sec:src-axis}. As shown in Appendix~\ref{app:l-convergence}, direct summation through $L=80$ already keeps the multipole-truncation error at the micro-radian level. To compare orbital phasing at a common coordinate time $T$, we define the phase shift for $X\in\{\mathrm{OSC},\mathrm{AD}\}$ as
\begin{equation}
\Delta\phi_p^X(T)\equiv\phi_p^X(T)-\phi_p^{\mathrm{SC}_{\mathrm{lin}}}(T)\,,
\label{eq:phase-shift-def}
\end{equation}
so that a positive shift represents a phase lead over $\mathrm{SC}_{\mathrm{lin}}$. Unless stated otherwise, all runs adopt $\eta=0.01$, $r_{p,0}=9.5M$, and $e_0=0$ and evolve through $T=15000M$. Both $\mathrm{SC}_{\mathrm{lin}}$ and OSC start with $u_0^r=0$, whereas in AD the radius of the circular sequence shrinks monotonically from $T=0$ onward (Sec.~\ref{sec:frame-axis}).

Figure~1 and Table~I of Ref.~\cite{companionPRL} summarize the trajectories and endpoint states. By $T=15000M$, the self-consistent inspiral reaches $r_p=6.835535M$ after accumulating $619.21172\ \mathrm{rad}$ ($98.55$ orbits). At the same coordinate time, OSC reaches $6.836274M$ and lags $\mathrm{SC}_{\mathrm{lin}}$ by $0.0224\ \mathrm{rad}$, whereas AD reaches $6.826865M$ and leads by $0.1908\ \mathrm{rad}$. Throughout the evolution, all three orbits remain outside the Schwarzschild ISCO at $6M$. Because the FD initial data correspond to a stationary circular orbit for $T<0$ rather than a slowly inspiraling past, radiation-reaction drift begins abruptly at $T=0$. However, the OSC phase lag relative to $\mathrm{SC}_{\mathrm{lin}}$ remains small over the first third of the run ($8.46\times10^{-4}\ \mathrm{rad}$ at $T=5000M$) before growing steeply in the strong field ($4.88\times10^{-3}\ \mathrm{rad}$ at $10000M$ and $0.0224\ \mathrm{rad}$ at $15000M$), indicating that secular strong-field dynamics dominate over initial-history transients. Moreover, the multi-$\eta$ comparison in Sec.~\ref{sec:both-axes} (and Ref.~\cite{companionPRL}) confirms that this lag exhibits $\eta$-independent 1PA scaling at fixed slow time $s=\eta T/M$. Testing sensitivity to earlier starting radii ($r_{p,0}>9.5M$) is left to future work.

\subsection{Accuracy and scaling of the accelerated source}
\label{sec:src-axis}

\paragraph{Accuracy of the S5A-lin approximation.}
We test S5A-lin on stationary circular orbits, on prescribed eccentric geodesics, and along a self-consistent inspiral.

First, we compare stationary circular-orbit FD solutions at $r_p/M=10$ and $6$ with $\eta=0.01$ and unweighted mode sums through $L=100$. Although all ordinary derivatives of the stationary acceleration components vanish in the corotating frame, their covariant derivatives still retain nonvanishing connection terms. Comparing the converged nonlinear P5A Picard fixed point against the direct linear closure of Eq.~\eqref{eq:closure} yields signed fractional differences $(X_{\rm Picard}-X_{\rm lin})/X_{\rm Picard}$ for $X=(\varphi,\varphi_t,\varphi_r,\varphi_\phi)$ of $(-1.717,0.303,-30.216,0.303)\times 10^{-9}$ at $10M$ and $(-3.245,3.257,-55.445,3.257)\times 10^{-9}$ at $6M$.

Second, we test how the retained and omitted contributions to the normalized source scale with $\eta$ along mildly eccentric geodesics parameterized by the dimensionless semi-latus rectum $p$, eccentricity $e$, and relativistic anomaly (radial phase) $\chi$ [Eq.~\eqref{eq:darwin} of Appendix~\ref{app:ecc-orbit}]. Fixing $p=7$ and $8.5$, we set $e=0.45\eta$ and successively halve $\eta$ from $0.01$ down to $0.00125$. For each contribution $X$ listed in Table~\ref{tab:source-scaling}, we extract the scaling exponent $n$ by fitting $\log\|X/q\|_2$ against $\log\eta$ at fixed $p$, where the norm aggregates 24 equally spaced values of $\chi$ with three spatial points per phase at $(r-r_p)/M=0.05,0.15,-0.15$, $\theta=\pi/2+0.2$, and $\phi-\phi_p=0.3$.

Table~\ref{tab:source-defs} summarizes the three linear source responses ($L_{\rm all}$, $L_c$, and $L_{\rm lin}$) and the resulting decomposition of the total omitted residual relative to the full nonlinear source $\mathcal S_{\rm full}$ (evaluated with the same prescribed FD gradient and $m_p=1$ at each sample point),
\begin{equation}
\begin{aligned}
\Delta_{\rm omit}&=\mathcal S_{\rm full}-G-L_{\rm lin}\\
 &=\underbrace{\Delta_{\rm der}+\Delta_{\rm con}}_{\Delta_{\rm lin}}+\Delta_{\rm nl}\,.
\end{aligned}
\label{eq:two-epsilons}
\end{equation}
As summarized in Table~\ref{tab:source-scaling}, at both values of $p$ the retained linear response $L_{\rm lin}$ scales cleanly as $\eta$, whereas $\Delta_{\rm der}$, $\Delta_{\rm con}$, and $\Delta_{\rm nl}$ each scale as $\eta^2$, yielding a fitted exponent of $2.0005$ for the total residual $\Delta_{\rm omit}$ in both cases. Across the sampled points, these numerical fits confirm the local $O(\eta^2)$ scaling derived in Appendix~\ref{app:pa-local} [Eq.~\eqref{eq:pa-source}].

\begin{figure}[tbp]
\centering
\includegraphics[width=\columnwidth]{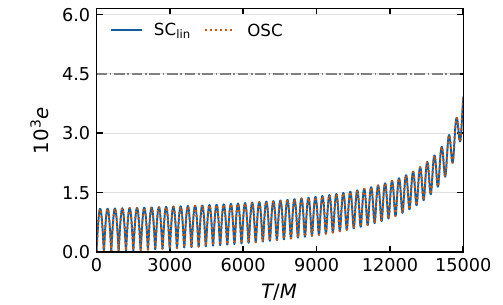}
\caption{Osculating eccentricity $e$ along the $\mathrm{SC}_{\mathrm{lin}}$ (solid blue) and OSC (dotted orange) inspirals. Across the sampled times, the two curves agree to within $4.45\times10^{-6}$, and the upper envelope reaches $3.9\times10^{-3}$, remaining below the maximum eccentricity $e=0.0045$ used in the source scaling test (gray dash-dotted line).}
\label{fig:ecc}
\end{figure}

As confirmed by Fig.~\ref{fig:ecc}, the osculating eccentricities excited along our inspirals remain below the largest eccentricity $e=0.0045$ sampled in this scaling test.

Third, to quantify how the omitted source terms affect the orbital phase, we evaluate the source residual $\Delta_{\rm omit}$ [Eq.~\eqref{eq:two-epsilons}] along the $\mathrm{SC}_{\mathrm{lin}}$ inspiral and project it onto spherical harmonics via Eq.~\eqref{eq:modal-proj}. As in Sec.~\ref{sec:coupled}, the resulting modal forcing vector $\mathbf b_{\rm omit}(T)$ enters only the field-momentum equations [Eq.~\eqref{eq:sbp}].

Writing the coupled system~\eqref{eq:closedtd} as $\dot Y=F(Y)$ for the joint state $Y=(\mathbf x,\mathbf y)$ (Sec.~\ref{sec:coupled}), we add $\lambda\,\mathbf b_{\rm omit}(T)$ to the field equations, evaluating $\mathbf b_{\rm omit}(T)$ along the reference $\mathrm{SC}_{\mathrm{lin}}$ solution $Y_{\rm lin}$. Differentiating with respect to $\lambda$ at $\lambda=0$ yields the linear evolution equation for $\delta Y=(\delta\mathbf x,\delta\mathbf y)\equiv\left.\partial_\lambda Y\right|_{\lambda=0}$,
\[
 \delta\dot Y
 =\left.\frac{\partial F}{\partial Y}\right|_{Y_{\rm lin}}\!\delta Y
   +\bigl(\mathbf 0,\mathbf b_{\rm omit}(T)\bigr)\,,
 \qquad \delta Y(0)=0\,.
\]
We advance $Y_{\rm lin}$ and $\delta Y$ synchronously at each RK4 stage using unweighted mode sums through $L=80$. The perturbed worldline gradient $\delta\mathbf g$ has two pieces: a field contribution $\mathsf O(\mathbf x)\,\delta\mathbf y$ at the reference position, and a displacement contribution from $\delta\mathbf x$. We evaluate $\mathsf O(\mathbf x)\,\delta\mathbf y$ directly, while computing the displacement contribution via centered directional differences. The same directional differences linearize the source feedback and particle equations, including rest-mass evolution. By Eq.~\eqref{eq:particle}, the resulting orbital phase error at fixed coordinate time is
\[
 \delta\phi_p(T)=\int_0^T\!\delta\Omega(T')\,\mathrm dT'\,,
 \qquad
 \delta\Omega=\frac{\delta u^\phi-\Omega\,\delta u^t}{u^t}\,.
\]
At $T=15000M$, this linear response yields a phase error of $\delta\phi_p=-1.78\times10^{-6}\ \mathrm{rad}$, where the negative sign denotes a phase lag relative to $\mathrm{SC}_{\mathrm{lin}}$ (Appendix~\ref{app:error-budget}).

\paragraph{Window dependence at fixed physical initial data.}
To test whether the S5A-lin closure introduces spurious window dependence during evolution, we vary the window width $\sigma_W$ in Eq.~\eqref{eq:window} while keeping the physical initial data fixed. Starting from the $\sigma_W=2M$ FD solution at $r_p(0)=9.5M$ and $\eta=0.01$, we leave the initial particle state unchanged and reduce $\sigma_W$ to $1.75M$ and $1.50M$. Let $\Delta W$ denote the resulting change in the window function, and let $\tilde\Phi^S$ be the full moving P5A puncture evaluated with the reference acceleration. To keep the physical initial field and its time derivative unchanged [Eq.~\eqref{eq:modulated}], we transform the initial residual data to each narrower window by subtracting $\Delta W\,\tilde\Phi^S$ from $\Phi^{\res}$ and $\partial_T(\Delta W\,\tilde\Phi^S)$ from $\partial_T\Phi^{\res}$.

We then evolve each $\mathrm{SC}_{\mathrm{lin}}$ inspiral independently for $500M$, using unweighted mode sums through $L=80$ with $h=0.025M$ and $\Delta T=0.00625M$. Relative to the $\sigma_W=2M$ run, the phase lag attains its maximum magnitude at $T=500M$, reaching $2.89\times10^{-11}\,\mathrm{rad}$ for $\sigma_W=1.75M$ and $6.77\times10^{-11}\,\mathrm{rad}$ for $\sigma_W=1.50M$. These tiny differences confirm that the leading window dependence cancels, as analyzed in Appendix~\ref{app:pa-local}. Even if these $500M$ phase shifts were amplified by two to three orders of magnitude over the full $15000M$ inspiral (as seen for multipole truncation in Appendix~\ref{app:accum}), the resulting window dependence would remain at the $10^{-9}$--$10^{-8}\ \mathrm{rad}$ level, well below the micro-radian error budget.

\paragraph{Initial transient from independent FD solutions.}
The test above shares a single transformed FD solution across windows. Solving Eq.~\eqref{eq:closure} separately in each window, however, yields distinct FD initial data whose worldline gradients can differ at $O(\eta)$ for the same particle state (Appendix~\ref{app:pa-field}). We therefore test whether the resulting homogeneous transient causes a secular 1PA shift or enters only at 2PA order. We solve Eq.~\eqref{eq:closure} for $\sigma_W=2M$ and $1.50M$ at $\eta=0.01$, $0.005$, and $0.0025$. At each $\eta$, we transform the $\sigma_W=2M$ solution to the narrower window as above and subtract its field and momentum from the $\sigma_W=1.50M$ solution.

We propagate each difference for $500M$ under the homogeneous part of Eq.~\eqref{eq:sbp} at the same resolution, sampling all three fields along the $\eta=0.01$ $\mathrm{SC}_{\mathrm{lin}}$ inspiral. In Table~\ref{tab:fd-transient} (Appendix~\ref{app:pa-field}), the $\eta$-normalized time integrals of the $(t,r,\phi)$ gradient magnitudes vary by at most $0.165\%$ across $\eta$, while the final $100M$ contributes under $1.1\times10^{-5}$. Over $500M$, these results confirm rapid decay and an $O(\eta)$ integrated gradient, supporting Eq.~\eqref{eq:pa-seed}. Through the self-force coupling $\kappa=O(\eta)$ [Eq.~\eqref{eq:acc-normalized}], that integrated gradient shifts the orbital state and frequency by $O(\eta^2)$ [Eqs.~\eqref{eq:pa-particle} and~\eqref{eq:pa-gronwall}]. Integrated over $T/M=O(\eta^{-1})$, that $O(\eta^2)$ frequency shift yields an $O(\eta)$ phase difference at fixed slow time $s=\eta T/M$ [Eq.~\eqref{eq:pa-phase}]. Relative to the $O(\eta^{-1})$ 0PA and $O(1)$ 1PA phases [Eq.~\eqref{eq:slow-phase-exp}], this $O(\eta)$ shift enters only at 2PA order, leaving the 1PA phase unaffected.

\begin{table*}[tbp]
\caption{Linear source responses and S5A-lin residual components used in the eccentric-geodesic scaling test [Eq.~\eqref{eq:two-epsilons} and Table~\ref{tab:source-scaling}], written in terms of $C_{j\alpha}$ [Eq.~\eqref{eq:A0}]. Here $A_{c,j}^{\alpha} \equiv \left.D_{\tau}^{j}a^{\alpha}\right|_{\mathrm{d}^{k}a^{\beta}/\mathrm{d}\tau^{k}=0\,(k\ge 1)}$ denotes the $j$th covariant derivative of $a^{\alpha}$ obtained by holding its Schwarzschild components fixed while retaining the connection along the eccentric geodesic at each $D_{\tau}$. The last two columns list which acceleration-dependent contributions are included in or excluded from each quantity.}
\label{tab:source-defs}
\begin{ruledtabular}
\begin{tabular}{p{0.07\textwidth}p{0.27\textwidth}p{0.31\textwidth}p{0.28\textwidth}}
Symbol & Definition & Included terms & Excluded terms \\
\hline
$L_{\rm all}$ & $\sum_{j=0}^{5} C_{j\alpha} A_{j}^{\alpha}$ & All $\mathrm{d}^{k}a^{\alpha}/\mathrm{d}\tau^{k}$ and eccentric connection & $O(\mathbf{A}^{2})$ nonlinear products \\[3pt]
$L_{c}$ & $\sum_{j=0}^{5} C_{j\alpha} A_{c,j}^{\alpha}$ & Eccentric connection (constant $a^{\alpha}$ components) & $\mathrm{d}^{k}a^{\alpha}/\mathrm{d}\tau^{k}$ and $O(\mathbf{A}^{2})$ terms \\[3pt]
$L_{\rm lin}$ & $C_{\rm eff}\mathbf{w} = \sum_{j=0}^{5} C_{j\alpha}(P \mathsf{H}^{j}\mathbf{w})^{\alpha}$ & Circular connection $\mathsf{H}$ [Eq.~\eqref{eq:Bt}] & $\mathrm{d}^{k}a^{\alpha}/\mathrm{d}\tau^{k}$, noncircular connection, and $O(\mathbf{A}^{2})$ terms \\[3pt]
\hline
$\Delta_{\rm der}$ & $L_{\rm all} - L_{c}$ & Ordinary derivatives $\mathrm{d}^{k}a^{\alpha}/\mathrm{d}\tau^{k}$ & --- \\[2pt]
$\Delta_{\rm con}$ & $L_{c} - L_{\rm lin}$ & Noncircular connection correction & --- \\[2pt]
$\Delta_{\rm nl}$ & $\mathcal{S}_{\rm full} - G - L_{\rm all}$ & $O(\mathbf{A}^{2})$ nonlinear products & --- \\[2pt]
$\Delta_{\rm omit}$ & $\mathcal{S}_{\rm full} - G - L_{\rm lin}$ & Total S5A-lin residual ($\Delta_{\rm der} + \Delta_{\rm con} + \Delta_{\rm nl}$) & --- \\
\end{tabular}
\end{ruledtabular}
\end{table*}

\begin{table}[tbp]
\caption{Effective-mass-ratio scaling of the normalized source contributions defined in Table~\ref{tab:source-defs} along eccentric geodesics with $e=0.45\eta$. Exponents $n$ are obtained by fitting $\|X/q\|_2\propto\eta^n$ at each $p$ over $\eta=0.01,0.005,0.0025,0.00125$; for the total residual $\Delta_{\rm omit}$, the three omitted terms are summed prior to taking the norm.}
\label{tab:source-scaling}
\begin{ruledtabular}
\begin{tabular}{lccc}
Source term & $n$ ($p=7$) & $n$ ($p=8.5$) & Expected scaling \\
\hline
$L_{\rm lin}$ & $1.0011$ & $1.0041$ & $O(\eta)$ \\
$\Delta_{\rm der}$ & $2.0002$ & $2.0003$ & $O(\eta^2)$ \\
$\Delta_{\rm con}$ & $2.0001$ & $2.0003$ & $O(\eta^2)$ \\
$\Delta_{\rm nl}$ & $2.0006$ & $2.0008$ & $O(\eta^2)$ \\
\hline
$\Delta_{\rm omit}$ & $2.0005$ & $2.0005$ & $O(\eta^2)$ \\
\end{tabular}
\end{ruledtabular}
\end{table}

\paragraph{Small-eccentricity limit and scaling of the omitted source terms.}
To investigate the scaling of the omitted source terms analytically, consider mildly eccentric geodesics at fixed $p>6$. In units $M=1$, the geodesic relations in Appendix~\ref{app:ecc-orbit} give $r_p=p+O(e)$, $u^r=O(e)$, and $\mathrm d\chi/\mathrm d\tau=\omega_r+O(e)$, where $\omega_r$ is the circular-limit proper-time radial frequency. Each normalized worldline quantity $X\in\{\varphi,\varphi_t,\varphi_r,\varphi_\phi\}$ is constant on a circular geodesic (Appendix~\ref{app:ecc-table}). Expanding $X$ smoothly in $e$ at fixed radial phase $\chi$ therefore leaves an $O(e)$ oscillatory part, so its proper-time derivatives scale as
\begin{equation}
 \frac{\mathrm d^n X}{\mathrm d\tau^n}
 = O\bigl(e\,\omega_r^n\bigr)\,,\qquad 1\le n\le5\,.
 \label{eq:jet-hierarchy}
\end{equation}
Through Eq.~\eqref{eq:acc-normalized}, the ordinary proper-time derivatives of the self-acceleration $a^\alpha=O(\eta)$ therefore scale as $O(\eta e)$, making $\Delta_{\rm der}/q=O(\eta e)$. Similarly, the $O(e)$ noncircular connection correction multiplies $a^\alpha=O(\eta)$ and enters $\Delta_{\rm con}/q$ at the same $O(\eta e)$ order. By contrast, quadratic and higher acceleration products in $\Delta_{\rm nl}/q$ survive even at $e=0$ at $O(\eta^2)$, yielding
\begin{equation}
 \frac{\Delta_{\rm omit}}{q}
 =\underbrace{\frac{\Delta_{\rm der}+\Delta_{\rm con}}{q}}_{O(\eta e)}
 +\underbrace{\frac{\Delta_{\rm nl}}{q}}_{O(\eta^2)}\,.
 \label{eq:omit-scaling}
\end{equation}
For $e=O(\eta)$, both terms in Eq.~\eqref{eq:omit-scaling} scale as $O(\eta^2)$, in full agreement with the numerical results in Table~\ref{tab:source-scaling}. Along a quasicircular inspiral, the slow $O(\eta)$ radial drift likewise enters $\Delta_{\rm omit}/q$ at $O(\eta^2)$ (Appendix~\ref{app:pa-local}). By contrast, on orbits with fixed finite eccentricity as $\eta\to0$, the linear residual $(\Delta_{\rm der}+\Delta_{\rm con})/q$ enters at $O(\eta)$.

\subsection{Osculating-geodesic and adiabatic evolutions}
\label{sec:frame-axis}

The OSC and AD approximations evaluate the FD self-force on different geodesic families. At each OSC stage, we identify the instantaneous tangent geodesic and interpolate the field gradient at its semi-latus rectum $p$, eccentricity $e$, and radial phase $\chi$ (Appendix~\ref{app:ecc-table}). This prescription retains both the conservative and dissipative self-force components and evolves the rest mass via Eq.~\eqref{eq:particle}, exciting the small osculating eccentricity shown in Fig.~\ref{fig:ecc}.

By contrast, AD retains only the orbit-averaged dissipative self-force. Starting from circular initial data, the particle evolves along a sequence of circular geodesics on which $u_c^r=0$ and helical symmetry gives $\varphi_t+\Omega\varphi_\phi=0$. Consequently, $u^\alpha\varphi_\alpha=0$ and the rest mass stays constant at $m_p=1$. Equation~\eqref{eq:acc-normalized} then yields the orbit-averaged rates of change of the specific energy $E=-u_t$ and angular momentum $\mathcal L=u_\phi$,
\begin{equation}
\left\langle\frac{\mathrm{d}E}{\mathrm{d}\tau}\right\rangle = -\kappa M\,\langle\varphi_{t}\rangle\,, \qquad
\left\langle\frac{\mathrm{d}\mathcal L}{\mathrm{d}\tau}\right\rangle = \kappa M\,\langle\varphi_{\phi}\rangle\,,
\label{eq:ad-fluxes}
\end{equation}
where $\langle\cdot\rangle$ denotes an orbital average and $\kappa=\eta/m_p$. The ratio of these two rates matches the slope of the circular-geodesic sequence in the $(\mathcal L,E)$ plane,
\begin{equation}
\frac{\langle\mathrm{d}E/\mathrm{d}\tau\rangle}{\langle\mathrm{d}\mathcal L/\mathrm{d}\tau\rangle} = \frac{\mathrm{d}E}{\mathrm{d}\mathcal L} = \Omega\,, \qquad M\Omega = \left(\frac{r_p}{M}\right)^{-3/2}\,.
\label{eq:circ-tangent}
\end{equation}
The energy flux in Eq.~\eqref{eq:ad-fluxes} therefore drives a slow radial drift along this circular sequence,
\[
 \frac{\mathrm d r_p}{\mathrm d\tau}
 =\frac{\langle\mathrm dE/\mathrm d\tau\rangle}{\mathrm dE/\mathrm d r_p}\,.
\]
Here $r_p$ parameterizes successive circular geodesics, each having zero radial velocity, and we obtain the orbital phase by integrating $\mathrm d\phi_p/\mathrm dT=\Omega$.

By $T=15000M$, AD leads OSC by $0.2132\ \mathrm{rad}$. This offset reflects both the omission of the conservative self-force and the replacement of the instantaneous dissipative force by its circular orbit average.

\subsection{Phase uncertainties from the AD and OSC force tables}
\label{sec:phase-transfer}

To quantify the phase uncertainty introduced by each precomputed force table, we apply uniform flux perturbations in AD and rebuild the eccentric force table at higher resolution in OSC, comparing each modified evolution with its reference phase at $T=15000M$.

\paragraph{Adiabatic force-table uncertainty.}
Because the adiabatic (AD) evolution relies solely on the circular-orbit dissipative gradient $\varphi_{t}(r_{p})$ (Sec.~\ref{sec:frame-axis}), we assess its sensitivity to table errors by applying a uniform relative rescaling $\varphi_{t} \to (1 + \delta_f)\varphi_{t}$ and writing the resulting accumulated phase shift $\delta\phi_p^{\rm AD}(\delta_f) \equiv \phi_{p,\delta_f}^{\rm AD}(T) - \phi_p^{\rm AD}(T)$ as
\begin{equation}
\delta\phi_p^{\rm AD}(\delta_f) = K_{\mathrm{AD}}\,\delta_f + O(\delta_f^{2})\,, \qquad
K_{\mathrm{AD}} \equiv \left.\frac{\partial\delta\phi_p^{\rm AD}}{\partial\delta_f}\right|_{\delta_f = 0}\,,
\label{eq:transfer-def}
\end{equation}
where $\phi_p^{\rm AD}(T)$ denotes the unperturbed AD phase and $\Omega^{\rm AD}=\mathrm d\phi_p^{\rm AD}/\mathrm dT$. This transfer coefficient admits an exact closed form. Along the circular geodesic family, the flux $\varphi_{t}$, energy $E(r_{p})$, and redshift factor $u^{t}(r_{p})$ depend on $r_{p}$ alone, so the inspiral rate $\mathrm{d}r_{p}/\mathrm{d}T$ is autonomous. Rescaling $\varphi_{t}$ by $(1 + \delta_f)$ therefore simply compresses the radiation-reaction clock, $r_{p,\delta_f}(T) = r_{p}\bigl((1 + \delta_f)T\bigr)$, and integrating $\Omega(r_{p})$ over coordinate time yields
\begin{equation}
\begin{aligned}
\phi_{p,\delta_f}^{\rm AD}(T) &= \int_{0}^{T}\Omega\bigl(r_{p,\delta_f}(T')\bigr)\,\mathrm{d}T' \\
&= \frac{1}{1+\delta_f}\int_{0}^{(1+\delta_f)T}\Omega\bigl(r_{p}(T')\bigr)\,\mathrm{d}T' \\
&= \frac{\phi_p^{\rm AD}\bigl((1+\delta_f)T\bigr)}{1+\delta_f}\,.
\end{aligned}
\label{eq:ad-clockscale}
\end{equation}
Expanding Eq.~\eqref{eq:ad-clockscale} to first order in $\delta_f$ gives $K_{\mathrm{AD}} = T\Omega^{\rm AD}(T) - \phi_p^{\rm AD}(T)$. At $T = 15000M$, with $T\Omega^{\rm AD}(T) = 840.929\ \mathrm{rad}$ and $\phi_p^{\rm AD}(T) = 619.403\ \mathrm{rad}$, this predicts $K_{\mathrm{AD}} = 221.526\ \mathrm{rad}$. Notice that $K_{\mathrm{AD}} \approx 0.36\,\phi_p^{\rm AD}(T)$, showing why a naive estimate $\delta\phi_p^{\rm AD} \simeq \delta_f\phi_p^{\rm AD}(T)$ would overestimate the error by nearly a factor of three: the flux perturbation acts on the radial inspiral rate rather than on the orbital frequency directly.

We verify this analytical prediction numerically by evolving AD at $\delta_f = 0$, $10^{-4}$, and $2 \times 10^{-4}$, obtaining endpoint phases of $619.402539$, $619.424697$, and $619.446862\ \mathrm{rad}$ at $T = 15000M$. The $\delta_f = 0$ control matches the $619.40254\ \mathrm{rad}$ AD endpoint reported in Ref.~\cite{companionPRL} to the quoted precision. The two perturbed shifts scale by $2.0004$ (confirming linearity), and both yield $K_{\mathrm{AD}} = 221.6\ \mathrm{rad}$, agreeing with the analytical value to within $0.05\%$. Multiplying $K_{\mathrm{AD}}$ by the relative differences in $\varphi_t$ between this weighted AD circular FD force library and the literature reference values listed in Table~\ref{tab:fdvalues} ($7.34 \times 10^{-8}$ at $r_{p} = 10M$ and $1.51 \times 10^{-7}$ at $6M$) yields an estimated accumulated AD phase uncertainty under a uniform rescaling of $\simeq 3.35\times10^{-5}\ \mathrm{rad}$.

\paragraph{Osculating-geodesic force-table uncertainty.}
The osculating-geodesic (OSC) evolution cannot be calibrated by a single scalar rescaling, because its precomputed table stores the normalized field $\varphi$ and its three coordinate derivatives across $(p, e, \chi)$ whose interpolation and truncation errors vary as functions over the domain. Instead, we measure the table's phase impact directly by rebuilding it twice at higher accuracy and re-evolving to $T = 15000M$. Refining the $(p, e)$ Chebyshev grid from $17 \times 5$ to $21 \times 7$ at fixed mode cutoffs shifts $\phi_{p}(15000M)$ by $8.8 \times 10^{-10}\ \mathrm{rad}$, while raising the frequency-domain cutoffs (multipole order $L$, radial-harmonic cutoff $\lvert n\rvert_{\max}$, and orbital time-sample count $N_{t}$) from $(80, 18, 64)$ to $(100, 24, 128)$ on the production grid shifts it by $-3.7 \times 10^{-9}\ \mathrm{rad}$. Together, these refinements yield an estimated OSC table phase uncertainty of $\lesssim 5 \times 10^{-9}\ \mathrm{rad}$.

\subsection{Effective-mass-ratio scaling, 1PA dephasing, and numerical convergence}
\label{sec:both-axes}
At $T=15000M$, the phase shifts in Eq.~\eqref{eq:phase-shift-def} exceed the force-table uncertainties of Sec.~\ref{sec:phase-transfer} by more than $4\times10^6$ for OSC and $5\times10^3$ for AD. Below, we first summarize the effective-mass-ratio scaling of the $\mathrm{OSC}$--$\mathrm{SC}_{\mathrm{lin}}$ phase shift, next examine how the AD--OSC phase difference scales with $\eta$ at fixed coordinate time and at fixed semi-latus rectum, and finally review the post-adiabatic scaling of the S5A-lin truncation error.

\paragraph{Effective-mass-ratio scaling of the $\mathrm{OSC}$--$\mathrm{SC}_{\mathrm{lin}}$ dephasing.}
Our companion Letter~\cite{companionPRL} (Table~II and Fig.~2) directly tests the mass-ratio scaling of $\Delta\phi_{\mathrm{OSC}-\mathrm{SC}_{\mathrm{lin}}}\equiv\Delta\phi_p^{\mathrm{OSC}}=\phi_p^{\mathrm{OSC}}-\phi_p^{\mathrm{SC}_{\mathrm{lin}}}$ by repeating both evolutions at $\eta=0.005$. Halving $\eta$ cuts the short-time phase shift ($T\le 500M$) by roughly a factor of four, reflecting $O(\eta^2)$ scaling. At fixed slow time $s=\eta T/M$, by contrast, the $\eta=0.01$ and $0.005$ curves agree to a relative $L_2$ difference of $0.197\%$ over $0\le s\le 50$ ($0.187\%$ at $s=50$), confirming that the OSC lag relative to $\mathrm{SC}_{\mathrm{lin}}$ is an $\eta$-independent 1PA effect.

\begin{table*}[tbp]
\caption{Effective-mass-ratio scaling of $\Delta\phi_{\mathrm{AD-OSC}}=\phi_p^{\mathrm{AD}}-\phi_p^{\mathrm{OSC}}$. The left columns give the ratio $\Delta\phi_{\mathrm{AD-OSC}}(0.005)/\Delta\phi_{\mathrm{AD-OSC}}(0.01)$ at equal coordinate time. The right columns give the phase differences at equal dimensionless semi-latus rectum $p$ and the ratio $\Delta\phi_{\mathrm{AD-OSC}}(0.01)/\Delta\phi_{\mathrm{AD-OSC}}(0.005)$, evaluated from unrounded values.}
\label{tab:ad-osc-scaling}
\begin{ruledtabular}
\begin{tabular}{rr@{\hspace{3em}}rrrr}
\multicolumn{2}{c}{Fixed-$T$ halving ratio} & \multicolumn{4}{c}{Fixed-$p$ phase difference $\Delta\phi_{\mathrm{AD-OSC}}$ [rad]} \\
$T/M$ & Ratio & $p$ & $\eta=0.01$ & $\eta=0.005$ & Ratio \\
\hline
50  & $0.49976$ & $9.0$ & $-0.0766$ & $-0.0762$ & $1.005$ \\
100 & $0.49940$ & $8.5$ & $-0.1572$ & $-0.1567$ & $1.003$ \\
200 & $0.49766$ & $8.0$ & $-0.2413$ & $-0.2411$ & $1.001$ \\
500 & $0.49417$ & $7.5$ & $-0.3306$ & $-0.3297$ & $1.003$ \\
    &           & $7.0$ & $-0.4204$ & $-0.4209$ & $0.999$ \\
\end{tabular}
\end{ruledtabular}
\end{table*}

\paragraph{AD--OSC scaling at fixed coordinate time.}
To check short-time mass-ratio scaling between AD and OSC, we evaluate $\Delta\phi_{\mathrm{AD-OSC}}\equiv\phi_p^{\mathrm{AD}}-\phi_p^{\mathrm{OSC}}$ at $\eta=0.01$ and $0.005$ (Table~\ref{tab:ad-osc-scaling}, left). At fixed $T$, the leading force difference is $O(\eta)$ and therefore produces an $O(\eta)$ phase shift. Consistent with this scaling, the ratio $\Delta\phi_{\mathrm{AD-OSC}}(0.005)/\Delta\phi_{\mathrm{AD-OSC}}(0.01)$ starts near $1/2$, decreasing gently from $0.49976$ at $50M$ to $0.49417$ at $500M$ as the larger-$\eta$ inspiral moves more rapidly into the strong-field region.

\paragraph{AD--OSC dephasing across a fixed radial interval.}
Over the radiation-reaction timescale $T/M = O(\eta^{-1})$, inspirals are instead tracked across a given radial or frequency band rather than at fixed $T$. Over this duration, an $O(\eta)$ secular frequency shift integrates to an $\eta$-independent 1PA offset, $\Delta\phi \sim \delta\Omega\,T = O(1)$. We test this scaling by aligning AD and OSC at equal $p$ for $\eta = 0.01$ and $\eta = 0.005$ (Table~\ref{tab:ad-osc-scaling}, right). Because AD inspirals slightly faster in radius than OSC, it completes fewer orbits across a fixed radial interval. This reverses the sign of $\phi_{p}^{\mathrm{AD}}(p) - \phi_{p}^{\mathrm{OSC}}(p)$ relative to the fixed-$T$ comparison above. As the orbit shrinks from $p = 9.0$ to $p = 7.0$, $\lvert\phi_{p}^{\mathrm{AD}}(p) - \phi_{p}^{\mathrm{OSC}}(p)\rvert$ grows monotonically from $0.077\ \mathrm{rad}$ to $0.42\ \mathrm{rad}$. At each of the five sampled values of $p$, the phase differences at the two values of $\eta$ agree to within $0.5\%$. Halving $\eta$ increases the time required to evolve from $p=9.0$ to $p=7.0$ by factors of $2.0000$ for AD and $1.9992$ for OSC, consistent with the radiation-reaction timescale $T/M=O(\eta^{-1})$. At fixed $p$, the AD--OSC phase difference is therefore consistent with an $O(1)$ 1PA contribution.

\paragraph{1PA accuracy of the S5A-lin source truncation.}
To determine the post-adiabatic order of the S5A-lin approximation, we expand the phase of a quasicircular inspiral at fixed slow time $s=\eta T/M$~\cite{hinderer2008},
\begin{equation}
 \phi_p(T;\eta)=\eta^{-1}\phi_0(s)
                 +\phi_1(s)+O(\eta),
\label{eq:slow-phase-exp}
\end{equation}
with 0PA and 1PA coefficients $\phi_0$ and $\phi_1$, respectively.
Appendix~\ref{app:pa-accuracy} bounds the orbital phase error produced by the $O(\eta^2)$ source residual $\Delta_{\rm omit}/q$, as well as by the compensated source difference between two window functions, which is likewise $O(\eta^2)$ on a common worldline (Appendix~\ref{app:pa-local}). Given bounded retarded propagation and a uniformly $O(\eta^2)$ initial gradient response [Eqs.~\eqref{eq:pa-bound} and~\eqref{eq:pa-seed}], either source difference induces an $O(\eta^2)$ shift in the worldline gradient. Multiplying by $\kappa=O(\eta)$ then yields $O(\eta^3)$ perturbations to the four-acceleration and rest-mass evolution rate [Eq.~\eqref{eq:pa-particle}].

As the two orbits separate, the retarded field also responds to their relative displacement. By axial symmetry, the retarded kernels depend on the source and observation azimuths only through their difference. Taking the kernels and their first variations to share a decay envelope with finite first moment in the propagation delay, radial stability implies $\phi_p^{\rm full}-\phi_p^{\rm lin}=O(\eta)$ at fixed slow time [Appendix~\ref{app:pa-phase}, Eq.~\eqref{eq:pa-phase}]. Independent FD solutions in different windows can also introduce an $O(\eta)$ initial transient, which preserves the same $O(\eta)$ phase bound when it obeys Eq.~\eqref{eq:pa-seed}. Table~\ref{tab:fd-transient} tests this integral condition over the first $500M$. In both cases, S5A-lin preserves the complete 0PA and 1PA coefficients $\phi_0$ and $\phi_1$ in Eq.~\eqref{eq:slow-phase-exp}.

\paragraph{Discretization and time-integrator convergence.}
Finally, we assess the sensitivity of the orbital phase to numerical resolution. In the weighted $L=80$ self-consistent evolutions, halving $(h, \Delta T)$ from $(0.025M, 0.00625M)$ to $(0.0125M, 0.003125M)$ changes the orbital state at $T=500M$ by $\delta r_{p} = -1.39 \times 10^{-11}M$, $\delta\phi_{p} = 3.63 \times 10^{-12}\ \mathrm{rad}$, and $\delta\Omega = 8.81 \times 10^{-14}M^{-1}$ (Table~\ref{tab:hconv}). At $T = 15000M$, fitting six unweighted multipole cutoffs over $30 \le L \le 100$ yields an estimated $L = 80$ phase error of $3.23 \times 10^{-6}\ \mathrm{rad}$ (Appendix~\ref{app:l-convergence}). At $T = 15000M$, two independent OSC integrators, one evolving the particle coordinates and velocites and the other evolving the osculating orbital elements, agree to $1.2 \times 10^{-11}\ \mathrm{rad}$. Doubling the OSC step density from $500$ to $1000$ steps per orbit shifts $\phi_{p}$ by $2 \times 10^{-11}\ \mathrm{rad}$, while refining the AD proper-time step from $0.05M$ to $0.002M$ alters $\phi_{p}$ by at most $10^{-9}\ \mathrm{rad}$. Table~\ref{tab:errbudget} in Appendix~\ref{app:error-budget} summarizes these numerical phase errors alongside the phase error from the omitted source terms and the fixed-initial-data window-width tests.

\subsection{Asymptotic radiation and dynamical rest mass}
\label{sec:wave-mass}
\begin{table}[tbp]
\caption{Normalized rest mass $m_p=\mu/\mu_0$ and fractional mass gain at $T=15000M$.}
\label{tab:mass}
\begin{ruledtabular}
\begin{tabular}{lcc}
Quantity & $\mathrm{SC}_{\mathrm{lin}}$ & OSC \\
\hline
$\mu/\mu_{0}$                     & $1.0000229477$ & $1.0000232397$ \\
$(\mu/\mu_{0} - 1) \times 10^{6}$ & $22.95$        & $23.24$        \\
\end{tabular}
\end{ruledtabular}
\end{table}

\begin{figure}[tbp]
\centering
\includegraphics[width=\columnwidth]{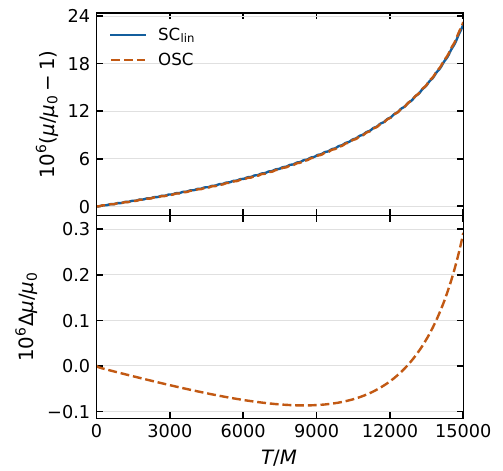}
\caption{Evolution of the normalized dynamical rest mass $m_p=\mu/\mu_0$ along the $15000M$ inspiral. The upper panel compares $10^6(m_p-1)$ for $\mathrm{SC}_{\mathrm{lin}}$ (solid blue) and OSC (dashed orange), and the lower panel shows their difference $10^6(m_p^{\mathrm{OSC}}-m_p^{\mathrm{SC}_{\mathrm{lin}}})$.}
\label{fig:mass}
\end{figure}

\paragraph{Radiation at future null infinity.}
We extract the outgoing scalar modes directly at future null infinity $\mathcal{I}^{+}$ and report their amplitudes per unit charge. At observation time $T_{\rm out}=15000M$, the $\mathrm{SC}_{\mathrm{lin}}$ waveform consists of a slowly varying, essentially nonradiative monopole ($\lvert\Psi_{00}\rvert/q=2.67$) together with the dominant oscillatory modes $\lvert\Psi_{11}\rvert/q=0.416$ and $\lvert\Psi_{22}\rvert/q=0.137$. Together with their negative-$m$ partners, these two radiative modes carry $87.6\%$ of the instantaneous scalar energy flux computed from $\sum_{\ell m}\lvert\partial_T\Psi_{\ell m}\rvert^2$ through $L=80$.

\paragraph{Dynamical rest-mass evolution.}
Rest-mass evolution is governed by the worldline projection $U_g=u^\alpha\varphi_\alpha$ of the residual-field gradient [Eq.~\eqref{eq:particle}]. As shown in Fig.~\ref{fig:mass} and Table~\ref{tab:mass}, the fractional mass gain by $T=15000M$ reaches $2.295\times10^{-5}$ in $\mathrm{SC}_{\mathrm{lin}}$ and $2.324\times10^{-5}$ in OSC. Their difference, $m_p^{\mathrm{OSC}}-m_p^{\mathrm{SC}_{\mathrm{lin}}}=2.920\times10^{-7}$, amounts to $1.27\%$ of the self-consistent mass gain.

To check the internal consistency of this mass evolution, we note that $U_g = \mathrm{d}\varphi_p/\mathrm{d}\tau$ along the $\mathrm{SC}_{\mathrm{lin}}$ worldline, with $\varphi_p=\Phi^{\mathrm{res}}(z(T))/q$. Integrating Eq.~\eqref{eq:particle} from $m_p(0)=1$ then yields the exact first integral used in Eq.~\eqref{eq:pa-coeff},
\[
 m_p(T)-1=-\eta M\,[\varphi_p(T)-\varphi_p(0)]\,.
\]
In $\mathrm{SC}_{\mathrm{lin}}$, this identity holds to within $5\times10^{-17}$ across all $15\,001$ samples spaced by $M$.

\section{Discussion}
\label{sec:discussion}
In this paper, we have presented a high-precision $(1+1)$-dimensional time-domain effective-source framework for self-consistent scalar self-force inspirals in Schwarzschild spacetime. Along slowly evolving quasicircular inspirals, S5A-lin preserves the complete 1PA orbital phase of the full moving S5A model, with both the omitted source terms and the choice of window function entering only at 2PA order. This 1PA framework accounts self-consistently for retarded field feedback, secular orbital drift, and dynamical rest-mass variation.

To achieve a high-precision evolution, we reduce the field to $(1+1)$-dimensional spherical-harmonic modes on a hyperboloidal compactified grid extending to $\mathcal{I}^{+}$ with SBP--SAT radial discretization. This concentrates all spatial resolution along one dimension and decouples angular from radial convergence. Within this $(1+1)$-dimensional architecture, we develop four key methodological advances. First, to construct the fifth-order accelerated puncture (P5A, through $O(\varepsilon^{3})$) and its $C^{1}$ effective source (S5A) without the $\sim 10^{9}$-node symbolic expression swell and $\sim 10^{20}$ operation count of explicit coordinate expansions, we evaluate all world-function algebra numerically using a truncated quotient-ring method (Sec.~\ref{sec:quotient-ring} and Appendix~\ref{app:recurrences}). Second, to avoid runtime angular projections across millions of time steps, we exploit azimuthal phase factorization and the circular-velocity offset $v$ to precompute a global Chebyshev mother table offline and compress it on the fly into a trajectory-following $18$-term local child table, preserving the mother table to the double-precision floor ($E^{X}_{\infty} \le 7.48\times10^{-15}$ along the sampled path, Sec.~\ref{sec:sourcetable}). Third, to incorporate worldline acceleration without nonlinear multi-mode iterations, we combine the circular-connection contributions from all six linear acceleration responses into two effective basis columns (Sec.~\ref{sec:A0}); we verify that the S5A-lin and full nonlinear circular FD gradients have a maximum relative difference of $5.54\times10^{-8}$ and that, at fixed $e/\eta$, the retained linear response scales as $\eta$ while the total residual scales as $\eta^2$ in the local source tests (Sec.~\ref{sec:src-axis}). Fourth, to avoid the slow monopole relaxation excited by zero initial data (Appendix~\ref{app:startup}), we initialize the time-domain modes directly from a co-discretized frequency-domain stationary solution closed algebraically via a $2 \times 2$ linear system, enabling full-strength self-force evolution from $T = 0$ (Sec.~\ref{sec:seedclosure}).

Building on these methodological developments, we evolve the coupled system at $\eta = 0.01$ over $T = 15000M$ ($98.55$ orbits, sweeping from $r_{p,0} = 9.5M$ down to $6.835535M$). For the S5A-lin source, the unweighted $L=80$ phase differs from its six-point $L \to \infty$ extrapolation by $3.23\times10^{-6}\ \mathrm{rad}$. In the weighted $L=80$ test over $500M$, halving both $h$ and $\Delta T$ yields a maximum absolute phase difference of $8.88 \times 10^{-12}\ \mathrm{rad}$. We estimate the phase errors from the force tables at $\lesssim 5 \times 10^{-9}\ \mathrm{rad}$ for OSC and $\simeq 3.35 \times 10^{-5}\ \mathrm{rad}$ for AD. By contrast, earlier $(3+1)$-dimensional self-consistent studies faced either $\sim 2\%$ local periastron force errors without effective-source acceleration feedback~\cite{diener2012} or $0.2$--$1\ \mathrm{rad}$ phase uncertainties over $41$ orbits following a $1500M$ relaxation period and gradual force turn-on~\cite{wittek2024}. Relative to those simulations, we improve cumulative self-consistent phase precision by four to five orders of magnitude and cleanly resolve pre-ISCO 1PA dephasing.

Section~\ref{sec:results} and our companion Letter~\cite{companionPRL} compare the three inspiral models directly. By $T=15000M$, OSC lags $\mathrm{SC}_{\mathrm{lin}}$ by $0.0224\ \mathrm{rad}$, whereas AD leads it by $0.1908\ \mathrm{rad}$. Halving $\eta$ from $0.01$ to $0.005$ collapses $\Delta\phi_{\mathrm{OSC}-\mathrm{SC}_{\mathrm{lin}}}$ onto a single curve at fixed slow time $s=\eta T/M$ (with a $0.197\%$ relative $L_2$ difference over $0\le s\le 50$), directly confirming that replacing the accelerated inspiraling worldline with instantaneous tangent geodesics introduces an $\eta$-independent 1PA phase error. When aligned at fixed semi-latus rectum $p$, the AD--OSC phase difference reverses sign because AD reaches each sampled radius earlier and thus accumulates less phase. Across all five sampled values of $p$, halving $\eta$ shifts this difference by less than $0.5\%$, consistent with an $O(1)$ 1PA contribution.

For the S5A-lin closure itself, the linear response to the omitted source terms yields a phase error of $-1.78\times10^{-6}\ \mathrm{rad}$ at $T=15000M$, corresponding to a small phase lag relative to $\mathrm{SC}_{\mathrm{lin}}$. Over the same $15000M$ interval, the fractional rest-mass gain reaches about $2.3\times10^{-5}$ in both $\mathrm{SC}_{\mathrm{lin}}$ and OSC, while the self-consistent rest mass satisfies the exact worldline first integral to within $5\times10^{-17}$.

Although the present study focuses on pre-ISCO, quasicircular scalar inspirals with small eccentricity ($r_{p} \gtrsim 6.83M$, $e \lesssim 4 \times 10^{-3}$), our approach could also be applied to gravitational inspirals in Schwarzschild spacetime. Building on recent work on second-order effective sources~\cite{upton2026,leather2026}, we aim to evolve the first- and second-order metric perturbations together with the orbit. The central challenge is to construct the noncompact quadratic source from the evolving first-order field throughout the domain and regularize it near the accelerated worldline. We would also need to establish that the choice of window function affects the orbital phase only at 2PA or beyond. A detailed analysis is left for our future work.

\vspace{5mm}
\noindent \textbf{Acknowledgments}
This work is supported by the National Key R$\&$D Program of China (Grant No.~2021YFC2203002) and the National Natural Science Foundation of China (Grant No.~12475058).

\appendix

\section{Coefficient Recurrences on the Truncation Ring}
\label{app:recurrences}

To avoid the combinatorial expression swell of symbolic coordinate expansions when evaluating the fifth-order puncture and its effective source, Sec.~\ref{sec:quotient-ring} propagates series coefficients numerically on truncated algebraic rings. This appendix provides the complete closed-form recurrences, domain conditions, and arithmetic operation counts for every elementary operation used in that evaluator.

\subsection{Truncated series and Laurent valuation}

For regular (non-negative-power) formal series truncated at degree $N$, we work in the quotient ring $\mathbb{R}[[\varepsilon]]/(\varepsilon^{N+1})$ and represent each element by the $(N+1)$-tuple of coefficients in
\begin{equation}
a(\varepsilon) = \sum_{k=0}^{N} a_{k}\varepsilon^{k}\,.
\end{equation}
For any unary nonlinear operation $c = \Phi(a)$ (inversion, square root, or trigonometric evaluation) or binary product $c = ab$ yielding $c(\varepsilon) = \sum_{k=0}^{N} c_{k}\varepsilon^{k}$, matching coefficients of like powers of $\varepsilon$ in the defining relation produces a triangular linear system for $c_{k}$ ($k \ge 1$) in terms of previously computed lower-order coefficients. Each coefficient is therefore determined explicitly and uniquely in a single pass from low to high order, avoiding both symbolic algebra and iterative solves.

To handle singular quantities carrying negative powers of $\varepsilon$, that is, elements of the formal Laurent field $\mathbb{R}((\varepsilon))$ with a finite principal part, we factor out the leading power of any nonzero series $a(\varepsilon)$ as 
\begin{equation} 
a(\varepsilon) = \varepsilon^{v} u(\varepsilon)\,, \qquad v \in \mathbb{Z}\,, \quad u(0) = u_{0} \neq 0\,, 
\end{equation} 
where $v$ is the integer valuation and $u(\varepsilon)$ is a normalized unit power series. This factorization decouples the singular scaling $\varepsilon^v$ from the regular part $u(\varepsilon)$, allowing us to apply standard truncated arithmetic in $\mathbb{R}[[\varepsilon]]/(\varepsilon^{N+1})$ directly to $u(\varepsilon)$. Under this representation, the valuation $v$ and domain restrictions are governed by the following operation-specific rules:
\begin{enumerate} 
\item Algebraic operations (Multiplication and Inversion): Multiplying two series adds their valuations ($v_{ab} = v_{a} + v_{b}$) and multiplies their normalized unit parts ($u_{ab} = u_{a}u_{b}$). Inversion negates the valuation ($v_{1/a} = -v_{a}$) and inverts the unit series ($u_{1/a} = u_{a}^{-1}$). 
\item Square-root extraction: Computing $\sqrt{a(\varepsilon)} = \varepsilon^{v/2}\sqrt{u(\varepsilon)}$ within real, integer-power Laurent series requires $v$ to be even (to avoid half-integer powers) and $u_{0} > 0$, selecting the principal branch $c_{0} = +\sqrt{u_{0}}$. 
\item Trigonometric evaluations: The recurrences for $\sin a(\varepsilon)$ and $\cos a(\varepsilon)$ are restricted to regular inputs without negative powers ($v \ge 0$), where the leading term is evaluated analytically via $\sin a_{0}$ and $\cos a_{0}$ (with $a_0 = 0$ if $v > 0$). Although expressions with $v < 0$, such as $\sin(1/\varepsilon)$, admit a Laurent expansion around $\varepsilon = 0$, they exhibit an essential singularity with infinitely many negative powers, falling outside the finite-principal-part domain considered here.
\end{enumerate}

From a computational standpoint, intermediate unit series $u(\varepsilon)$ must be retained to a sufficiently high relative truncation degree $N$ to guarantee the desired absolute order in the final output. This extra buffer is necessary because operations such as dividing by a higher-order term ($v > 0$) or differentiating with respect to spatial coordinates can shift the valuation downward or cancel leading coefficients, thereby consuming available higher-order terms.

\subsection{Recurrence table and operation counts}

Table~\ref{tab:recur} collects the recurrence formulas, validity conditions, and arithmetic costs for all operations at truncation degree $N$. For a factored Laurent series $a(\varepsilon)=\varepsilon^v u(\varepsilon)$, the reciprocal and square-root rows act on the unit series $u(\varepsilon)$, with $a_0$ replaced by $u_0$.

\begin{table*}[tbp]
\caption{Order-by-order coefficient recurrences on $\mathbb{R}[[\varepsilon]]/(\varepsilon^{N+1})$ ($0 \le k \le N$), their validity conditions, and their cost. The last column counts the scalar coefficient products inside the convolution sums; for integer exponentiation it counts full ring products instead.}
\label{tab:recur}
\begin{ruledtabular}
\begin{tabular}{p{0.13\textwidth}p{0.37\textwidth}p{0.14\textwidth}p{0.24\textwidth}}
Operation & Coefficient recursion ($k \ge 1$ unless noted) & Condition & Cost (coefficient products) \\
\hline
Product $c = ab$ & $c_{k} = \sum_{i+j=k} a_{i}b_{j}$ ($0 \le k \le N$) & None &
$\dfrac{(N+1)(N+2)}{2}$ \\[6pt]
Inverse $c = a^{-1}$ & $c_{0} = \dfrac{1}{a_{0}}$,\quad
$c_{k} = -\dfrac{1}{a_{0}}\sum_{j=1}^{k} a_{j}c_{k-j}$ & $a_{0} \neq 0$ &
$\dfrac{N(N+1)}{2}$ \\[6pt]
Quotient $c = a/b$ & Evaluate $b^{-1}$ and multiply $c = a\cdot b^{-1}$ & $b_{0} \neq 0$ &
$\dfrac{N(N+1) + (N+1)(N+2)}{2}$ \\[6pt]
Square root $c = \sqrt{a}$ & $c_{0} = \sqrt{a_{0}}$,\quad
$c_{k} = \dfrac{1}{2c_{0}}\Bigl(a_{k} - \sum_{j=1}^{k-1} c_{j}c_{k-j}\Bigr)$ & $a_{0} > 0$, even $v$ &
$\dfrac{N(N-1)}{2}$ \\[6pt]
Sine $s = \sin a$ & $s_{0} = \sin a_{0}$,\quad
$s_{k} = \dfrac{1}{k}\sum_{j=1}^{k} (j a_{j})\,c_{k-j}$ & $v \ge 0$ &
$\dfrac{N(N+1)}{2}$ \\[6pt]
Cosine $c = \cos a$ & $c_{0} = \cos a_{0}$,\quad
$c_{k} = -\dfrac{1}{k}\sum_{j=1}^{k} (j a_{j})\,s_{k-j}$ & $v \ge 0$ &
$\dfrac{N(N+1)}{2}$ \\[6pt]
Integer power $a^{p}$ & Binary square-and-multiply ($p = 0$ returns $1$) & $p \in \mathbb{N}_0$ &
$\lfloor\log_{2}p\rfloor + \operatorname{popcount}(p) - 1$ ring products ($p \ge 1$) \\
\end{tabular}
\end{ruledtabular}
\end{table*}

In the sine and cosine rows of Table~\ref{tab:recur}, $s_{k}$ and $c_{k}$ denote the $k$-th coefficients of $\sin a$ and $\cos a$, respectively (elsewhere $c_{k}$ denotes the output of the listed operation). Because each recurrence references the lower-order coefficients of the other, $\sin a$ and $\cos a$ are evaluated together as a coupled pair. In the final column, the counts for the first six operations enumerate scalar multiplications inside the convolution sums assuming the derivative weights $j a_{j}$ are precomputed once, excluding leading-order elementary evaluations, additions, and the single per-order outer scalar division or scaling by $-1/a_{0}$, $1/(2c_{0})$, or $1/k$ (if outer per-order scalings are included, inversion and square-root extraction each add $N$ scalar products). For integer powers $a^{p}$ ($p \ge 1$), binary exponentiation initialized at the highest nonzero bit of $p$ requires $\lfloor\log_{2}p\rfloor + \operatorname{popcount}(p) - 1 \le 2\lfloor\log_{2}p\rfloor$ full ring multiplications, where $\operatorname{popcount}(p)$ is the number of ones in the binary representation of $p$.

For a regular series retained through degree $N = 6$ (seven coefficients), the convolution product counts in the first six rows of Table~\ref{tab:recur} are $28$, $21$, $49$, $15$, $21$, and $21$ (totaling $42$ across the coupled sine-cosine pair). Intermediate geometric quantities are retained to higher degree than the final $\varepsilon^{3}$ puncture in order to absorb valuation shifts: for example, because Synge's world function expands from second order as $\sigma = \varepsilon^{2}(\sigma_{2} + \sigma_{3}\varepsilon + \dots)$, evaluating $\sigma^{-1/2} = \varepsilon^{-1}(\sigma_{2} + \sigma_{3}\varepsilon + \dots)^{-1/2}$ through absolute order $\varepsilon^{3}$ requires the normalized series in parentheses through relative degree four, and hence $\sigma$ itself through absolute degree six.

\subsection{Derivations of the nonlinear recurrences}
Each nonlinear entry in Table~\ref{tab:recur} follows directly by matching coefficients of $\varepsilon^{k}$ in its defining identity. For inversion ($a c = 1$), the $k$-th coefficient satisfies $\sum_{j=0}^{k} a_{j}c_{k-j} = \delta_{k0}$, giving $c_{0} = 1/a_{0}$ and, upon isolating $j = 0$ for $k \ge 1$, the explicit linear update in Table~\ref{tab:recur}. For the square root ($c^{2} = a$), matching $\varepsilon^{k}$ ($k \ge 1$) separates the two boundary products $2c_{0}c_{k}$ from the strictly lower-order interior sum, $2c_{0}c_{k} + \sum_{j=1}^{k-1} c_{j}c_{k-j} = a_{k}$ (empty for $k = 1$), yielding $c_{k}$ upon division by $2c_{0} = 2\sqrt{a_{0}}$. For $s = \sin a$ and $c = \cos a$, differentiating formally with respect to $\varepsilon$ yields $s' = c\,a'$ and $c' = -s\,a'$; matching $\varepsilon^{k-1}$ ($k \ge 1$) equates $k s_{k}$ and $k c_{k}$ to the Cauchy convolutions of $c$ and $-s$ with $a'(\varepsilon) = \sum_{j=1}^{N} j a_{j}\varepsilon^{j-1}$, which divide cleanly by $k \ge 1$ over $\mathbb{R}$. Finally, integer powers $a^{p}$ ($p \in \mathbb{N}_0$) require no dedicated recurrence and are evaluated directly by binary square-and-multiply in $O(\log p)$ ring products for $p\ge1$.

\section{High-Multipole Asymptotics of the Residual Field and Radial Derivative}
\label{app:l-tail}

In Sec.~\ref{sec:fd}, we compared the multipole contributions $\varphi_{\ell}$ and $\varphi_{r,\ell}$ [Eq.~\eqref{eq:modedef}] against parameter-free high-$\ell$ falloff curves (Fig.~\ref{fig:mode-decay}). Here we summarize the analytical origin of those asymptotic laws.

On the circular geodesics of Sec.~\ref{sec:fd}, the puncture reduces to its geodesic part, $\tilde\Phi^S=\tilde\Phi^S_{\rm geo}$. By Eq.~\eqref{eq:modulated}, the residual field $\Phi^{\mathrm{res}} = \Phi^{\mathrm{ret}} - W\tilde\Phi^{S}$ removes the windowed fifth-order puncture from the retarded field. Because $\Phi^{\mathrm{ret}}$ and the exact Detweiler--Whiting singular field $\Phi^{S}$ share the same local non-smooth behavior at the worldline, while our spatial window satisfies $W - 1 = O\bigl((r - r_{p})^{8}\bigr)$ (Sec.~\ref{sec:singfield}), the leading high-$\ell$ decay of $\Phi^{\mathrm{res}}$ and $\partial_{r}\Phi^{\mathrm{res}}$ at $r \to r_{p}$ is controlled by the lowest-order uncancelled non-smooth terms in $\Phi^{S} - \tilde\Phi^{S}$ and $\partial_{r}\bigl(\Phi^{S} - \tilde\Phi^{S}\bigr)$, respectively.

Care is required in distinguishing the angular spectra of the field and its radial derivative. Because the fifth-order geodesic puncture $\tilde\Phi^{S}$ (P5) cancels $\Phi^{S}$ from $O(\varepsilon^{-1})$ through $O(\varepsilon^{3})$, the remaining difference $\Phi^{S} - \tilde\Phi^{S}$ in the full spacetime neighborhood begins at $O(\varepsilon^{4})$, including terms such as $\Delta r\,\varrho^{3}$ (where $\Delta r = r - r_{p}$ and $\varrho$ is the local spatial distance from the particle). On the equal-time, equal-radius sphere ($\Delta t = \Delta r = 0$), any term proportional to $\Delta r$ vanishes, so the leading non-smooth field remainder enters only at $O(\varepsilon^{5})$. For $\partial_{r}\Phi^{\mathrm{res}}$, however, differentiating $\Delta r\,\varrho^{3}$ with respect to $r$ \emph{before} taking $r \to r_{p}^{\pm}$ leaves the $O(\varepsilon^{3})$ non-smooth term $\varrho^{3}$. We therefore project the equal-radius limits of $\Phi^{S}-\tilde\Phi^{S}$ and $\partial_r(\Phi^{S}-\tilde\Phi^{S})$ onto spherical harmonics separately.

To evaluate both projections, let $\alpha$ denote the angular separation on the two-sphere relative to the particle's direction $\boldsymbol{\Omega}_p$, and define the chordal angular distance $d_{\rm ang} \equiv \sqrt{2(1 - \cos\alpha)}$. After azimuthal averaging around $\boldsymbol{\Omega}_p$, even powers $d_{\rm ang}^{2k} = 2^{k}(1 - \cos\alpha)^{k}$ reduce to polynomials of degree $k$ in $\cos\alpha$ whose Legendre projections vanish identically for all $\ell > k$. Non-smooth odd powers $d_{\rm ang}^{j}$ ($j = 1, 3, 5, \dots$), by contrast, generate infinite high-$\ell$ multipole tails of the form~\cite{dmw2003,how2012}
\begin{equation}
\begin{aligned}
\sum_{m=-\ell}^{\ell} Y_{\ell m}(\boldsymbol{\Omega}_p)\!\int d_{\rm ang}^{j}\,Y^{*}_{\ell m}(\boldsymbol{\Omega})\,\mathrm{d}\Omega
&\propto \frac{2\ell + 1}{\prod_{i=0}^{j+1}\bigl(2\ell - j + 2i\bigr)} \\
&= \frac{1}{f_{j+1}(\ell)} \sim \ell^{-(j+1)}\,,
\end{aligned}
\label{eq:ellk}
\end{equation}
where the middle factor $i = (j + 1)/2$ in the denominator equals $2\ell + 1$ and cancels the numerator, leaving the even-degree polynomial
\begin{equation}
f_{0}(\ell) \equiv 1\,, \qquad
f_{2k}(\ell) \equiv \prod_{a=1}^{k}\bigl[(2\ell + 1)^{2} - 4a^{2}\bigr]\,.
\label{eq:factors}
\end{equation}
(Throughout this paper, $f_{2k}(\ell)$ denotes the $\ell$-polynomial of Eq.~\eqref{eq:factors}, not to be confused with the Schwarzschild metric function $f(r) = 1 - 2M/r$.)

For the circular-orbit P5 calculations of Sec.~\ref{sec:fd}, all singular terms through $O(\varepsilon^{3})$ cancel between $\Phi^{\mathrm{ret}}$ and $\Phi^{P}$, and the leading surviving non-smooth angular terms enter at $j = 5$ in the equal-radius residual field and at $j = 3$ in its radial derivative~\cite{how2012}. Applying Eq.~\eqref{eq:ellk} with $j = 5$ and $j = 3$ yields
\begin{equation}
\begin{aligned}
\varphi_{\ell} &= \frac{\mathcal{C}_{\Phi}}{f_{6}(\ell)} + O(\lambda^{-8})\,, \\
\varphi_{r,\ell} &= \frac{\mathcal{C}_{r}}{f_{4}(\ell)} + O(\lambda^{-6})\,, \qquad
\lambda \equiv \ell + \tfrac{1}{2}\,,
\end{aligned}
\label{eq:residual}
\end{equation}
with $\ell$-independent coefficients $\mathcal{C}_{\Phi}$ and $\mathcal{C}_{r}$, where setting $k = 2$ and $k = 3$ in Eq.~\eqref{eq:factors} reproduces the explicit factors quoted in Sec.~\ref{sec:fd}:
\begin{align}
f_{4}(\ell) &= (2\ell - 3)(2\ell - 1)(2\ell + 3)(2\ell + 5)\,, \nonumber\\
f_{6}(\ell) &= (2\ell - 5)(2\ell - 3)(2\ell - 1) \nonumber\\
&\quad \times (2\ell + 3)(2\ell + 5)(2\ell + 7)\,. \nonumber
\end{align}
Note that the absence of odd-order corrections in Eq.~\eqref{eq:residual} holds when expanding in inverse powers of $\lambda = \ell + \tfrac{1}{2}$ (re-expanding $1/f_{4}(\ell)$ in bare powers of $\ell^{-1}$ introduces odd powers beginning at $\ell^{-5}$). From the single-mode scaling $\varphi_{r,\ell} = O(\ell^{-4})$, summing directly to a finite cutoff $\ell = L$ leaves an unsummed fixed-orbit gradient tail of order $\sum_{\ell > L}\ell^{-4} = O(L^{-3})$, matching Eq.~\eqref{eq:tail-L} of Sec.~\ref{sec:fd}; the resulting convergence exponent of the coupled inspiral phase with $L$ is measured directly via multi-$L$ evolutions in Appendix~\ref{app:l-convergence}.

\section{Startup Transients and Relaxation Cost of Zero Initial Data}
\label{app:startup}

\begin{figure}[tbp]
\centering
\includegraphics[width=\columnwidth]{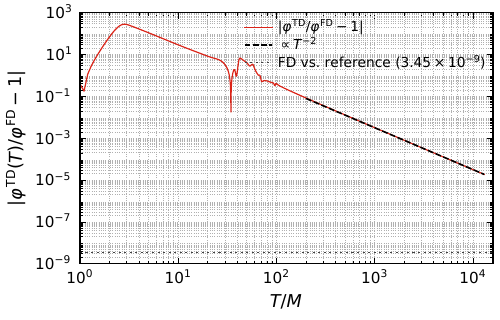}
\caption{Relative field error at the particle during the zero-initial-data SBP84 evolution on a circular geodesic at $r_p=10M$. Shown are the unsmoothed error relative to the stationary FD solution sampled every $0.1M$ (red curve), a reference $T^{-2}$ decay law normalized at $13000M$ (dashed line), and the $3.45\times10^{-9}$ relative discrepancy between our FD field and the published benchmark in Table~\ref{tab:fdvalues} (dotted line).}
\label{fig:startup}
\end{figure}

\begin{figure}[tbp]
\centering
\includegraphics[width=\columnwidth]{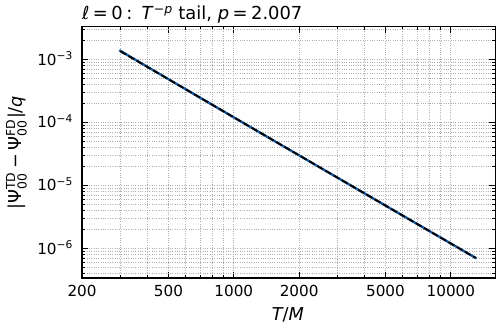}
\caption{Monopole residual $|\Psi_{00}^{\rm TD}-\Psi_{00}^{\rm FD}|/q$ at the particle during the zero-initial-data SBP84 evolution. The dashed curve shows a fit to $c+A(T/M)^{-p}$ with $p=2.007$, obtained by minimizing the sum of squared fractional residuals over all samples from $300M$ through $13000M$.}
\label{fig:tail}
\end{figure}

To quantify the startup transient, we compare two solutions of Eq.~\eqref{eq:sbp} along the same prescribed circular geodesic: one launched from the stationary FD data of Sec.~\ref{sec:precision}, and the other initialized with vanishing Cauchy data ($\Psi_{\ell m}=\Pi_{\ell m}=0$) under the full source from $T=0$. Such zero initial data excite both a broadband prompt pulse and a slowly decaying monopole tail whose decay timescale dictates the relaxation interval required before switching on orbital backreaction in zero-field calculations~\cite{diener2012,wittek2024}.

Using the tabulated geodesic S5 source at $r_p=10M$ with unweighted mode sums through $L=80$, $h=0.025M$, and RK4 step $\Delta T=0.0125M$, we evolve the zero-data solution to $13000M$ and evaluate $|X^{\rm TD}(T)/X^{\rm FD}-1|$ for $X=\varphi,\varphi_t,\varphi_r$ against the stationary SBP84 reference of Table~\ref{tab:fdvalues}.

\paragraph{Broadband prompt junk radiation.}
At early times, the relative field error spikes to a peak of $2.82\times10^{2}$ at $T=2.8M$ (Fig.~\ref{fig:startup}), after which the prompt pulse gives way to a much slower algebraic decay.

\paragraph{Monopole $T^{-2}$ power-law tail.}
Because the $\ell=0$ effective potential falls off as $2M/r^3$ at large radius, curvature backscattering of a continuously driven monopole generates a $T^{-2}$ power-law tail~\cite{price1972,karkowski2004}. Fitting the monopole residual over $300M\le T\le13000M$ yields a decay exponent of $p=2.007$ (Fig.~\ref{fig:tail}). By $13000M$, the total relative field error remains $1.89\times10^{-5}$ (an absolute field difference of $1.98\times10^{-8}$), dominated almost entirely by the monopole (whose relative error is $1.50\times10^{-5}$): the sum of absolute differences across all nonmonopole contributions is only $5.15\times10^{-15}$, and among the $11$ nonmonopole contributions with $|\varphi_{\ell m}^{\rm FD}|\ge10^{-6}$ (combining each positive-$m$ mode with its negative-$m$ partner), the largest relative difference is $3.57\times10^{-12}$. Here $\varphi_{\ell m}^{\rm FD}$ denotes the individual summand, including $c_m$, in the field sum of Eq.~\eqref{eq:modedef}.

For the radial gradient, the relative error first drops below the $4.61\times10^{-5}$ FD discrepancy of Table~\ref{tab:fdvalues} at $T=322.7M$ and remains below that threshold from $T=1209.9M$ onward. By contrast, at $13000M$ the time-derivative error is $8.15\times10^{-8}$, still above its $7.32\times10^{-8}$ FD discrepancy. Extrapolating the $T^{-2}$ decay from the measured field error at $13000M$ indicates that reaching a relative field error of $10^{-6}$ would require $T\simeq5.6\times10^{4}M$, while reaching the $3.45\times10^{-9}$ benchmark floor would require $T\simeq9.6\times10^{5}M$. Initializing directly from the co-discretized stationary FD solution eliminates this costly relaxation interval altogether.

\section{Frequency-Domain Self-Force on Eccentric Geodesic Orbits}
\label{app:ecc-fd}

To construct the force table required by the osculating-geodesic (OSC)
evolution of Sec.~\ref{sec:frame-axis}, we solve the frequency-domain
(FD) self-force problem on fixed eccentric geodesics. In the circular problem of Sec.~\ref{sec:fd}, each $(\ell,m)$ mode is
monochromatic, and we solve directly for the residual field driven by
the smooth geodesic S5 source. Along an inspiraling trajectory, however,
the instantaneous tangent geodesic is generally eccentric
(Fig.~\ref{fig:ecc}), so each mode carries a discrete two-frequency
spectrum.
Rather than solving an effective-source equation, we reconstruct the
point-particle retarded field via extended homogeneous solutions
(EHS)~\cite{barackorisago2008} and subtract the spherical-harmonic
modes of the geodesic P5 puncture. We cross-check the resulting
self-force against an independent frequency-domain calculation based on
extended effective sources~\cite{leather2023}. In the circular limit
$e\to0$, only the $n=0$ radial harmonic survives, and this EHS construction recovers the same
continuum field and gradient at the particle as the circular
residual-field solver of Sec.~\ref{sec:fd}, despite the different radial discretizations employed by the two solvers.

To formulate this mode-by-mode subtraction, for $X\in\{\mathrm{ret},P\}$ we distinguish the radial coefficient
$\Phi^X_{\ell m}(t,r)=\Psi^X_{\ell m}(t,r)/r$ from the full angular mode
$\mathcal Y^X_{\ell m}(x)=\Phi^X_{\ell m}(t,r)Y_{\ell m}(\theta,\phi)$,
so that under the convention of Eq.~\eqref{eq:sh-decomp},
$\Phi^X_\ell(x)=\sum_m\mathcal Y^X_{\ell m}(x)$ and
$\Phi^X(x)=\sum_\ell\Phi^X_\ell(x)$.
Evaluating the projector on the worldline and taking the one-sided radial limits $r\to r_p(t)^\pm$ at fixed $t$ and
$(\theta,\phi)=(\pi/2,\phi_p(t))$, we define the one-sided projected mode contributions
\begin{equation}
\begin{aligned}
F^{\alpha,X,\pm}_{\ell m}
&\equiv q\,\mathsf{P}^{\alpha\beta}
\lim_{x\to x_{p}^{\pm}}
\nabla_{\beta}\mathcal Y^X_{\ell m}(x),
\end{aligned}
\label{eq:F-def}
\end{equation}
together with the multipole sums
\begin{equation}
\begin{aligned}
F^{\alpha,X,\pm}_{\ell}
&\equiv\sum_{m=-\ell}^{\ell}F^{\alpha,X,\pm}_{\ell m}.
\end{aligned}
\label{eq:F-sum}
\end{equation}
Using Eq.~\eqref{eq:F-sum}, we define the corresponding two-sided averages
\begin{equation}
\begin{aligned}
\bar F^{\alpha,X}_{\ell}
&\equiv\frac12\left(
F^{\alpha,X,+}_{\ell}
+F^{\alpha,X,-}_{\ell}\right)
\end{aligned}
\label{eq:F-bar}
\end{equation}
For the P5 puncture, the regularity analysis of
Sec.~\ref{sec:singfield} gives $\Phi^{\res}\in C^3$, so
$\nabla_{\alpha}\Phi^{\res}$ is $C^2$ and its one-sided limits at
$x_{p}$ coincide. Because the puncture extension is also smooth everywhere else on the sphere,
each regularized multipole shares a common radial limit from the two sides,
so that
\begin{equation}
\begin{aligned}
F^{\alpha,\mathrm{ret},+}_{\ell}
-
F^{\alpha,P,+}_{\ell}
&=
F^{\alpha,\mathrm{ret},-}_{\ell}
-
F^{\alpha,P,-}_{\ell}\\
&=
\bar F^{\alpha,\mathrm{ret}}_{\ell}
-
\bar F^{\alpha,P}_{\ell}.
\end{aligned}
\label{eq:res-mode}
\end{equation}
Combining Eqs.~\eqref{eq:force-invariance} and \eqref{eq:modulated} with
the mode decomposition above and Eq.~\eqref{eq:res-mode} then yields
\begin{equation}
\begin{aligned}
F^{\alpha}
&=q\,\mathsf{P}^{\alpha\beta}
\nabla_{\beta}\Phi^{\res}\big|_{x_p}\\
&=q\,\mathsf{P}^{\alpha\beta}
\nabla_{\beta}\bigl(\Phi^{\mathrm{ret}}-\Phi^{P}\bigr)\big|_{x_p}\\
&=\lim_{L\to\infty}\sum_{\ell=0}^{L}
q\,\mathsf{P}^{\alpha\beta}
\nabla_{\beta}
\bigl(\Phi^{\mathrm{ret}}_{\ell}-\Phi^{P}_{\ell}\bigr)\big|_{x_p}\\
&=\lim_{L\to\infty}\sum_{\ell=0}^{L}
\left(\bar F^{\alpha,\mathrm{ret}}_{\ell}
-\bar F^{\alpha,P}_{\ell}\right).
\end{aligned}
\label{eq:modesumP}
\end{equation}

Equation~\eqref{eq:modesumP} separates the retarded EHS contribution (Appendices~\ref{app:ecc-orbit}--\ref{app:ecc-solve}) from the P5 puncture contribution
(Appendix~\ref{app:ecc-subtract}). In practice, we perform this mode-by-mode subtraction directly on the field and its
coordinate derivatives prior to projection, thereby retaining both
the tangential contraction $u^\alpha\varphi_\alpha$ required for rest-mass
evolution and the orthogonal components that drive the four-acceleration.

\subsection{Bi-periodic orbit spectrum and radial mode equation}
\label{app:ecc-orbit}

We parameterize a bound equatorial Schwarzschild geodesic in Darwin form through its areal
radius $r(\chi)$ as a function of the relativistic anomaly $\chi$,
with dimensionless semi-latus rectum $p$ and
eccentricity $e$,
\begin{equation}
\frac{r(\chi)}{M} = \frac{p}{1 + e\cos\chi}\,,
\qquad p > 6 + 2e\,, \quad 0 \le e < 1\,,
\label{eq:darwin}
\end{equation}
where $\chi \in [0, 2\pi)$ places periapsis at
$\chi = 0$, $t = 0$, and $\phi_{p} = 0$. In the circular limit
$e\to0$, $r(\chi)$ becomes constant and $p$ reduces to $r_{p}/M$.
Keeping $M$ explicit, the specific energy $E$ and specific angular momentum
$\mathcal L$ are
\begin{equation}
\begin{aligned}
E &= \sqrt{\frac{(p - 2)^{2} - 4e^{2}}{p\,(p - 3 - e^{2})}}\,, \\
\mathcal{L} &= \frac{Mp}{\sqrt{p - 3 - e^{2}}}\,,
\end{aligned}
\label{eq:EL}
\end{equation}
where $\mathcal L$ is distinct from the multipole cutoff $L$.
Combining the normalization $u^\alpha u_\alpha=-1$ with Eq.~\eqref{eq:darwin}
and selecting the branch with monotonically increasing $\chi$ gives
\[
\begin{aligned}
u^\chi\equiv\frac{\mathrm{d}\chi}{\mathrm{d}\tau}
&=\frac{(1+e\cos\chi)^2}{Mp^{3/2}}
  \sqrt{\frac{p-6-2e\cos\chi}{p-3-e^2}}\,,\\
u^r&=e\sin\chi\sqrt{\frac{p-6-2e\cos\chi}{p(p-3-e^2)}}\,.
\end{aligned}
\]
Both expressions remain regular at the radial turning points, and at $e=0$
we define the radial phase by continuity from $e>0$. Writing
$f_p=1-2M/r_p$, the coordinate-time and azimuthal evolution rates follow from
\begin{equation}
u^{t}=\frac{E}{f_p}\,,\qquad
\frac{\mathrm{d}t}{\mathrm{d}\chi}=\frac{u^{t}}{u^{\chi}}\,,\qquad
\frac{\mathrm{d}\phi_{p}}{\mathrm{d}\chi}=\frac{\mathcal{L}}{r_{p}^{2}}
\,\frac{1}{u^{\chi}}\,,
\label{eq:chi-rates}
\end{equation}
where $r_{p}=r(\chi)$ and $f(r)\equiv1-2M/r$. Integrating over one radial cycle yields the radial period together with the fundamental radial and azimuthal frequencies,
\begin{equation}
\begin{aligned}
T_{r}&=\int_{0}^{2\pi}\frac{\mathrm{d}t}{\mathrm{d}\chi}\,\mathrm{d}\chi\,,\qquad
\Omega_{r}=\frac{2\pi}{T_{r}}\,,\\
\Omega_{\phi}&=\frac{1}{T_{r}}\int_{0}^{2\pi}
\frac{\mathrm{d}\phi_{p}}{\mathrm{d}\chi}\,\mathrm{d}\chi\,.
\end{aligned}
\label{eq:freqs}
\end{equation}
Because the orbit is bi-periodic, each $(\ell,m)$ mode of the retarded
field carries the discrete frequency spectrum
\begin{equation}
\omega_{mn}=m\Omega_{\phi}+n\Omega_{r}\,,\qquad n\in\mathbb{Z}\,.
\label{eq:two-freq}
\end{equation}

Projecting the point-particle source of Eq.~\eqref{eq:kg} onto
$Y_{\ell m}$ and multiplying by $(r-2M)=r f(r)$ so that the
second derivative with respect to $r_*$ carries unit coefficient yields the point-particle mode source
\begin{equation}
Q_{\ell m}(t,r) = -\frac{4\pi q\, f(r)}{r\,u^{t}(t)}
\,\delta\bigl(r - r_{p}(t)\bigr)\,Y^{*}_{\ell m}\bigl(\pi/2,\phi_{p}(t)\bigr)\,.
\label{eq:qpt}
\end{equation}
Here $Q_{\ell m}$ is distinct from
the smooth residual effective-source mode $q_{\ell m}$ of Eq.~\eqref{eq:mode-td}.
Since $Y^{*}_{\ell m}(\pi/2,\phi_p)\propto\mathrm{e}^{-\mathrm{i}m\phi_p}$
and $\omega_{mn}T_r=m\Omega_{\phi}T_r+2\pi n$, the modulated combination
$Q_{\ell m}\mathrm{e}^{\mathrm{i}\omega_{mn}t}
\propto \mathrm{e}^{\mathrm{i}n\Omega_r t}
\mathrm{e}^{-\mathrm{i}m[\phi_p(t)-\Omega_{\phi}t]}$ is $T_r$-periodic.
Defining the radial Fourier coefficients
\begin{equation}
\begin{aligned}
\widehat\Psi_{\ell mn}(r) &= \frac{1}{T_{r}}\int_{0}^{T_{r}}
\Psi^{\mathrm{ret}}_{\ell m}(t, r)\,\mathrm{e}^{\mathrm{i}\omega_{mn}t}
\,\mathrm{d}t\,, \\
\widehat Q_{\ell mn}(r) &= \frac{1}{T_{r}}\int_{0}^{T_{r}}
Q_{\ell m}(t, r)\,\mathrm{e}^{\mathrm{i}\omega_{mn}t}\,\mathrm{d}t\,,
\end{aligned}
\label{eq:ecc-fourier}
\end{equation}
so that $\Psi^{\mathrm{ret}}_{\ell m}=\sum_{n}\widehat\Psi_{\ell mn}
\mathrm{e}^{-\mathrm{i}\omega_{mn}t}$, reduces the wave equation for each harmonic to the
radial ODE
\begin{equation}
\partial_{r_{*}}^{2}\widehat\Psi_{\ell mn}
+ \bigl[\omega_{mn}^{2} - V_{\ell}(r)\bigr]\widehat\Psi_{\ell mn}
= \widehat Q_{\ell mn}(r)\,.
\label{eq:ecc-ode}
\end{equation}
For $e>0$, this radial Fourier source is supported on the libration interval
$[r_{\min},r_{\max}]$; denoting by $t_i$
the two crossing times of an interior radius within one radial period and integrating over the
delta function gives
\[
\widehat Q_{\ell mn}(r)=-\frac{4\pi q f(r)}{r T_r}
\sum_i\frac{Y^*_{\ell m}(\pi/2,\phi_p(t_i))\,
\mathrm{e}^{\mathrm{i}\omega_{mn}t_i}}
{u^t(t_i)\,|\dot r_p(t_i)|}\,.
\]
Because $r_p(t)-r_{\rm turn}$ varies quadratically with $t-t_{\rm turn}$ near
either turning point, $\widehat Q_{\ell mn}$ generically exhibits an
integrable $|r-r_{\rm turn}|^{-1/2}$ singularity at the endpoints of the radial domain.
In the time domain, meanwhile, the retarded field modes remain continuous across the worldline,
whereas their radial derivatives (as well as their partial time derivatives
at crossings with $\dot r_p\ne0$) undergo finite jumps. Direct Fourier reconstruction
therefore suffers from the Gibbs phenomenon: the sum converges slowly for the field and fails to capture
the two one-sided derivative limits at the particle.

\subsection{Extended homogeneous solutions and worldline limits}
\label{app:ecc-solve}

To overcome the Gibbs phenomenon and restore exponentially convergent Fourier
sums, we employ the EHS method introduced above. Let $y^{+}_{\ell mn}(r)$
and $y^{-}_{\ell mn}(r)$ denote solutions of the homogeneous equation
associated with Eq.~\eqref{eq:ecc-ode} that satisfy outgoing boundary conditions at infinity and
ingoing boundary conditions at the horizon, respectively, with Wronskian
\begin{equation}
\mathcal{W}_{\ell mn} \equiv y^{-}_{\ell mn}\,
\frac{\mathrm{d}y^{+}_{\ell mn}}{\mathrm{d}r_{*}}
- \frac{\mathrm{d}y^{-}_{\ell mn}}{\mathrm{d}r_{*}}\,
y^{+}_{\ell mn}=\mathrm{const}\,.
\label{eq:wronsk}
\end{equation}
Outside the radial libration region, the inhomogeneous solution reduces to
$C^{+}_{\ell mn}y^{+}_{\ell mn}$ for $r\ge r_{\max}$ and
$C^{-}_{\ell mn}y^{-}_{\ell mn}$ for $r\le r_{\min}$, with normalization coefficients
\begin{equation}
C^{\pm}_{\ell mn} = \frac{1}{\mathcal{W}_{\ell mn}}
\int_{r_{\min}}^{r_{\max}}
\frac{y^{\mp}_{\ell mn}(r)}{f(r)}\,
\widehat Q_{\ell mn}(r)\,\mathrm{d}r\,,
\label{eq:proj}
\end{equation}
where $\mathrm{d}r_{*}=\mathrm{d}r/f(r)$.
Substituting Eqs.~\eqref{eq:qpt} and \eqref{eq:ecc-fourier} into Eq.~\eqref{eq:proj}
and integrating over radius first eliminates the turning-point
singularities from the numerical quadrature. Introducing the orbital phase combination
$\Theta_{mn}(t)=n\Omega_rt-m[\phi_p(t)-\Omega_\phi t]$, we obtain
\[
\begin{aligned}
C^\pm_{\ell mn}
&=-\frac{4\pi q\,Y_{\ell m}^{*}(\pi/2,0)}
           {T_r\mathcal W_{\ell mn}}\\[-2pt]
&\quad\times\int_0^{T_r}
\frac{y^\mp_{\ell mn}(r_p(t))}{r_p(t)u^t(t)}
\,\mathrm{e}^{\mathrm{i}\Theta_{mn}(t)}\,\mathrm{d}t\,.
\end{aligned}
\]
Exploiting reflection symmetry by pairing $t$ with $T_r-t$ replaces the exponential phase factor with
$\cos\Theta_{mn}$ inside this integral, while the homogeneous basis functions
and Wronskian retain their complex phases.
Analytically extending these outer and inner homogeneous modes across the entire exterior domain via
\begin{equation}
\widetilde y^{\pm}_{\ell mn}(r) \equiv C^{\pm}_{\ell mn}\,
y^{\pm}_{\ell mn}(r)\qquad (r > 2M)\,,
\label{eq:ext-hom}
\end{equation}
and transforming back to the time domain defines the extended homogeneous
fields
\begin{equation}
\widetilde\Psi^{\pm}_{\ell m}(t, r) = \sum_{n}
\widetilde y^{\pm}_{\ell mn}(r)\,\mathrm{e}^{-\mathrm{i}\omega_{mn}t}\,,
\qquad r>2M\,.
\label{eq:matched}
\end{equation}
The physical retarded mode coincides with these smooth extensions all the way to the two sides of
the worldline,
\begin{equation}
\Psi^{\mathrm{ret}}_{\ell m}(t, r) =
\begin{cases}
\widetilde\Psi^{+}_{\ell m}(t, r)\,, & r \ge r_{p}(t)\,, \\[2pt]
\widetilde\Psi^{-}_{\ell m}(t, r)\,, & r \le r_{p}(t)\,,
\end{cases}
\label{eq:coincide}
\end{equation}
as established in Ref.~\cite{barackorisago2008}. Because the large-$|n|$ asymptotic
analysis in Ref.~\cite{barackorisago2008} guarantees exponential convergence of both the EHS
series and its first derivatives up to the worldline, we
differentiate each extension term by term before evaluating the corresponding
one-sided radial limit.

Restricting the two analytic extensions and their derivatives to the worldline then yields
the one-sided mode sums required in Eq.~\eqref{eq:modesumP}:
\begin{equation}
\begin{aligned}
\Psi^{\mathrm{ret},\pm}_{\ell m}\big|_{r_{p}}
&=\sum_{n}\widetilde y^{\pm}_{\ell mn}(r_{p})\,
\mathrm{e}^{-\mathrm{i}\omega_{mn}t},\\
\partial_{r_{*}}\Psi^{\mathrm{ret},\pm}_{\ell m}\big|_{r_{p}}
&=\sum_{n}\partial_{r_{*}}\widetilde y^{\pm}_{\ell mn}(r_{p})\,
\mathrm{e}^{-\mathrm{i}\omega_{mn}t},\\
\partial_{t}\Psi^{\mathrm{ret},\pm}_{\ell m}\big|_{r_{p}}
&=-\mathrm{i}\sum_{n}\omega_{mn}
\widetilde y^{\pm}_{\ell mn}(r_{p})\,
\mathrm{e}^{-\mathrm{i}\omega_{mn}t}.
\end{aligned}
\label{eq:sums35}
\end{equation}
In our numerical implementation, we integrate the radiative modes with an adaptive
radial ODE solver at a relative tolerance of $5\times10^{-15}$, including the sampled orbital radii
$r_*(r_p(t_i))$ directly among the output nodes. For static or nearly static modes satisfying $|M\omega_{mn}|<10^{-14}$, we instead
employ the analytical static solutions proportional to $rP_\ell(r/M-1)$ and
$rQ_\ell(r/M-1)$, where $P_\ell$ and $Q_\ell$ denote the Legendre functions of the first and second kind.

\subsection{Puncture subtraction and gradient extraction}
\label{app:ecc-subtract}

To evaluate the puncture contribution in Eq.~\eqref{eq:modesumP}, we construct the geodesic fifth-order
puncture P5 of Sec.~\ref{sec:singfield} at the instantaneous
eccentric-geodesic position and full four-velocity $u^{\alpha}(t)$, and
subtract its spherical-harmonic modes along the orbit.

Specifically, we project the puncture and its radial derivative onto spherical harmonics on the instantaneous shell
$r=r_p(t)$ in a frame corotating with the particle. Across this shell, each puncture
mode is continuous, whereas the two one-sided limits of its radial derivative
carry equal and opposite jump terms that cancel in the two-sided average, allowing the angular projection of the radial derivative
on $r=r_p(t)$ to be evaluated directly in the symmetric sense. For the angular derivatives of the full modes, equatorial symmetry enforces
$\partial_\theta\mathcal Y^P_{\ell m}=0$ on the equator, while azimuthal differentiation gives
$\partial_\phi\mathcal Y^P_{\ell m}=\mathrm{i}m\mathcal Y^P_{\ell m}$.
To obtain the partial time derivative of the radial coefficient at fixed
$r$, we differentiate the worldline trace
$\mathcal P_{z}(t)\equiv\Phi^{P}_{\ell m}\bigl(t,r_{p}(t)\bigr)=
\mathrm{e}^{-\mathrm{i}m\phi_{p}(t)}\mathcal P_{\rm cor}(t)$, where
$\mathcal P_{\rm cor}(t)$ denotes the $T_{r}$-periodic corotating profile.
Writing overdots for $\mathrm{d}/\mathrm{d}t$ (with $t=T$ at the particle), we apply the chain rule on each side of $r=r_{p}(t)$ to obtain
\begin{equation}
\begin{aligned}
\bigl(\partial_{t}\Phi^{P}_{\ell m}\bigr)^{\pm}\big|_{r_{p}}
&= \frac{\mathrm{d}\mathcal P_{z}}{\mathrm{d}t}
- \dot r_{p}\,\bigl(\partial_{r}\Phi^{P}_{\ell m}\bigr)^{\pm}\big|_{r_{p}} \\
&= \mathrm{e}^{-\mathrm{i}m\phi_{p}}\frac{\mathrm{d}\mathcal P_{\rm cor}}{\mathrm{d}t}
- \mathrm{i}m\dot\phi_{p}\,\mathcal P_{z}\\
&\quad - \dot r_{p}\,\bigl(\partial_{r}\Phi^{P}_{\ell m}\bigr)^{\pm}\big|_{r_{p}}\,,
\end{aligned}
\label{eq:pdot}
\end{equation}
with $\dot\phi_{p}=u^{\phi}/u^{t}$ and $\dot r_{p}=u^{r}/u^{t}$. We differentiate the periodic profile $\mathcal P_{\rm cor}(t)$ spectrally via Fourier
methods; whereas $\mathcal P_{\rm cor}$ is constant on a circular orbit, leaving
$-\mathrm{i}m\Omega_{\phi}\mathcal P_{z}$,
on an eccentric orbit $\mathrm{d}\mathcal P_{\rm cor}/\mathrm{d}t$
captures the variation of the orbital radius and four-velocity over the radial cycle.
Averaging Eq.~\eqref{eq:pdot} across the two radial sides then supplies the symmetric puncture time derivative.

On the retarded side, we convert the tortoise-coordinate derivatives
of $\Psi_{\ell m}^{\mathrm{ret}}$ in Eq.~\eqref{eq:sums35} to areal-radius derivatives of the radial coefficient using
\[
\partial_r\Phi_{\ell m}^{\mathrm{ret}}(t,r)
=\frac{\partial_{r_*}\Psi_{\ell m}^{\mathrm{ret}}}{rf}
-\frac{\Psi_{\ell m}^{\mathrm{ret}}}{r^2}\,.
\]
Introducing $D_A=(1,\partial_t,\partial_r,\partial_\phi)$ and
$g_A=(\varphi,\varphi_t,\varphi_r,\varphi_\phi)$ (the last three entries form $\mathbf g$),
and using an overbar to denote the two-sided symmetric radial limit of a full mode,
we obtain the four charge-normalized quantities of Eq.~\eqref{eq:norm} as
\[
g_A=\frac{1}{q}\sum_{\ell=0}^{\infty}\sum_{m=-\ell}^{\ell}
\left(\overline{D_A\mathcal Y_{\ell m}^{\rm ret}}
      -\overline{D_A\mathcal Y_{\ell m}^{P}}\right)_{x_p}.
\]
Because both EHS branches of the retarded mode obey physical retarded boundary conditions,
we also independently cross-check this puncture subtraction on holdout orbits by applying the analytical scalar mode-sum
regularization parameters of Ref.~\cite{barackori2002scalar} directly to the
retarded modes.

To form the weighted multipole sum, we fit the regularized $\ell$-mode contributions
over $\lfloor5L/8\rfloor\le\ell\le L$ to a linear combination of
$(\ell+1/2)^{-j}$, taking $j=6,8,10$ for the field and $j=4,6,8$ for
each coordinate derivative, and add the resulting fitted tail from $\ell=L+1$ to infinity
to the direct sum through $L$.

\subsection{Table representation, circular limit, and coupling to orbital motion}
\label{app:ecc-table}

We tabulate $\{\varphi,\varphi_{t},\varphi_{r},\varphi_{\phi}\}$ over
$(p,e)\in[6.80,9.52]\times[0,0.0045]$ as a Chebyshev$\otimes$Fourier
expansion using $17$ Chebyshev nodes in $p$, $5$ in $e$, and Fourier harmonics
through $K_{\chi}=4$ in $\chi$.
At each parameter node, the underlying FD solve employs weighted multipole sums through $L=80$ with radial harmonics $|n|\le18$.
On eccentric orbits, we evaluate the table inputs at $N_t=64$ uniformly spaced coordinate-time
samples per radial period and resample the four
quantities onto $128$ uniformly spaced nodes in $\chi$ before truncating
their Fourier series at $K_\chi=4$; on circular orbits, by contrast, all four
quantities remain constant along the orbit.

To validate this representation off its construction grid, we test
the combined accuracy of the FD cutoffs, $(p,e)$ interpolation,
and finite Fourier truncation in $\chi$ across $12$ holdout orbits in Appendix~\ref{app:error-budget}, while
Sec.~\ref{sec:phase-transfer} quantifies the resulting shifts in accumulated orbital
phase under separate refinements of the parameter grid and FD
cutoffs.

During the OSC evolution of Sec.~\ref{sec:frame-axis}, the trajectory launches from the circular
$e=0$ boundary and remains strictly inside the tabulated domain: its
eccentricity peaks at
$e_{\max}=3.899\times10^{-3}$, and at $T=15000M$ the osculating geodesic
has semi-latus rectum $p=6.832492$ (above the lower table boundary
$p=6.80$) with instantaneous areal radius $r_p=6.836274M$.

At each OSC integration stage, we evaluate the four tabulated quantities at
$(p,e,\chi)$, where $\chi=\chi_{\rm OSC}-w$ denotes the relativistic anomaly measured from
the instantaneous periapsis (with $\chi_{\rm OSC}$ the evolving
angular parameter and $w$ its periapsis value on the tangent geodesic), as in
Eq.~\eqref{eq:darwin}. From these interpolated values, we compute the four-acceleration via Eq.~\eqref{eq:acc-normalized}
and evolve the normalized dynamical rest mass via
$\mathrm{d}m_p/\mathrm{d}\tau=-\eta M\,u^\alpha\varphi_\alpha$.

\section{First Post-Adiabatic Phase Accuracy of S5A-lin}
\label{app:pa-accuracy}

To establish the 1PA phase accuracy of S5A-lin, we compare two continuum self-consistent evolutions on a fixed Schwarzschild background ($M=1$). The reference solution (subscript $*$) uses the full moving S5A source~\eqref{eq:seff-def}, retaining all acceleration derivatives and nonlinear products, whereas the second uses the linearized source S5A-lin~\eqref{eq:Bt}. We first bound the field residual along a common worldline, and then combine axial symmetry with radial stability to control the accumulated phase difference over any $\eta$-independent slow-time interval $0\le s=\eta T\le s_*$.

\subsection{Quasicircular branch and local source error}
\label{app:pa-local}

To bound the local source truncation residual, we consider the smooth physical branch of inspirals over a compact radial interval of stable circular orbits away from the transition to plunge. Excluding growing higher-derivative modes, this quasicircular branch satisfies $e=O(\eta)$, $\dot r_p=O(\eta)$, and $u-u_c(r_p)=O(\eta)$, while the Schwarzschild acceleration components admit the expansion
\begin{equation}
 a^\alpha(T)=\eta a_1^\alpha(s)+\eta^2 a_2^\alpha(T,s)+O(\eta^3).
 \label{eq:pa-acc}
\end{equation}
At fixed slow time $s$, the Schwarzschild components of the leading circular self-force are stationary, so $a_1^\alpha$ depends on $s$ alone, while orbital oscillations for $e=O(\eta)$ first enter at $a_2^\alpha$. Differentiating the two-timescale expansion~\eqref{eq:pa-acc} term by term through fifth order in proper time keeps the derivatives of $a_1^\alpha$ and $a_2^\alpha$ bounded and those of the remainder at $O(\eta^3)$. Because $\mathrm ds/\mathrm d\tau=\eta u^t$, each proper-time derivative acting on the leading term introduces at least one extra factor of $\eta$, yielding $\mathrm d^k a^\alpha/\mathrm d\tau^k=O(\eta^2)$ for $1\le k\le5$.

To extend this scaling to the covariant derivatives $A_j = D_\tau^j a$, we expand the worldline connection matrix as $\Gamma^\alpha{}_{\mu\beta}u^\mu=\mathsf K^\alpha{}_\beta+O(\eta)$. In the same expansion, the first four ordinary proper-time derivatives of $\Gamma^\alpha{}_{\mu\beta}u^\mu$ scale as $O(\eta)$. Within $D_\tau^j a$ ($1\le j\le5$), every derivative of the connection matrix multiplies either $a^\alpha$ or one of its derivatives and therefore enters at $O(\eta^2)$. Terms involving a noncircular connection correction or an ordinary derivative of $a^\alpha$ likewise enter at $O(\eta^2)$. Combining $P-P_c=O(\eta)$ and $\mathbf w=O(\eta)$ with $\mathsf K P_c=P_c\mathsf H$ [Eq.~\eqref{eq:Btransform}] gives
\begin{equation}
 \begin{aligned}
 A_j&=\mathsf K^j a+O(\eta^2)\\
    &=P\mathsf H^j\mathbf w+O(\eta^2),\qquad 1\le j\le5 ,
 \end{aligned}
 \label{eq:pa-jets}
\end{equation}
while $A_0 = P\mathbf w$ holds identically for $j=0$. Because products of two or more acceleration variables are likewise at least $O(\eta^2)$, Eqs.~\eqref{eq:A0} and~\eqref{eq:Bt} evaluated on the same worldline history give
\begin{equation}
 \frac{\Delta_{\rm omit}}{q}
 =\frac{\mathcal S_{\rm full}-\mathcal S_{\rm lin}}{q}
 =O(\eta^2).
 \label{eq:pa-source}
\end{equation}
For the propagation estimate below, Eq.~\eqref{eq:pa-source} must hold uniformly along the inspiral in a spatial norm $\mathcal X$ that controls the regularized profiles, Taylor remainders, mode sum, and worldline limit.

Table~\ref{tab:source-scaling} tests this local scaling on prescribed geodesics with $e=0.45\eta$. At $p=7$ and $8.5$, the fitted exponents for $\Delta_{\rm der}/q$ are $2.0002$ and $2.0003$, respectively, while $\Delta_{\rm omit}/q$ gives $2.0005$ in both cases. At $\eta=0.01$, this test eccentricity of $0.0045$ bounds the inspiral eccentricity in Fig.~\ref{fig:ecc}, whose envelope peaks at about $0.0039$.

To analyze window dependence, consider two smooth windows $W_A$ and $W_B$ satisfying the conditions of Sec.~\ref{sec:effective-source-ch}, with widths held fixed as $\eta$ varies. Define $\Delta W=W_B-W_A$, $\Delta_W X=X(W_B)-X(W_A)$, and $D(W)=\Delta_{\rm omit}(W)/q$. Because Eq.~\eqref{eq:A0} already incorporates derivatives of the moving window, Eq.~\eqref{eq:pa-source} holds for each window along the same worldline. Subtracting Eq.~\eqref{eq:seff-def} for the two windows cancels the point-particle delta distribution and yields
\[
\begin{aligned}
 &\frac{\Delta_W\mathcal S_{\rm lin}}{q}
   +\Box\!\left(\frac{(\Delta W)\tilde\Phi^S}{q}\right)\\
 &\quad = D(W_A)-D(W_B)=O(\eta^2).
\end{aligned}
\]
Here $\Box$ acts on the full product, including the time dependence of the window center $r_p(T)$, and the second term compensates for the shift in the residual field defined by Eq.~\eqref{eq:modulated}. For a common physical solution, both residual fields yield the same worldline gradient because $\nabla_\alpha[(\Delta W)\tilde\Phi^S]$ vanishes on the worldline [Eq.~\eqref{eq:grad-split}]. The $O(\eta^2)$ bound therefore governs the compensated source difference.

\subsection{Retarded response on a common history}
\label{app:pa-field}

We now pass to the continuum form of Eq.~\eqref{eq:closedtd}, denoting the wave generator by $\mathsf L$ and the worldline observation operator by $\mathsf O$. To work directly with charge-normalized quantities, we transfer the factor of $1/q$ from $\mathsf O$ (Sec.~\ref{sec:coupled}) onto the field and momentum by defining
\[
 \bar{\mathbf y}=\mathbf y/q,\qquad
 \bar{\mathsf O}=q\,\mathsf O,\qquad
 \mathbf g=\mathsf O\mathbf y=\bar{\mathsf O}\bar{\mathbf y}.
\]
We likewise divide $\mathbf b_{\rm full}$, $\mathbf b_G$, and both columns of $\mathsf B$ by $q$, and we omit the bars on these charge-normalized variables throughout the remainder of this appendix.

Along the prescribed reference history $\mathbf x_*(T)$ (including $m_{p*}$), we evolve an auxiliary S5A-lin field $\widehat{\mathbf y}$ subject to its own linear feedback and initialized with the same Cauchy data as the self-consistent S5A-lin solution. Writing $\delta_*$ for full-minus-auxiliary differences along $\mathbf x_*$, we define
\begin{equation}
 \begin{aligned}
 \mathbf z&=\mathbf y_*-\widehat{\mathbf y},\qquad
 \delta_*\mathbf g=\mathsf O\mathbf z,\\
 \mathbf r_*&=\mathbf b_{\rm full}-\mathbf b_G
              -\mathsf B\kappa\mathsf Q\mathbf g_* ,
 \end{aligned}
 \label{eq:pa-defect}
\end{equation}
where $\mathbf g_*=\mathsf O\mathbf y_*$ and $\mathbf r_*$ is the charge-normalized source residual~\eqref{eq:pa-source} weighted by the wave-equation factors of Sec.~\ref{sec:coupled}. Subtracting the auxiliary S5A-lin field equation from the reference equation yields
\begin{equation}
 \dot{\mathbf z}=\mathsf L\mathbf z+\mathbf r_*
                 +\mathsf B\kappa\mathsf Q\,\delta_*\mathbf g .
 \label{eq:pa-feedback}
\end{equation}

To bound $\delta_*\mathbf g(T)$ over $0\le T\le s_*/\eta$, we introduce the retarded worldline-response operator for a general forcing $\mathbf h$,
\begin{equation}
 (\mathcal R_*\mathbf h)(T)=
 \mathsf O(T)\int_0^T e^{(T-T')\mathsf L}\mathbf h(T')\,\mathrm dT' ,
 \label{eq:pa-ret}
\end{equation}
so that Eq.~\eqref{eq:pa-feedback} takes the integral form
\[
 \delta_*\mathbf g(T)=\mathsf O(T)e^{T\mathsf L}\mathbf z(0)
 +\mathcal R_*\bigl[\mathbf r_*+
             \mathsf B\kappa\mathsf Q\,\delta_*\mathbf g\bigr](T).
\]
Motivated by the late-time decay of scalar perturbations in Schwarzschild spacetime~\cite{price1972}, we assume a uniform bound in $\eta$ on the retarded response,
\begin{equation}
 \|\mathcal R_*\mathbf h\|_\infty
 \le C_R\sup_{0\le T'\le s_*/\eta}\|\mathbf h(T')\|_{\mathcal X},
 \label{eq:pa-bound}
\end{equation}
with a constant $C_R$ independent of $\eta$. This estimate bounds the response to the source residual in Eq.~\eqref{eq:pa-defect} along a prescribed trajectory over the radiation-reaction timescale.

\emph{Initial data and window dependence.}
To compare evolutions across different windows, we first transform the reference field and momentum into the window of the auxiliary solution, as in Sec.~\ref{sec:src-axis}, so that all terms in Eq.~\eqref{eq:pa-defect} share a single window. When the physical Cauchy data agree, $\mathbf z(0)=0$. By contrast, independent stationary FD solutions enforce the helical relation~\eqref{eq:seedphase} directly on each residual field, whereas the time derivative of the moving puncture also carries acceleration terms.

Consider two independent S5A-lin FD solutions with identical initial particle data. In the continuum limit, the circular-geodesic gradient $\mathbf g^G$ in Eq.~\eqref{eq:seedbasis} is window-independent [Eq.~\eqref{eq:grad-split}], whereas the acceleration response matrix $\mathsf U$ can retain window dependence. For bounded $\mathsf U$, expanding the inverse in Eq.~\eqref{eq:closure} yields
\[
 \Delta_W\mathbf g^{\rm FD}
 =\kappa\,(\Delta_W\mathsf U)\mathsf Q\mathbf g^G
   +O(\eta^2).
\]
The initial worldline gradients can therefore differ at $O(\eta)$ even though the compensated sources differ only at $O(\eta^2)$ (Appendix~\ref{app:pa-local}).

Any such initial mismatch excites a homogeneous response $\mathbf h_0(T)=\mathsf O(T)e^{T\mathsf L}\mathbf z(0)$. To accommodate a decaying initial transient, we assume
\begin{equation}
 \|\mathbf h_0(T)\|\le C\eta^2+\eta b_\eta(T),
 \label{eq:pa-seed}
\end{equation}
where $b_\eta\ge0$ has uniformly bounded amplitude and time integral,
\[
 \sup_{\eta}\left(\|b_\eta\|_\infty+
       \int_0^{s_*/\eta} b_\eta(T)\,\mathrm dT\right)<\infty .
\]
Setting $b_\eta=0$ covers a uniformly $O(\eta^2)$ initial mismatch. For circular orbits in a common window at $\eta=0.01$ (unweighted $L=100$), Sec.~\ref{sec:src-axis} finds relative differences in $\varphi_r$ between S5A-lin and nonlinear Picard solutions of $3.02\times10^{-8}$ at $10M$ and $5.54\times10^{-8}$ at $6M$. For independent FD initial data in different windows, Eq.~\eqref{eq:pa-seed} additionally constrains the time-integrated transient across the radiation-reaction timescale.

To close the linear feedback loop in Eq.~\eqref{eq:pa-feedback}, note that $m_p$ remains close to unity so $\kappa=\eta/m_p=O(\eta)$; in the $15000M$ $\mathrm{SC}_{\rm lin}$ run, $|m_p-1|<2.30\times10^{-5}$ across all $0.1M$ samples (Fig.~\ref{fig:mass} and Table~\ref{tab:mass}). Since $\mathsf B\mathsf Q$ is uniformly bounded into $\mathcal X$, combining Eqs.~\eqref{eq:pa-bound} and~\eqref{eq:pa-seed} yields
\begin{equation}
 \|\delta_*\mathbf g-\mathbf h_0\|_\infty
 \le C_0\eta^2+C_1\eta\|\delta_*\mathbf g\|_\infty .
 \label{eq:pa-gain}
\end{equation}
For sufficiently small $\eta$, combining Eq.~\eqref{eq:pa-seed} with the triangle inequality gives $\|\delta_*\mathbf g\|_\infty=O(\eta)$. Substituting this bound back into Eq.~\eqref{eq:pa-gain} yields $\delta_*\mathbf g(T)=\mathbf h_0(T)+O(\eta^2)$ uniformly, showing that field feedback contributes at most $O(\eta^2)$ even during the initial transient.

\begin{table}[tbp]
\caption{Homogeneous response to the initial FD window mismatch of Sec.~\ref{sec:src-axis}. The three middle columns list the $\eta$-scaled integrals $I_\alpha(500M)$, and the final column reports the maximum fraction accumulated between $400M$ and $500M$ across the three values of $\eta$.}
\label{tab:fd-transient}
\begin{ruledtabular}
\begin{tabular}{lcccc}
 & $\eta=0.01$ & $0.005$ & $0.0025$ & Last $100M$ \\
\hline
$10^6 I_t$ & $6.89468$ & $6.88842$ & $6.88333$ & $1.083\times10^{-5}$ \\
$10^6 I_r$ & $6.63745$ & $6.63952$ & $6.64424$ & $2.514\times10^{-7}$ \\
$10^4 I_\phi$ & $1.35521$ & $1.35460$ & $1.35430$ & $5.480\times10^{-8}$ \\
\end{tabular}
\end{ruledtabular}
\end{table}

\emph{Numerical test of the initial transient.}
To test the integral condition in Eq.~\eqref{eq:pa-seed}, we express the two charge-normalized S5A-lin initial states of Sec.~\ref{sec:src-axis} in the same window and let $\delta\mathbf y_W$ denote their difference. From the resulting homogeneous response $\mathbf h_W(T)=\mathsf O(T)e^{T\mathsf L}\delta\mathbf y_W$, we evaluate the scaled integrals
\[
 I_\alpha(T)=\frac{1}{\eta}\int_0^T |h_{W,\alpha}(T')|\,\mathrm dT',
 \qquad \alpha=t,r,\phi .
\]
Whenever $\mathbf h_W$ obeys Eq.~\eqref{eq:pa-seed}, each integral remains $O(1)$ as $\eta\to0$ at fixed slow time, since
\[
 I_\alpha(s_*/\eta)\le Cs_*+\int_0^{s_*/\eta} b_\eta(T)\,\mathrm dT=O(1).
\]

Table~\ref{tab:fd-transient} summarizes the behavior of $I_\alpha(500M)$ as $\eta$ decreases from $0.01$ to $0.0025$. Each component varies from its $\eta=0.01$ value by at most $0.165\%$, and the final $100M$ contributes less than $1.1\times10^{-5}$ of each integral.

To examine the late-time decay rate over $250M\le T\le500M$, we compute the root-mean-square amplitude of $h_{W,t}$ in successive $5M$ bins, obtaining a fitted $T^{-2.92}$ power law across all three values of $\eta$. The radial and azimuthal components show no comparably stable power law. Over the sampled interval, all three integrals support the scaling implied by Eq.~\eqref{eq:pa-seed}, while uniform integrability across the full radiation-reaction timescale remains an analytical assumption.

\subsection{Force coefficients and orbital feedback}
\label{app:pa-orbit}

When $b_\eta=0$, the uniform estimate $\delta_*\mathbf g=O(\eta^2)$ holds along $\mathbf x_*$. Substituting it into Eqs.~\eqref{eq:acc-normalized} and~\eqref{eq:particle} gives
\begin{equation}
 \begin{aligned}
 \delta_* a^\alpha
 &=\frac{\eta}{m_p}\mathsf P^{\alpha\beta}
                  \delta_*\varphi_\beta=O(\eta^3),\\
 \delta_*\dot m_p
 &=-\frac{\eta}{u^t}u^\beta\delta_*\varphi_\beta=O(\eta^3).
 \end{aligned}
 \label{eq:pa-particle}
\end{equation}
For general $b_\eta$, each right-hand side of Eq.~\eqref{eq:pa-particle} acquires an extra transient term bounded by $C\eta^2 b_\eta(T)$, whose time integral remains $O(\eta^2)$ over the full inspiral interval $0\le T\le s_*/\eta$.

To verify explicitly which acceleration orders are preserved, we expand $\mathbf g=\mathbf g_0+\eta\mathbf g_1+O(\eta^2)$ and $\mathsf P=\mathsf P_0+\eta\mathsf P_1+O(\eta^2)$ (restricted to equatorial indices $t,r,\phi$), together with $m_p=1+\eta m_1+O(\eta^2)$ from the exact mass integral of Sec.~\ref{sec:wave-mass}. Matching powers of $\eta$ in $a=\eta a_1+\eta^2a_2+O(\eta^3)$ yields
\begin{equation}
 \begin{aligned}
 a_1&=\mathsf P_0\mathbf g_0,\\
 a_2&=\mathsf P_0\mathbf g_1+\mathsf P_1\mathbf g_0
              -m_1\mathsf P_0\mathbf g_0.
 \end{aligned}
 \label{eq:pa-coeff}
\end{equation}
Here $\mathbf g_1$ captures both the retarded field response to orbital drift and the explicit $O(\eta)$ acceleration source, while $\mathsf P_1\mathbf g_0$ and $-m_1\mathsf P_0\mathbf g_0$ account for variations in the velocity projector and dynamical rest mass. When $b_\eta=0$, Eq.~\eqref{eq:pa-particle} implies that the full and linearized accelerations agree through $a_2$ along the reference history. A decaying initial transient can perturb the instantaneous acceleration at $O(\eta^2)$ without altering the secular acceleration at that order.

\subsection{Phase accuracy along independently evolving orbits}
\label{app:pa-phase}

\emph{Relative azimuth in the retarded field.}
To extend the common-history bound~\eqref{eq:pa-gain} to independently evolving full P5A and S5A-lin trajectories launched from identical particle data, we write $\Delta$ for full-minus-S5A-lin differences. We collect the non-azimuthal orbital state into $\mathbf X=(r_p,u^r,\mathcal L,m_p)$ with $\mathcal L=u_\phi=r_p^2u^\phi$, define $\|h\|_T=\sup_{0\le t\le T}|h(t)|$, and let $C$ denote a generic constant independent of $T$ and $\eta$ on $0\le T\le s_*/\eta$.

By axial symmetry, the source phase $\mathrm e^{-\mathrm i m\phi_p(T')}$ combines with the observation phase $\mathrm e^{\mathrm i m\phi_p(T)}$ into $\mathrm e^{\mathrm i m\Theta}$ for each mode. Because $\Omega$ depends smoothly on $\mathbf X$, the relative azimuth at propagation delay $\lambda=T-T'$ satisfies
\begin{equation}
\begin{aligned}
 \Theta(T,\lambda)&=\phi_p(T)-\phi_p(T-\lambda),\\
 |\Delta\Theta(T,\lambda)|
 &\le \lambda\|\Delta\Omega\|_T
 \le C\lambda\|\Delta\mathbf X\|_T .
\end{aligned}
\label{eq:pa-azimuth}
\end{equation}
The same phase factor enters $\varphi_t$, since $\partial_t$ acts on the field before evaluation on the worldline.

Because the auxiliary and self-consistent S5A-lin fields start from identical data in the same window, we split those initial data into the window's stationary FD solution and a remainder $\mathbf c$. Representing only the stationary part by a circular past source ensures that both histories share the same azimuth for $T'<0$, extending Eq.~\eqref{eq:pa-azimuth} to $\lambda>T$.

Solving the FD problem independently in each window yields $\mathbf c=0$, whereas transforming common physical data into another window can leave $\mathbf c\ne0$. Free propagation of this remainder adds
\[
 \mathbf h_c(T)=
 [\mathsf O_*(T)-\mathsf O_{\rm lin}(T)]e^{T\mathsf L}\mathbf c
\]
to the gradient difference, where $\mathsf O_*$ and $\mathsf O_{\rm lin}$ evaluate the field along the two trajectories. We assume that $\mathbf h_c$ likewise satisfies Eq.~\eqref{eq:pa-seed}, enlarging $C$ and $b_\eta$ if needed to cover both transients.

Comparing independently evolving trajectories requires a stronger decay condition. Taking first variations of the mode-summed gradient kernels of $\mathbf b_G$ and $\mathsf B\mathsf Q/m_p$ with respect to the source state, observation state, and $\Theta$, we assume that both the kernels and their variations share an $\eta$-independent envelope $k(\lambda)$ satisfying
\[
 \int_0^\infty (1+\lambda)k(\lambda)\,\mathrm d\lambda<\infty .
\]
This finite first moment controls the linear factor of $\lambda$ appearing in Eq.~\eqref{eq:pa-azimuth}. Moreover, for small $\eta$, the same feedback estimate used in Eq.~\eqref{eq:pa-gain} bounds each S5A-lin gradient by $O(1)$. Subtracting the field equations~\eqref{eq:closedtd} along the two orbits therefore yields
\[
 \|\widehat{\mathbf g}-\mathbf g_{\rm lin}-\mathbf h_c\|_T
 \le C\|\Delta\mathbf X\|_T
   +C\eta\|\widehat{\mathbf g}-\mathbf g_{\rm lin}\|_T ,
\]
where $\widehat{\mathbf g}$ denotes the auxiliary worldline gradient. Because $\|\mathbf h_c\|_T=O(\eta)$, its linear feedback contributes only $O(\eta^2)$. Absorbing the remaining feedback term into the left-hand side and applying Eq.~\eqref{eq:pa-gain} then yields
\begin{equation}
 \|\Delta\mathbf g-\mathbf h_0-\mathbf h_c\|_T
 \le C\bigl(\eta^2+\|\Delta\mathbf X\|_T\bigr).
 \label{eq:pa-moving-gradient}
\end{equation}

\emph{Radial stability and phase accumulation.}
To bound $\|\Delta\mathbf X\|_T$ in Eq.~\eqref{eq:pa-moving-gradient}, we measure the radial displacement $\xi=r_p-R_c(\mathcal L)$ from the stable circular radius $R_c>6$ defined by $R_c^2=\mathcal L^2(R_c-3)$. Substituting Eq.~\eqref{eq:ut} into Eq.~\eqref{eq:particle} yields
\begin{equation}
\begin{aligned}
 \dot{\mathcal L}&=\frac{r_p^2 a^\phi}{u^t},\qquad
 \dot\xi=\frac{u^r}{u^t}-\frac{\mathrm d R_c}{\mathrm d\mathcal L}\dot{\mathcal L},\\
 u^t\dot u^r&=a^r-\frac{1}{r_p^2}
              +\frac{\mathcal L^2(r_p-3)}{r_p^4}\\
             &=a^r-\omega_r^2\xi+O(\xi^2),\qquad
 \omega_r^2=\frac{R_c-6}{R_c^3(R_c-3)} .
\end{aligned}
\label{eq:pa-radial}
\end{equation}
On the compact radial interval of Appendix~\ref{app:pa-local}, $R_c$ remains bounded away from the ISCO, so Eq.~\eqref{eq:pa-radial} bounds $\omega_r$ uniformly above zero in $\eta$. Sampling the unweighted $L=80$ $\mathrm{SC}_{\mathrm{lin}}$ inspiral at $\eta=0.01$ every $0.1M$ through $15000M$ yields $\min(R_c/M)=6.832$ and $\min(M\omega_r)=0.02506$.

To check the assumed radial-oscillation scaling $\xi,u^r=O(\eta)$, we compare two weighted $L=80$ $\mathrm{SC}_{\mathrm{lin}}$ inspirals at $\eta=0.01$ and $0.005$ over $500M$. Taking the ratios of $\max|\xi|$ and $\max|u^r|$ at $\eta=0.005$ to their values at $\eta=0.01$ yields $0.4999$ and $0.4987$, respectively, supporting the $O(\eta)$ scaling.

To track the orbital separation cleanly, we introduce the weighted error norm
\[
 \mathcal D^2=\omega_{r,*}^2(\Delta\xi)^2+(\Delta u^r)^2
            +(\Delta\mathcal L)^2+(\Delta m_p)^2 ,
\]
with $\omega_{r,*}$ evaluated along the reference orbit. Because $\mathrm d R_c/\mathrm d\mathcal L$ is bounded and $\omega_{r,*}$ stays bounded away from zero, $\mathcal D$ and $|\Delta\mathbf X|$ are uniformly equivalent.

By Eq.~\eqref{eq:pa-radial}, the leading harmonic terms $\pm 2\omega_{r,*}^2\Delta\xi\,\Delta u^r/u_*^t$ cancel in $\mathrm d\mathcal D^2/\mathrm dT$. Because $\xi,u^r=O(\eta)$ on both orbits and $\mathrm d\omega_{r,*}^2/\mathrm dT=O(\eta)$, the remaining geodesic contributions enter at $O(\eta\mathcal D^2)$. Meanwhile, Eqs.~\eqref{eq:acc-normalized} and~\eqref{eq:particle} bound the differences in $a^\alpha$, $\dot{\mathcal L}$, and $\dot m_p$ by $C\eta(\mathcal D+|\Delta\mathbf g|)$. Using Eq.~\eqref{eq:pa-moving-gradient} to bound the field feedback and integrating the bounds on $\mathbf h_0$ and $\mathbf h_c$ before taking the supremum, we obtain from $\mathcal D(0)=0$
\begin{equation}
 \begin{aligned}
 \|\mathcal D\|_T
 &\le C\eta\int_0^T
       \bigl(\|\mathcal D\|_{T'}+\eta^2\bigr)\,\mathrm dT'\\ 
 &\quad + C\eta^2\int_0^T b_\eta(T')\,\mathrm dT'.
 \end{aligned}
 \label{eq:pa-gronwall}
\end{equation}
Setting $B_\eta(T)=\int_0^T b_\eta(T')\,\mathrm dT'$ and applying Gr\"onwall's inequality gives
\[
 \|\mathcal D\|_T\le
 C\eta^2\bigl[\eta T+B_\eta(T)\bigr]\mathrm e^{C\eta T}.
\]
Because both orbits start at the same azimuth, integrating $|\Delta\Omega|\le C\mathcal D$ and invoking the uniform bound on $B_\eta$ yields
\begin{equation}
\begin{aligned}
 |\Delta\phi_p(T)|&\le
 C\eta^2 T\bigl[\eta T+B_\eta(T)\bigr]\mathrm e^{C\eta T},\\
 \sup_{0\le T\le s_*/\eta}|\Delta\phi_p(T)|&=O(\eta).
\end{aligned}
 \label{eq:pa-phase}
\end{equation}
Equation~\eqref{eq:pa-phase} thus shows that the full moving P5A and S5A-lin evolutions share the same 0PA and 1PA phase coefficients $\phi_0$ and $\phi_1$ in Eq.~\eqref{eq:slow-phase-exp}, so the omitted source terms can first enter at 2PA order. To compare two windows, we apply Eq.~\eqref{eq:pa-phase} to each evolution relative to the same physical reference solution. The triangle inequality then gives $\Delta_W\phi_p^{\rm lin}=O(\eta)$ at fixed slow time, provided any transient from independent FD initial data satisfies Eq.~\eqref{eq:pa-seed} with $\mathbf c=0$.

\section{Error Analysis, Convergence Tests, and Per-Item Phase Budget}
\label{app:error-budget}

In this appendix, we quantify the numerical errors and the S5A-lin truncation error entering the phase shifts of Sec.~\ref{sec:results}. Specifically, we analyze the precomputed lookup tables, verify convergence in $(h,\Delta T)$ and $L$, and compile the per-item phase budget in Table~\ref{tab:errbudget}.

\subsection{Error decomposition for the two precomputed tables}

The self-consistent time-domain (TD) scheme interpolates the modal effective source, whereas the osculating-geodesic (OSC) scheme interpolates the field and its gradients on eccentric geodesics. By contrast, the adiabatic (AD) evolution queries a one-dimensional circular-orbit library ($401$ radial nodes over $r_{p}/M \in [6, 10]$, weighted multipole sums) computed via a Green-function frequency-domain solve for the same geodesic S5 source.

\paragraph{Time-domain effective-source tables.}
For each modal source component $S \in \{G_{\ell m}, B^{r}_{\ell m}, B^{\phi}_{\ell m}\}$ constructed in Sec.~\ref{sec:sourcetable}, we measure the tabulation error against the exact angular projection $S_{\rm cont}$ of the same source model. Holding the puncture order and acceleration prescription fixed, this error separates into four pieces:
\begin{equation}
\begin{aligned}
S_{\mathrm{used}} - S_{\rm cont} &=
\underbrace{\bigl(S_{\mathrm{used}} - S_{\mathrm{child}}\bigr)}_{\text{binary I/O \& evaluation}}
+ \underbrace{\bigl(S_{\mathrm{child}} - S_{\mathrm{mother}}\bigr)}_{\text{local child reduction}} \\
&\quad + \underbrace{\bigl(S_{\mathrm{mother}} - S_{\mathrm{quad}}\bigr)}_{\text{global mother fit}}
+ \underbrace{\bigl(S_{\mathrm{quad}} - S_{\rm cont}\bigr)}_{\text{angular quadrature}}\,.
\end{aligned}
\label{eq:table-error}
\end{equation}
Here $S_{\rm quad}$ denotes the fixed-grid quadrature reference $X^{\rm ref}_{\ell m}$ used in Table~\ref{tab:mothererrors}. The first term captures storage and evaluation roundoff, while the second and third terms are quantified by Eq.~\eqref{eq:localerror} and Table~\ref{tab:mothererrors}, respectively (note that the former normalizes by the peak of each component, whereas the latter scales each mode by $\max(1,|X^{\rm ref}_{\ell m}|)$). The fourth term represents the angular quadrature error relative to the continuum integral, which cancels in comparisons between the table and reference projections on the same angular grid; the circular FD benchmarks of Table~\ref{tab:fdvalues} instead test the full end-to-end numerical calculation.

\paragraph{Osculating-geodesic eccentric FD force table.}
For the OSC force table of Appendix~\ref{app:ecc-table}, the error of each interpolated entry $g_{A,\mathrm{interp}}$ relative to the exact geodesic value $g_{A,\rm ref}$ splits into grid-interpolation and mode-truncation terms,
\begin{equation}
g_{A,\mathrm{interp}} - g_{A,\mathrm{ref}} =
\bigl(g_{A,\mathrm{interp}} - g_{A,\mathrm{FD}}\bigr)
+ \bigl(g_{A,\mathrm{FD}} - g_{A,\mathrm{ref}}\bigr)\,.
\end{equation}
To test the table off its construction grid, we evaluate it at $12$ holdout orbits excluded from the fitting nodes against higher-cutoff ($L = 100$, $|n| \le 24$) FD reference solves. This off-grid check probes the combined interpolation and mode-cutoff discrepancy, yielding a maximum component-peak-normalized relative error of $8.7910 \times 10^{-8}$, concentrated in $\varphi_{r}$. The phase impacts of the grid-interpolation and FD-cutoff refinements are measured directly at $T = 15000M$ in Sec.~\ref{sec:phase-transfer}.

\subsection{Controlled single-parameter scans and joint \texorpdfstring{$(h, \Delta T)$}{(h, \unichar{"0394}T)} test}
\label{app:joint-refinement}

To isolate discretization and truncation effects cleanly, we vary either the pair $(h,\Delta T)$ or the multipole cutoff $L$ while holding the source model, table coefficients, and all other solver settings fixed.

To test joint spatial and temporal convergence of $\mathrm{SC}_{\mathrm{lin}}$ at $L=80$, we halve $h$ from $0.025M$ to $0.0125M$ while maintaining $\Delta T=0.25h$, using the same source table and weighted mode sums for both the stationary FD initialization and the TD evolution on each grid. We compute $\delta X=X(h/2)-X(h)$ for $X\in\{r_p,\phi_p,\Omega,m_p\}$ at every common output time over $0\le T\le500M$. Table~\ref{tab:hconv} lists the differences at 11 selected times.

\begin{table*}[tbp]
\caption{Joint $(h, \Delta T)$ self-convergence in the coupled $\mathrm{SC}_{\mathrm{lin}}$ loop over $T \le 500M$ ($h: 0.025M \to 0.0125M$ with $\Delta T = 0.25h$ and weighted $L=80$), reporting $\delta X \equiv X(h/2) - X(h)$ at selected times. We determine the peak absolute differences from all $80\,001$ common output times, spaced by $0.00625M$.}
\label{tab:hconv}
\begin{ruledtabular}
\begin{tabular}{rrrrr}
$T/M$ & $\delta r_{p}\ [M]$ & $\delta\phi_{p}\ [\mathrm{rad}]$ & $\delta\Omega\ [M^{-1}]$ & $\delta m_p$ \\
\hline
25 & $-1.02 \times 10^{-12}$ & $+5.32 \times 10^{-14}$ & $+6.33 \times 10^{-15}$ & $+4.44 \times 10^{-18}$ \\
50 & $-3.90 \times 10^{-12}$ & $+4.14 \times 10^{-13}$ & $+2.43 \times 10^{-14}$ & $+4.34 \times 10^{-19}$ \\
100 & $-1.34 \times 10^{-11}$ & $+3.05 \times 10^{-12}$ & $+8.33 \times 10^{-14}$ & $-1.79 \times 10^{-16}$ \\
150 & $-1.13 \times 10^{-11}$ & $+7.49 \times 10^{-12}$ & $+7.06 \times 10^{-14}$ & $-8.06 \times 10^{-17}$ \\
200 & $+2.26 \times 10^{-12}$ & $+8.80 \times 10^{-12}$ & $-1.42 \times 10^{-14}$ & $-1.88 \times 10^{-16}$ \\
250 & $+1.23 \times 10^{-11}$ & $+6.52 \times 10^{-12}$ & $-7.69 \times 10^{-14}$ & $-3.21 \times 10^{-16}$ \\
300 & $+1.73 \times 10^{-11}$ & $+1.62 \times 10^{-12}$ & $-1.09 \times 10^{-13}$ & $-3.09 \times 10^{-16}$ \\
350 & $+1.12 \times 10^{-11}$ & $-3.13 \times 10^{-12}$ & $-7.03 \times 10^{-14}$ & $-2.60 \times 10^{-16}$ \\
400 & $-1.69 \times 10^{-12}$ & $-4.71 \times 10^{-12}$ & $+1.07 \times 10^{-14}$ & $-5.59 \times 10^{-17}$ \\
450 & $-1.64 \times 10^{-11}$ & $-1.81 \times 10^{-12}$ & $+1.04 \times 10^{-13}$ & $-2.80 \times 10^{-16}$ \\
500 & $-1.39 \times 10^{-11}$ & $+3.63 \times 10^{-12}$ & $+8.81 \times 10^{-14}$ & $+6.00 \times 10^{-17}$ \\
\end{tabular}
\end{ruledtabular}
\end{table*}

Over the full set of common output times, $\delta r_p$ and $\delta\phi_p$ oscillate, with $|\delta r_p|$ reaching a maximum of $1.84\times10^{-11}M$. The absolute phase difference peaks at $8.88\times10^{-12}\,\mathrm{rad}$ at $T=189.725M$ and is $3.63\times10^{-12}\,\mathrm{rad}$ at $T=500M$. The absolute rest-mass difference reaches its maximum of $2.70\times10^{-15}$ at $T=2.675M$, before the first time listed in the table. These differences measure the sensitivity of the coupled evolution to joint spatial and temporal refinement. Even allowing for superlinear strong-field growth by factors of $10^{2}$--$10^{3}$ between $500M$ and $15000M$ (cf.~Appendix~\ref{app:accum}), this $(h,\Delta T)$ discretization error would remain at or below the $10^{-8}\ \mathrm{rad}$ level, orders of magnitude smaller than the $3.23\times10^{-6}\ \mathrm{rad}$ multipole-truncation error.

\subsection{Multipole cutoff convergence: Six-point \texorpdfstring{$L$}{L} scan}
\label{app:l-convergence}

To quantify the error from truncating our direct time-domain mode sums [Eq.~\eqref{eq:td-gradient}] at $L = 80$, we perform a six-point multipole scan across $L \in \{30, 40, 50, 60, 80, 100\}$. All six $\mathrm{SC}_{\mathrm{lin}}$ runs use identical evolution code, grid spacing $h = 0.025M$, time step $\Delta T = 0.00625M$, effective mass ratio $\eta = 0.01$, and source-table coefficients, with unweighted mode sums for both the stationary FD initial data and the TD evolution. We use all six cutoffs at $T = 500M$ (Table~\ref{tab:lscan}) to establish the convergence law and at $T = 15000M$ (Table~\ref{tab:lscan15k}) to estimate the truncation error over the full inspiral window.

\begin{table*}[tbp]
\caption{Orbital states sampled from the six unweighted inspirals ($\mathrm{SC}_{\mathrm{lin}}$, $h = 0.025M$, $\eta = 0.01$) at $T = 500M$. As $L$ increases, $r_{p}$ decreases and $\phi_{p}$ increases monotonically.}
\label{tab:lscan}
\begin{ruledtabular}
\begin{tabular}{rrrr}
$L$ & $r_{p}\ [M]$ & $\phi_{p}\ [\mathrm{rad}]$ & $\Omega\ [M^{-1}]$ \\
\hline
30  & $9.442308254124$ & $17.145480574$ & $3.446856894 \times 10^{-2}$ \\
40  & $9.442308088759$ & $17.145480928$ & $3.446856998 \times 10^{-2}$ \\
50  & $9.442308028780$ & $17.145481056$ & $3.446857036 \times 10^{-2}$ \\
60  & $9.442308001935$ & $17.145481114$ & $3.446857053 \times 10^{-2}$ \\
80  & $9.442307980374$ & $17.145481160$ & $3.446857066 \times 10^{-2}$ \\
100 & $9.442307972610$ & $17.145481177$ & $3.446857071 \times 10^{-2}$ \\
\end{tabular}
\end{ruledtabular}
\end{table*}

\paragraph{Convergence order and $T = 500M$ truncation error.}
We fit the $T = 500M$ samples to $X_{L} = X_{\infty} + C_{80}(L/80)^{-\zeta}$, where $\zeta$ denotes the fitted power-law exponent. Because fitting $(X_{\infty}, C_{80}, \zeta)$ simultaneously by nonlinear regression is ill-conditioned over a narrow asymptotic range, we subtract $X_{100}$ to prevent the large common baseline from masking sub-radian differences, solve the linear least-squares problem at fixed $\zeta$, and minimize continuously over $\zeta$. This procedure yields $\zeta_{\phi} = 2.9370$ and $\zeta_{r_{p}} = 2.9371$ (quoted below as $\zeta \simeq 2.94$), with root-mean-square residuals of $8.1 \times 10^{-11}\ \mathrm{rad}$ and $3.8 \times 10^{-11}M$. As a fit-free check, the four ratios of consecutive inter-level differences in $r_{p}$ equal $2.757$, $2.234$, $1.245$, and $2.777$, agreeing with the analytical ratios $(L_{a}^{-\zeta} - L_{b}^{-\zeta})/(L_{b}^{-\zeta} - L_{c}^{-\zeta})$ at $\zeta_{r_p} = 2.9371$ ($2.762$, $2.233$, $1.242$, and $2.762$) with a maximum relative discrepancy of $0.554\%$ and matching the $O(L^{-3})$ unsummed gradient-tail scaling of Sec.~\ref{sec:fd}.

At $T = 500M$, the fitted unweighted $L = 80$ truncation error is $3.5 \times 10^{-8}\ \mathrm{rad}$ in phase and $1.6 \times 10^{-8}M$ in radius (dropping at $L = 100$ to $1.8 \times 10^{-8}\ \mathrm{rad}$ and $8.5 \times 10^{-9}M$). Because the same unweighted cutoff $L$ governs both the stationary FD closure and the subsequent TD evolution, these fitted differences capture the combined sensitivity of the initial data and the evolving trajectory to multipole truncation.

\paragraph{Truncation error over the full inspiral ($T = 15000M$).}
At $T = 15000M$, the six unweighted evolutions (Table~\ref{tab:lscan15k}) give $\zeta_{\phi} = 2.9336$ and $\zeta_{r_p} = 2.9326$. The extrapolated limits are $\phi_{p,\infty} \simeq 619.21172540\ \mathrm{rad}$ and $r_{p,\infty} \simeq 6.835534554M$. The estimated errors $\lvert X_\infty-X_{80}\rvert$ are $3.23 \times 10^{-6}\ \mathrm{rad}$ in phase and $8.65 \times 10^{-8}M$ in radius. The direct difference $\lvert\phi_{p,80}-\phi_{p,100}\rvert = 1.54 \times 10^{-6}\ \mathrm{rad}$ is $47.7\%$ of the extrapolated phase error, close to the fraction $1-(100/80)^{-\zeta_\phi}\simeq 0.480$ predicted by the fit. Omitting $L=100$ increases the estimated phase error by $0.51\%$ to $3.25 \times 10^{-6}\ \mathrm{rad}$. Fixing $\zeta=3$ in the six-point fit reduces it by $10.0\%$ to $2.91 \times 10^{-6}\ \mathrm{rad}$.

\begin{table*}[tbp]
\caption{Endpoint orbital states of the unweighted multipole scan ($\mathrm{SC}_{\mathrm{lin}}$, $h = 0.025M$, $\eta = 0.01$) at $T = 15000M$ ($2.4 \times 10^{6}$ RK4 steps per run, aligned at identical $T$).}
\label{tab:lscan15k}
\begin{ruledtabular}
\begin{tabular}{rrr}
$L$ & Endpoint $r_{p}\ [M]$ & Endpoint $\phi_{p}\ [\mathrm{rad}]$ \\
\hline
30  & $6.835536089645$ & $619.211667939$ \\
40  & $6.835535214933$ & $619.211700676$ \\
50  & $6.835534897194$ & $619.211712563$ \\
60  & $6.835534754882$ & $619.211717887$ \\
80  & $6.835534640509$ & $619.211722164$ \\
100 & $6.835534599299$ & $619.211723706$ \\
\end{tabular}
\end{ruledtabular}
\end{table*}

\subsection{Temporal accumulation of the multipole-truncation phase error}
\label{app:accum}

Between $500M$ and $15000M$ the fitted phase exponent changes from $2.9370$ to $2.9336$. Over this factor of $30$ in time, the estimated $L = 80$ phase error grows from $3.48 \times 10^{-8}$ to $3.23 \times 10^{-6}\ \mathrm{rad}$, a factor of $92.9$, while the radial error grows by a factor of $5.32$.

To track this temporal growth without depending on an extrapolated $L \to \infty$ reference $\phi_{p,\infty}(T)$, we examine two-level phase differences $\phi_{p,L_{1}}(T) - \phi_{p,L_{2}}(T)$, in which $\phi_{p,\infty}(T)$ cancels identically:
\begin{equation}
\begin{aligned}
\phi_{p,L_{1}}(T) - \phi_{p,L_{2}}(T)
&= \bigl[\phi_{p,L_{1}}(T) - \phi_{p,\infty}(T)\bigr] \\
&\quad - \bigl[\phi_{p,L_{2}}(T) - \phi_{p,\infty}(T)\bigr]\,.
\end{aligned}
\end{equation}
Whenever the truncation error admits an approximately separable form $\phi_{p,L}(T) - \phi_{p,\infty}(T) \approx A(L)\,g(T)$, every pair $(L_{1}, L_{2})$ shares the same logarithmic time slope $\mathrm{d}\ln\lvert\phi_{p,L_{1}} - \phi_{p,L_{2}}\rvert/\mathrm{d}\ln T = \mathrm{d}\ln\lvert g(T)\rvert/\mathrm{d}\ln T$. For the $15$ pairs of cutoffs, the maximum spread in slope at any of the $14501$ common times sampled every $1M$ from $500M$ to $15000M$ is $0.00694$. This agreement supports approximate separability over the sampled range. At the six radii in Table~\ref{tab:slopeR}, the slope rises from $1.08$ near $8.90M$ to $4.51$ near $6.95M$, with local fluctuations between samples. At these six times, the logarithmic slope of $\lvert\phi_{p,80}-\phi_{p,\infty}\rvert$ from the six-point fits differs from the $(L_{1}, L_{2}) = (30, 60)$ slope by at most $0.00575$.

\begin{table*}[tbp]
\caption{Local logarithmic time slope $\mathrm{d}\ln\lvert\phi_{p,30} - \phi_{p,60}\rvert/\mathrm{d}\ln T$ along the inspiral. We select the time on the $1M$ sampling grid at which the $L = 80$ orbit lies closest to each listed radius and evaluate $T(\Omega_{30}-\Omega_{60})/(\phi_{p,30}-\phi_{p,60})$ at that common time.}
\label{tab:slopeR}
\begin{ruledtabular}
\begin{tabular}{rrr}
$r_{p}\ [M]$ & $T\ [M]$ & Local logarithmic slope \\
\hline
8.90 & 5119  & 1.08 \\
8.50 & 7875  & 1.61 \\
8.10 & 10293 & 1.71 \\
7.70 & 12209 & 1.97 \\
7.30 & 13750 & 3.19 \\
6.95 & 14735 & 4.51 \\
\end{tabular}
\end{ruledtabular}
\end{table*}

The six-point estimates give an effective growth law of $T^{1.33}$ between $500M$ and $15000M$. Linear rescaling of the $500M$ phase error would therefore underestimate the $15000M$ value by a factor of $3.10$. Because $r_{p}$ decreases throughout this interval, Table~\ref{tab:slopeR} alone cannot separate the effects of instantaneous radius and elapsed inspiral history. To compare trajectories at $r_{p} = 7.0M$, we also evolve a shorter inspiral from $r_{p,0} = 7.6M$ to $T_{\mathrm{end}} \simeq 3.3 \times 10^{3}M$. Its $L = 80$ orbit reaches $7.0M$ at $T = 1958.50M$. At this common time, the unweighted runs give $\lvert\phi_{p,80} - \phi_{p,100}\rvert = 3.02 \times 10^{-7}\ \mathrm{rad}$. The primary $L = 80$ inspiral reaches the same radius at $T = 14620.01M$. At this time the corresponding phase difference is $1.37 \times 10^{-6}\ \mathrm{rad}$, a factor of $4.55$ larger.\footnote{Evaluating the two cutoffs at their respective crossings of $7.0M$ gives absolute phase differences of $2.19 \times 10^{-6}\ \mathrm{rad}$ for the shorter inspiral and $3.30 \times 10^{-6}\ \mathrm{rad}$ for the primary inspiral, a ratio of $1.51$. The crossing times differ by $4.62 \times 10^{-5}M$ and $8.66 \times 10^{-5}M$, respectively. The corresponding clock shifts $\Omega\,\Delta T_{\rm cross}$ are $2.50 \times 10^{-6}$ and $4.67 \times 10^{-6}\ \mathrm{rad}$.} The equal-time comparison shows that the instantaneous radius alone does not determine the accumulated phase difference between the two cutoffs.

\subsection{Per-item phase-uncertainty budget}

We summarize all numerical phase errors, the S5A-lin source-truncation and window-width phase tests, and the supporting local accuracy checks across the three evolution schemes in Table~\ref{tab:errbudget}.

\begin{table*}[tbp]
\caption{Summary of errors and uncertainties for the three evolution schemes at $T=15000M$ unless noted. The second column lists numerical error estimates, the phase error from the omitted source terms, and the fixed-initial-data window-width shifts relative to $\sigma_W=2M$. A negative value denotes a phase lag relative to the reference $\mathrm{SC}_{\mathrm{lin}}$ evolution.}
\label{tab:errbudget}
\begin{ruledtabular}
\begin{tabular}{p{0.21\textwidth}p{0.26\textwidth}p{0.31\textwidth}p{0.10\textwidth}}
Error source (scheme) & Estimate and method & Test conditions & Ref. \\
\hline
\multicolumn{4}{l}{\emph{Numerical phase errors}} \\[2pt]
Circular FD force library (AD) & $\simeq 3.35\times10^{-5}$~rad (via $K_{\mathrm{AD}} = 221.526$~rad) & $\varphi_{t}$ benchmark diff.: $7.34 \times 10^{-8}$ ($r_{p} = 10M$), $1.51 \times 10^{-7}$ ($6M$) & Sec.~\ref{sec:phase-transfer} \\[3pt]
Multipole cutoff $L = 80$ ($\mathrm{SC}_{\mathrm{lin}}$) & $3.23 \times 10^{-6}$~rad (six-point fit) & Unweighted FD and TD sums ($L = 30\text{--}100$, $h = 0.025M$, $\eta = 0.01$) & App.~\ref{app:l-convergence} \\[3pt]
Eccentric FD force table (OSC) & $\lesssim 5 \times 10^{-9}$~rad (refinement estimate) & Grid $17{\times}5\to21{\times}7$: $8.8 \times 10^{-10}$~rad; cutoffs $(L, \lvert n\rvert_{\max}, N_{t}) = (80,18,64)\to(100,24,128)$: $-3.7 \times 10^{-9}$~rad & Sec.~\ref{sec:phase-transfer} \\[3pt]
ODE step size (AD) & $\le 10^{-9}$~rad (directly measured) & Proper-time step $\Delta\tau: 0.05M \to 0.002M$ & Sec.~\ref{sec:both-axes} \\[3pt]
ODE step size (OSC) & $2 \times 10^{-11}$~rad (directly measured) & Step density $500 \to 1000$ steps/orbit & Sec.~\ref{sec:both-axes} \\[3pt]
Grid \& step $(h, \Delta T)$ ($\mathrm{SC}_{\mathrm{lin}}$) & $3.63 \times 10^{-12}$~rad at $T = 500M$, peak $8.88 \times 10^{-12}$~rad over $80\,001$ common output times & $h: 0.025M \to 0.0125M$, $\Delta T = 0.25h$, $L = 80$ (weighted), $0\le T\le500M$ & App.~\ref{app:joint-refinement} \\[3pt]
\hline
\multicolumn{4}{l}{\emph{Phase errors from source truncation and window choice}} \\[2pt]
S5A-lin residual ($\mathrm{SC}_{\mathrm{lin}}$) & $-1.78\times10^{-6}$~rad & Linearized TD evolution from zero initial conditions, unweighted $L=80$, $\eta=0.01$ & Sec.~\ref{sec:src-axis} \\[3pt]
Window width $\sigma_W$ ($\mathrm{SC}_{\mathrm{lin}}$) & $-2.89\times10^{-11}$~rad ($\sigma_W=1.75M$) and $-6.77\times10^{-11}$~rad ($\sigma_W=1.50M$) at $T=500M$ (peak magnitudes) & Fixed physical initial data from $\sigma_W=2M$ FD solution ($r_{p,0}=9.5M$, $\eta=0.01$); unweighted $L=80$, $h=0.025M$, $\Delta T=0.00625M$, $0\le T\le500M$ & Sec.~\ref{sec:src-axis} \\[3pt]
\hline
\multicolumn{4}{l}{\emph{Local accuracy tests}} \\[2pt]
Local S5A-lin tests & Circular FD and local source comparisons & Max circular Picard relative difference $5.54\times10^{-8}$; at fixed $e/\eta$, $\|L_{\rm lin}/q\|_2\propto\eta$ and $\|\Delta_{\rm omit}/q\|_2\propto\eta^2$ & Sec.~\ref{sec:src-axis} \\[3pt]
TD source tables & Mother maxima $3.41\times10^{-11}$ (value) and $3.02\times10^{-10}$ (azimuthal derivative) & Local compression along the 401-state path gives $\max_X E_\infty^X=7.48\times10^{-15}$ & Sec.~\ref{sec:sourcetable} \\
\end{tabular}
\end{ruledtabular}
\end{table*}

\bibliography{references}
\end{document}